\documentclass[]{aa}

\usepackage{amsmath}
\usepackage{graphicx}
\usepackage{graphics}
\usepackage{epsfig}
\usepackage[separate-uncertainty=true, multi-part-units=single, print-unity-mantissa=false]{siunitx} %separate-uncertainty=true to create the pm sign and multi-part-units=single to get rid of the parenthesis (i want -140±120 km/s instead of (-140±120) km/s )
\usepackage{interval}
\usepackage[above]{placeins}
\usepackage{multirow}

\usepackage{tikz}
\usetikzlibrary{positioning}
\usepackage{subcaption}
\usepackage{orcidlink} % For adding the orcid after the author name.

\usepackage{tablefootnote} % For adding footnote to the table.
\usepackage{longtable} % For adding footnote to the table easily.
\usepackage{booktabs}
\usepackage[flushleft]{threeparttable}
\usepackage[version=4]{mhchem}
\usepackage{mathtools}

\usepackage{txfonts}
\usepackage{url}
\usepackage{color}
\hypersetup{
  colorlinks,
  linkcolor=blue,
  citecolor=blue,
  urlcolor=blue
}

\usepackage{natbib,twoopt}
\bibpunct{\textcolor{black}{(}}{\textcolor{black}{)}}{\textcolor{black}{;}}{\textcolor{black}{a}}{\textcolor{black}{}}{\textcolor{black}{,}} %% natbib format for A&A and ApJ

\makeatletter
\newcommand{\bibnote}[2]{\global\@namedef{#1note}{#2}}
\newcommand{\biblink}[2]{\global\@namedef{#1link}{#2}}
\makeatother

\makeatletter
  \protected\def\stonyslink{%
     \def\hyper@linkstart##1##2{}\let\hyper@linkend\@empty}
  \def\ads@url#1{https://scixplorer.org/abs/#1/abstract}
  \newcommand{\ads@multilink}{%
    \ifpdf
      \def\hyper@natlinkstart##1{%
        \begingroup
        \Hy@pstringdef\Hy@pstringURI{\ads@url{##1}}%
        \hyper@chars\leavevmode
        \pdfstartlink attr{\Hy@setpdfborder\Hy@setpdfhighlight
          \ifx\@urlbordercolor\relax\else/C[\@urlbordercolor]\fi}%
          user{/Subtype/Link/A<</Type/Action/S/URI/URI(\Hy@pstringURI)>>}%
        \Hy@colorlink\@citecolor
      }%
      \def\hyper@natlinkend{\Hy@endcolorlink\pdfendlink\endgroup}%
      \def\hyper@natlinkbreak##1##2{\hyper@natlinkend##1\hyper@natlinkstart{##2}}%
    \else
      \stonyslink
    \fi
  }
  \newcommand{\ads@register}[1]{%
    \@for\@citeb:=#1\do{%
      \edef\@citeb{\expandafter\@firstofone\@citeb\@empty}%
      \biblink{\@citeb}{\href{\ads@url{\@citeb}}{ADS}}%
    }%
  }
  \newcommand{\ads@dispatch}[4]{%
    \in@{,}{#4}%
    \ifin@
      {\ads@multilink #1[#2][#3]{#4}}%
    \else
      \href{\ads@url{#4}}{\stonyslink #1[#2][#3]{#4}}%
    \fi
    \ads@register{#4}%
  }
  \newcommandtwoopt{\citeads}[3][][]{\ads@dispatch\citealp{#1}{#2}{#3}}
  \newcommandtwoopt{\citepads}[3][][]{\ads@dispatch\citep{#1}{#2}{#3}}
  \newcommandtwoopt{\citetads}[3][][]{\ads@dispatch\citet{#1}{#2}{#3}}
  \newcommandtwoopt{\citeyearads}[3][][]{\ads@dispatch\citeyear{#1}{#2}{#3}}
  \newcommandtwoopt{\citetaliasads}[3][][]{\ads@dispatch\citetalias{#1}{#2}{#3}}
\makeatother

\def\linkadspage#1#2#3{\href{https://ui.adsabs.harvard.edu/link_gateway/#1/pub_pdf\#page=#2}{#3}}

\defcitealias{2020A&A...634A.111F}{F20}
\defcitealias{2020MNRAS.492.4553R}{R20}

\def\MgII{\ion{Mg}{II}}

\def\OII{[\ion{O}{II}]}

\DeclareSIUnit \parsec {pc}

\DeclareCaptionSubType*[Alph]{table}
\DeclareCaptionLabelFormat{mystyle}{Table~\bothIfFirst{#1}{ }#2}
\begin{document}

\title{Probing the cool circumgalactic medium of untargeted star-forming galaxies with {\MgII} absorption across deep MUSE archival fields}
\titlerunning{The cool CGM across deep MUSE archival fields}

\author{
Guozhen~Ma\inst{\ref{inst1},\ref{inst2},\ref{inst3}}\orcidlink{0000-0003-0825-7911}
\and
Fuyan~Bian\inst{\ref{inst3}}\orcidlink{0000-0002-1620-0897}
\and
Lise~Christensen\inst{\ref{inst1},\ref{inst2}}\orcidlink{0000-0001-8415-7547}
\and
Edmund~Christian~Herenz\inst{\ref{inst4}}\orcidlink{0000-0002-8505-4678}
}
\institute{
Cosmic Dawn Center (DAWN),
\email{guozhen.ma@nbi.ku.dk}\label{inst1}
\and
Niels Bohr Institute, University of Copenhagen, Jagtvej 128, DK-2200, Copenhagen N, Denmark\label{inst2}
\and
European Southern Observatory, Alonso de C\'ordova 3107, Vitacura, Casilla 19001, Santiago, Chile\label{inst3}
\and
Inter-University Centre for Astronomy and Astrophysics (IUCAA), Pune University Campus, Pune 411 007, India\label{inst4}
}
\authorrunning{Ma et al.}

\date{Received xxx / Accepted xxx}

\abstract{
Circumgalactic medium (CGM) absorption surveys largely rely on point-like quasars or preselected galaxies biased toward massive systems ($M_\star \gtrsim 10^{10}\,M_\odot$) or strongly star-forming galaxies. Using spatially extended background galaxies across nine deep ($10\text{--}142$\,h) ESO VLT/MUSE archival fields, we probe the cool ($T \sim 10^4$\,K) {\MgII}\,$\lambda\lambda 2796, 2803$ CGM around untargeted star-forming galaxies across $z = 0.70\text{--}2.34$ (median $1.10$) down to the dwarf regime ($\log_{10}[M_\star/M_\odot] = 5.89\text{--}11.66$, median $9.06$). Combining the MUSE Hubble Ultra Deep Field data release II catalogue with homogeneous 3D emission-line detection in the remaining fields yields 2368 continuum-normalised background-galaxy spectra ($\mathrm{S/N} > 1$) around 538 unique foreground hosts within $b \le 100$\,kpc ($\Delta v > 500\,\mathrm{km\,s^{-1}}$). With {\MgII} S/N-weighted stacks, we find that both the rest-frame equivalent width $W_{\lambda 2796}$ and strong-absorber covering fraction $f_c(W_{\lambda 2796} > 0.4\,\text{\AA})$ decline monotonically with $b$ and lie below traditional quasar-absorber and colour-selected emission-line galaxy surveys at fixed physical radius. Normalising by the host virial radius ($b / R_{\mathrm{vir}}$) aligns our measurements with virial-scaled quasar-sightline relations. At fixed $b$, $W_{\lambda 2796}$ and $f_c$ increase monotonically with stellar mass ($W_{\MgII} \propto M_\star^{0.5}$ at $20\,\mathrm{kpc} < b \le 50\,\mathrm{kpc}$), showing that the high fraction of low-mass halos can drive the weaker full-sample {\MgII} profiles seen in blind IFU surveys. When we control for stellar mass, splitting the sample by specific star formation rate or redshift gives no significant difference in observed {\MgII} absorption, with only a tentative ($\sim 2\sigma$) high-redshift excess at outer radii. Within $b / R_{\mathrm{vir}} \le 1.2$, the doublet ratio (DR) of the stacked spectra stays near the saturation limit ($\mathrm{DR} \approx 0.9\text{--}1.2$) while $W_{\lambda 2796}$ drops rapidly. It supports a patchy cool CGM scenario, with the covering factor of discrete, optically thick cloudlets decreasing outward.
}
\keywords{galaxies: halos -- galaxies: evolution -- galaxies: star formation -- intergalactic medium -- techniques: imaging spectroscopy -- quasars: absorption lines}

\maketitle
\nolinenumbers

%%%%%%%%%%%%%%%%%%%%%%%%%%%%%%%%%%%%%%%%%%%%%%%%%%%%%%%%%%%%%%%%%%%%%%%%%%%%
\section{Introduction}     
\label{sec:introduction}
%%%%%%%%%%%%%%%%%%%%%%%%%%%%%%%%%%%%%%%%%%%%%%%%%%%%%%%%%%%%%%%%%%%%%%%%%%%%
The formation and evolution of galaxies across cosmic time are regulated by the continuous exchange of baryons with their surrounding environment. Galaxies accrete pristine or low-metallicity gas from the intergalactic medium to fuel star formation, while feedback from massive stars, supernovae, and active galactic nuclei drives metal-enriched outflows back into the halo (\citeads{2017ARA&A..55..389T}). These inflows and outflows shape the circumgalactic medium (CGM), which contains a large fraction of a galaxy's baryons and heavy elements. Deep integral-field unit (IFU) observations and stacking have recently revealed CGM emission, mainly within the inner $\sim$10--30\,kpc or around bright systems (e.g. \citeads{2018Natur.562..229W}; \citeads{2023Natur.624...53G}; \citeads{2024A&A...691A.255K}; \citeads{2024SciA...10P8629Z}; \citeads{2026A&A...708A.214P}). Even so, mapping diffuse, low-density halo gas out to the virial radius directly in emission remains difficult, and absorption-line spectroscopy against bright background continuum sources still provides the primary probe of CGM physical conditions. In particular, the resonant {\MgII}\,$\lambda\lambda 2796, 2803$ doublet traces cool ($T \sim 10^4$\,K) photoionised gas and is accessible to ground-based optical spectrographs across $0.2 \lesssim z \lesssim 2.5$. Over the past two decades, both targeted galaxy--quasar pair surveys (\citeads{2010ApJ...714.1521C}; \citeads{2013ApJ...763L..42C}; \citeads{2013ApJ...776..115N}; \citeads{2021MNRAS.502.4743H}) and large statistical quasar-sightline analyses in SDSS/eBOSS and DESI (\citeads{2018ApJ...866...36L}; \citeads{2020ApJ...897...97L}; \citeads{2025ApJ...981...81C}; \citeads{2026ApJ..1012...55L}; \citeads{2026arXiv261041681H}) have demonstrated that the {\MgII} equivalent width (EW) and covering fraction decline steeply with projected impact parameter $b$, correlate strongly with host stellar and halo mass, and vary systematically across star-forming, post-starburst, and quiescent galaxy populations.

Despite their high continuum signal-to-noise ratio (S/N), background quasar sightlines have an inherent limitation when characterising the CGM. Because bright quasars are rare on the sky, each foreground halo is typically probed by only a single point-like ($\lesssim 0.01$\,pc) pencil beam (\citeads{2017ARA&A..55..389T}), making individual measurements sensitive to sightline variance through the clumpy cool CGM (\citeads{2014MNRAS.438.1435C}; \citeads{2018Natur.554..493L}; \citeads{2026arXiv260611089G}). Alternatively, bright background galaxies and gravitationally lensed objects can offer a spatially extended beam across several kiloparsecs that averages over small-scale clouds and reaches much higher surface number densities in deep surveys. Spatially resolved spectroscopy along the gravitationally lensed arcs has enabled direct tomography of {\MgII} coherence and kinematics across single galaxy halos (\citeads{2018Natur.554..493L}; \citeads{2021ApJ...914...92M}; \citeads{2021MNRAS.507..663T}; \citeads{2024CmPhy...7..286B}). Meanwhile, foreground--background galaxy pairs have been used both to measure {\MgII} absorption probed by individual bright background galaxies (\citeads{2005ApJ...629..636A}; \citeads{2010ApJ...712..574R}; \citeads{2016ApJ...824...24D}; \citeads{2018MNRAS.479L..50P}; \citeads{2018ApJ...853...95R}) and to map average CGM profiles via composite spectral stacking (\citeads{2010ApJ...717..289S}; \citeads{2011ApJ...743...10B}; \citeads{2014ApJ...784..108B}; \citeads{2025ApJ...994...85P}). By comparing stacked {\MgII} absorption against extended background galaxies with point-like quasar sightlines in the MusE GAs FLOw and Wind (MEGAFLOW) survey, \citetads{2026arXiv260611089G} showed that background-galaxy beams ($\sim$2--7\,kpc) directly sample the kiloparsec transverse coherence scale of discrete cool CGM clouds. It highlights the necessity and complementary value of studying extended background-galaxy sightlines to understand the CGM better.

A limitation of the traditional galaxy--quasar pair and slit-based galaxy--galaxy pair surveys is the target pre-selection. Identifying foreground galaxies from wide-field imaging for multi-object spectroscopic follow-up, or selecting specific photometric target classes such as luminous red galaxies or colour-selected emission-line galaxies (ELGs), preferentially samples brighter, more massive ($M_\star \gtrsim 10^{10}\,M_\odot$) galaxies, or systems with elevated star-formation activity. Wide-field IFU spectrographs such as the Multi Unit Spectroscopic Explorer (MUSE; \citeads{2010SPIE.7735E..08B}) have transformed CGM studies by providing complete, flux-limited three-dimensional (3D) spectroscopic censuses without morphological, colour, or absorber pre-selection. As demonstrated by untargeted MUSE quasar-field surveys like MAGG, QSAGE, and MUSEQuBES (\citeads{2020MNRAS.491.2057L}; \citeads{2020MNRAS.499.5022D, 2021MNRAS.508.4573D}; \citeads{2026ApJ..1008...93D}) as well as ultra-deep fields like the MUSE Hubble Ultra Deep Field (HUDF; \citeads{2017A&A...608A...1B}; \citeads{2023A&A...670A...4B}), blind IFU observations generally detect faint ELGs down to the low-mass regime ($\log_{10}[M_\star / M_\odot] \sim 8\text{--}9$) that are normally overlooked by the absorber-preselected studies. This provides both a census of typical star-forming foreground halos without preselection and a dense grid of close foreground--background galaxy pairs, offering more complete insights into the nature of CGM.

Recently, \citetads{2026arXiv260321855S} utilised deep MUSE observations in the MUSE Ultra Deep Field (MUDF; \citeads{2019MNRAS.490.1451F}) to probe cool {\MgII} outflows down-the-barrel and transverse halo gas across 360 projected galaxy pairs at $0.5 < z < 2$, highlighting how host mass and gas retention shape the cool CGM. However, a single deep field lacks the statistical pair counts needed to isolate the effects of galaxy mass, star-formation activity, and redshift on the cool CGM distribution that have been extensively explored in quasar-sightline studies (\citeads{2013ApJ...776..115N}; \citeads{2021MNRAS.502.4743H}; \citeads{2025ApJ...981...81C}; \citeads{2026ApJ..1012...55L}) and slit-based galaxy sightline studies (\citeads{2011ApJ...743...10B}; \citeads{2018ApJ...853...95R}). Making a large galaxy--galaxy pair sample across multiple deep MUSE fields overcomes both cosmic variance and sample-size limits, enabling a statistical study of the cool CGM in blindly selected star-forming galaxies and offering a complementary perspective to normal quasar-sightline CGM studies. In this work, we assemble nine deep MUSE archival fields with $\ge 10$\,h of integration, taking advantage of the public catalogue from the MUSE HUDF data release II (DR2; \citeads{2023A&A...670A...4B}) and combining a homogeneous 3D emission-line-based source detection on the other fields. 

This paper is organised as follows. Section~\ref{sec:data_analysis} describes the deep MUSE archival dataset, blind ELG cataloguing, galaxy--galaxy pair selection, spectral stacking methodology, and SED modelling to derive the host properties. In Sect.~\ref{sec:radial_profile}, we present the composite {\MgII} EW radial profiles in physical impact parameter ($b$) and virial-normalised impact parameter ($b / R_{\mathrm{vir}}$), along with their dependencies on host stellar mass, specific star formation rates (sSFRs), and redshift. Section~\ref{sec:covering_fraction} presents the corresponding {\MgII} covering fraction profiles and doublet ratio (DR) analysis. We summarise our key findings in Sect.~\ref{sec:conclusion}. Throughout this paper, we assume a flat $\Lambda\mathrm{CDM}$ cosmology with $\Omega_{\mathrm{m}} = 0.3$, $\Omega_\Lambda = 0.7$, and $H_0 = 70\,\mathrm{km\,s^{-1}\,Mpc^{-1}}$.

\section{Sample and data analysis} \label{sec:data_analysis}
\subsection{Deep MUSE archival fields}
\label{sec:archival_fields}
MUSE on the VLT covers a $1' \times 1'$ field of view (FoV) at $0.2''$ spatial sampling in wide-field mode (WFM) with 1.25\,{\AA}\,$\mathrm{pixel}^{-1}$ dispersion and a resolving power of $R \approx 1770\text{--}3590$ across the full spectral range (\citeads{2010SPIE.7735E..08B}). Nominal mode (WFM-NOAO-N) spans 4750--9350\,{\AA}, whereas adaptive-optics (WFM-AO) observations introduce a sodium laser notch filter blocking $\sim$5820--5970\,{\AA} in nominal mode (WFM-AO-N) and $\sim$5760--6010\,{\AA} in extended mode (WFM-AO-E, extending to 4650\,{\AA}). For uniformity across all nine fields, we restricted our foreground {\MgII} pair selection to the common 4750--9350\,{\AA} range (Sect.~\ref{sec:pair_selection}). To create an untargeted galaxy sample while reaching sufficient continuum S/N in faint background galaxies for {\MgII} absorption stacking, we selected nine deep fields from the ESO MUSE Science Archive with on-source integration times of at least 10\,h. An overview of the observational datasets used in this study is provided in Table~\ref{tab:deep_fields}. Three of these datasets belong to the MUSE HUDF DR2 (\citeads{2023A&A...670A...4B}), which are the 141-h MUSE eXtremely Deep Field (MXDF), the 31-h UDF-10 pointing, and the 10-h $3' \times 3'$ MOSAIC field, for which we directly adopt the public HUDF DR2 catalogue. We further include the ultra-deep 142-h MUDF (\citeads{2019MNRAS.490.1451F}) together with five additional deep archival pointings. We retrieved the reduced MUDF datacube from the ESO Science Archive and reduced the other five by ourselves (see Sect.~\ref{sec:muse_red}). 
We then constructed a homogeneous ELG and redshift catalogue from these six deep fields, using our 3D emission-line-based detection pipeline, as described in Sect.~\ref{sec:elg_cat}. 

\begin{table*}[!t]
\centering
\small
\setlength{\tabcolsep}{10pt}
\caption{Overview of the nine deep MUSE archival fields used in this work, listing the WFM observing mode, full valid footprint area, total integration depth, ESO programme ID, and principal investigator (PI).}
\begin{tabular}{lccccl}
\hline \hline \noalign{\smallskip}
Field & Mode & Area & Depth & Programme ID & PI \\
 &  & ($\mathrm{arcmin}^2$) & (h) &  &  \\
\hline
\noalign{\smallskip}
MUDF\tablefootmark{a} & AO-E & 4.37\tablefootmark{b} & 142 & 1100.A-0528 & Fumagalli, M. \\
\hline
\noalign{\smallskip}
MXDF & AO-N & 1.73\tablefootmark{c} & 141 & 1101.A-0127 & Bacon, R. \\
\hline
\noalign{\smallskip}
\multirow{3}{*}{UDF-10} & \multirow{3}{*}{NOAO-N} & \multirow{3}{*}{1.16\tablefootmark{c}} & \multirow{3}{*}{31} & 094.A-0289 & \multirow{3}{*}{Bacon, R.} \\
 &  &  &  & 095.A-0010 &  \\
 &  &  &  & 096.A-0045 &  \\
\hline
\noalign{\smallskip}
\multirow{3}{*}{Q0422$-$042\tablefootmark{a}} & \multirow{3}{*}{NOAO-N} & \multirow{3}{*}{1.12} & \multirow{3}{*}{21} & 094.A-0396 & \multirow{3}{*}{Lilly, S.} \\
 &  &  &  & 095.A-0708 &  \\
 &  &  &  & 096.A-0345 &  \\
\hline
\noalign{\smallskip}
\multirow{2}{*}{DRC\tablefootmark{a}} & \multirow{2}{*}{NOAO-N} & \multirow{2}{*}{1.50} & \multirow{2}{*}{17} & 295.A-5029 & Oteo, I. \\
 &  &  &  & 0104.A-0379 & Arrigoni Battaia, F. \\
\hline
\noalign{\smallskip}
SDSS\,J2228$+$0110\tablefootmark{a} & NOAO-N & 1.39 & 11 & 095.B-0419 & Roche, N. \\
\hline
\noalign{\smallskip}
MACS0416-B\tablefootmark{a} & NOAO-N & 1.02 & 11 & 094.A-0525 & Bauer, F. \\
\hline
\noalign{\smallskip}
\multirow{5}{*}{SDSS\,J0014$-$0028\tablefootmark{a}} & \multirow{5}{*}{AO-N\tablefootmark{d}} & \multirow{5}{*}{1.09} & \multirow{5}{*}{11} & 095.A-0365 & \multirow{5}{*}{Bouch\'e, N.} \\
 &  &  &  & 096.A-0164 &  \\
 &  &  &  & 0100.A-0089 &  \\
 &  &  &  & 0101.A-0287 &  \\
 &  &  &  & 0102.A-0712 &  \\
\hline
\noalign{\smallskip}
\multirow{3}{*}{MOSAIC} & \multirow{3}{*}{NOAO-N} & \multirow{3}{*}{8.95\tablefootmark{c}} & \multirow{3}{*}{10} & 094.A-0289 & \multirow{3}{*}{Bacon, R.} \\
 &  &  &  & 095.A-0010 &  \\
 &  &  &  & 096.A-0045 &  \\
\hline
\noalign{\smallskip} \hline
\end{tabular}
\tablefoot{All fields were observed in MUSE WFM. Areas give the full valid datacube footprint measured from non-zero finite spaxels. MXDF and UDF-10 are deeper pointings embedded within MOSAIC, giving a full-sample unique survey area of $19.4\,\mathrm{arcmin}^2$. \tablefoottext{a}{We created our own ELG catalogue for these six fields.} \tablefoottext{b}{The region reaching $\ge 10$\,h depth covers $2.39\,\mathrm{arcmin}^2$.} \tablefoottext{c}{From \citetads{2023A&A...670A...4B} DR2 exposure maps, the areas reaching $\ge 10$\,h depth are $1.45$, $1.15$, and $8.33\,\mathrm{arcmin}^2$ for MXDF, UDF-10, and MOSAIC respectively ($0.85\,\mathrm{arcmin}^2$ for MXDF at $\ge 100$\,h).} \tablefoottext{d}{Combines $9.5$\,h of WFM-AO-N observations (0100.A-0089, 0101.A-0287, 0102.A-0712) with $1.75$\,h of archival WFM-NOAO-N frames (095.A-0365, 096.A-0164).}}
\label{tab:deep_fields}
\end{table*}

\subsection{MUSE data reduction}\label{sec:muse_red}

We reduced the five MUSE archive fields apart from MUDF using the ESO MUSE data reduction pipeline (v2.8.1; \citeads{2020A&A...641A..28W}) via esorex. The \texttt{muse\_scibasic} recipe was used to carry out bias subtraction, flat-fielding, illumination correction, wavelength calibration, and geometry calibration. We then applied a custom pixel mask to the calibrated pixel table. We masked pixels within 2~pixels of the slice edge to reduce artefacts at slice boundaries. After that, each exposure was reduced with \texttt{muse\_scipost} to apply flux calibration, perform sky subtraction using 75\% of the lowest-flux spaxels, and run the deepfield self-calibration algorithm to correct residual flat-field and slice-to-slice illumination variations, producing initial data cubes and reconstructed SDSS $r$-band FoV images. The $r$-band FoV images were used to spatially align the different exposures using the \texttt{muse\_exp\_align} recipe. This process also generated a preview image. A custom sky mask was constructed using the preview image by retaining only spaxels with fluxes between the 5th and 95th percentiles to exclude both bright continuum sources and low-signal edge regions. Subsequently, a second pass of \texttt{muse\_scipost} was executed on each exposure with the same sky-modelling and self-calibration settings, incorporating the derived spatial offsets, custom sky mask, and common output WCS grid so that every exposure was resampled onto an identical spatial spectral grid. Finally, to avoid the high memory requirements of \texttt{muse\_exp\_combine}, the aligned individual cubes were combined into the final science data cube and exposure map using \texttt{CubeList.combine} in the MUSE Python Data Analysis Framework (\texttt{MPDAF}; \citeads{2016ascl.soft11003B}), applying an iterative $5\sigma$-clipped mean with the median absolute deviation (MAD) as the dispersion estimator.

\subsection{ELG catalogue} \label{sec:elg_cat}
For the six archival fields outside the MUSE HUDF, we constructed a homogeneous catalogue of ELGs, while still retaining passive galaxies identifiable via continuum absorption features, using the updated version of Line Source Detection and Cataloguing (\texttt{LSDCat2.0}; \citeads{2017A&A...602A.111H}; \citeads{2023AN....34420091H}) software package. Prior to source detection, we implemented three pre-processing steps to each archival datacube to suppress false detections due to systematics in the data and calibrate noise properties. First, we applied the Zurich Atmosphere Purge (\texttt{ZAP2.1}\footnote{\href{https://github.com/musevlt/zap}{https://github.com/musevlt/zap}}; \citeads{2016MNRAS.458.3210S}) to remove residual sky-subtraction features with default \texttt{ZAP2.1} parameters except for setting the median continuum filter width to \texttt{cfwidthSP} $= 35$ pixels. Second, because spatial and spectral resampling during MUSE data reduction introduces correlated noise that causes the formal ESO pipeline variance to underestimate the true noise, we replaced the pipeline variance cube with an empirically calibrated effective variance cube computed with \texttt{muse-functions}\footnote{\href{https://github.com/astrobellatrix/muse-functions}{https://github.com/astrobellatrix/muse-functions}} (\citeads{2019A&A...624A.141U}). Third, we removed bright continuum sources by subtracting a spectrally median-filtered cube from the datacube following \citetads{2017A&A...602A.111H}. We then ran \texttt{LSDCat2.0} on the continuum-subtracted cubes, applying a 3D matched filter approach followed by S/N thresholding for source detection (e.g. \citeads{2019A&A...624A.141U}). Following the guidelines of \citetads{2017A&A...602A.111H}, we adopted a detection threshold of $\mathrm{S/N} = 8$ and kept all other spatial and spectral filter parameters at their default values to prioritise catalogue ELG purity and ensure uniform, automated processing across all fields.

To extract one-dimensional (1D) spectra of the detected sources, we utilised \texttt{MPDAF}. We ran the MUSE Line Emission Tracker (\texttt{MUSELET}; \citeads{2016ascl.soft11003B}) on the MUSE cubes and cross-matched its detections with our \texttt{LSDCat2.0} catalogue. For all matched sources, we extracted 1D spectra using the corresponding \texttt{MUSELET} segmentation maps.

Redshifts were determined using the Manual and Automatic Redshifting Software (\texttt{MARZ}; \citeads{2016A&C....15...61H}), which has been widely adopted in deep MUSE surveys including the MUSE HUDF (\citeads{2017A&A...608A...2I}; \citeads{2023A&A...670A...4B}) and MUSE-Wide (\citeads{2019A&A...624A.141U}). \texttt{MARZ} adapts the \texttt{AUTOZ} cross-correlation algorithm (\citeads{2014MNRAS.441.2440B}) to match observed spectra against 12 built-in stellar, galaxy, and quasar templates. We also added a high-redshift Lyman-break galaxy composite template from \citetads{2003ApJ...588...65S}. Every automatic \texttt{MARZ} fit was visually inspected and assigned a quality operator (QOP) based on the best-matching template. We assigned $\mathrm{QOP} = 4$ (`great') when at least two distinct spectral features are detected, including a resolved {\OII}\,$\lambda\lambda$3727.09, 3729.87 doublet. We marked $\mathrm{QOP} = 3$ (`good') when the redshift is anchored by a single prominent emission line (typically Ly$\alpha$ or blended {\OII} doublet) supported by continuum shape or weaker features. We placed $\mathrm{QOP} = 2$ (`possible') when only a single marginal emission line is available. $\mathrm{QOP} = 1$ (`unknown') is assigned when no reliable redshift can be determined. Besides, we set $\mathrm{QOP} = 6$ for residual Galactic stars. Across the six non-MUSE-HUDF fields, 789 detected sources were inspected, and retaining extragalactic sources with $\mathrm{QOP} \ge 2$ plus excluding stars ($\mathrm{QOP} = 6$) and objects matched to the quasar template yields 535 galaxies. Combining this sample with 1697 galaxies from the public MUSE HUDF DR2 catalogue (\citeads{2023A&A...670A...4B}), selected with $\mathrm{ZCONF} \ge 2$ and $z > 0.1$ after excluding four identified AGNs in their sample, we produced a final master catalogue of 2232 galaxies across the nine deep MUSE fields, including the source X-Y position (in pixels) and sky coordinates (RA and Dec. in degrees), best-fit template, and spectroscopic redshift.

\subsection{Galaxy--galaxy pair selection} \label{sec:pair_selection}
To probe the cool {\MgII} CGM of foreground galaxies in absorption against background galaxy continua, we constructed a projected foreground--background galaxy pair sample from our master galaxy catalogue across the nine deep MUSE fields. Each extragalactic, non-quasar source in the catalogue was considered as a candidate foreground galaxy at redshift $z_{\mathrm{fore}}$, and we searched the same MUSE field for higher-redshift background galaxies ($z_{\mathrm{back}} > z_{\mathrm{fore}}$) within a projected physical impact parameter of $b \le 100$\,kpc evaluated at $z_{\mathrm{fore}}$. This $b$ upper limit corresponds to an angular separation of $12.2''$ at the foreground sample median redshift $z_{\mathrm{fore}} = 1.10$.

We required the expected observed wavelength of the foreground {\MgII} doublet to fall within the MUSE spectral coverage ($\lambda_{\mathrm{MUSE,min}} = 4750\,\text{\AA}$ to $\lambda_{\mathrm{MUSE,max}} = 9350\,\text{\AA}$). In addition, because galaxies residing in the same group environment exhibit enhanced and kinematically broadened {\MgII} absorption due to halo superposition (\citeads{2018ApJ...869..153N}; \citeads{2021MNRAS.508.4573D}), we excluded physically associated pairs by requiring a minimum line-of-sight velocity separation of $500\,\mathrm{km\,s^{-1}}$. Finally, to avoid contamination from the Ly$\alpha$ forest of the background galaxy, we required the foreground {\MgII} doublet to lie redward of the background galaxy's Ly$\alpha$ transition. In summary, a foreground--background pair within the same field must satisfy:
\begin{enumerate}
\item $b \le 100\,\mathrm{kpc}$ in projected physical distance at $z_{\mathrm{fore}}$;
\item $\dfrac{\lambda_{\mathrm{MUSE,min}}}{\lambda_{\MgII}} - 1 < z_{\mathrm{fore}} < \dfrac{\lambda_{\mathrm{MUSE,max}}}{\lambda_{\MgII}} - 1$ (corresponding to $0.70 < z_{\mathrm{fore}} < 2.34$), where $\lambda_{\MgII} = 2799.94\,\text{\AA}$ is the vacuum central wavelength of the {\MgII} doublet;
\item $\Delta v = c\,\dfrac{z_{\mathrm{back}} - z_{\mathrm{fore}}}{1 + z_{\mathrm{fore}}} > 500\,\mathrm{km\,s^{-1}}$, where $c$ is the speed of light, ensuring that the background galaxy lies behind the foreground halo and outside its local group environment;
\item $(1 + z_{\mathrm{fore}})\,\lambda_{\MgII} > (1 + z_{\mathrm{back}})\,\lambda_{\mathrm{Ly}\alpha}$, where $\lambda_{\mathrm{Ly}\alpha} = 1215.24\,\text{\AA}$ is the vacuum rest wavelength of Ly$\alpha$.
\end{enumerate}

Applying these selection criteria across the nine deep MUSE fields yields a total of 7057 foreground--background galaxy pairs prior to continuum S/N filtering (see Sect.~\ref{sec:MgII_stacking} below), comprising 697 unique foreground galaxies ($0.70 \le z_{\mathrm{fore}} \le 2.34$) and 1470 unique background galaxies ($0.73 \le z_{\mathrm{back}} \le 6.09$).

\subsection{{\MgII} absorption spectral stacking} \label{sec:MgII_stacking}
Because individual background galaxies in our sample typically have low continuum S/N, we utilised spectral stacking across foreground--background pairs to measure the statistical {\MgII} absorption profile of the cool CGM (e.g. \citeads{2011ApJ...743...10B}; \citeads{2022A&A...666A..56M}; \citeads{2025ApJ...981...81C}). Prior to stacking, each paired background galaxy spectrum was continuum-normalised to remove intrinsic spectral slope and small-scale background features while preserving any foreground {\MgII} absorption signal. Specifically, we first converted observed air wavelengths to vacuum wavelengths based on \citetads{1991ApJS...77..119M}, and shifted the spectrum into the rest frame of the foreground galaxy, $\lambda_{\mathrm{rest}} = \lambda_{\mathrm{vac}} / (1 + z_{\mathrm{fore}})$. Following \citetads{2016A&C....15...61H} and \citetads{2025ApJ...981...81C}, we fitted the global continuum with a sixth-degree polynomial while masking the foreground {\MgII} core region ($2792\,\text{\AA} \le \lambda_{\mathrm{rest}} \le 2808\,\text{\AA}$) to prevent self-subtraction, and then applied a 71-pixel sliding median filter to the polynomial-normalised spectrum to remove residual intermediate-scale structures (\citeads{2013ApJ...770..130Z}; \citeads{2025ApJ...981...81C}).

From each continuum-normalised background spectrum, we extracted a rest-frame $100\,\text{\AA}$ cutout centred on the {\MgII} doublet ($\lambda_{\MgII} = 2799.94\,\text{\AA}$), spanning 2749.94--2849.94\,{\AA}. We linearly interpolated both the normalised flux and variance onto a common rest-frame wavelength grid with a step of $\Delta\lambda = 1.25\,\text{\AA}$. To avoid injecting pure noise or incomplete profiles into the composites, we computed the median continuum S/N across the line-free regions ([2749.94, 2789.94]\,{\AA} and [2809.94, 2849.94]\,{\AA}) and discarded cutouts with $\mathrm{S/N} \le 1$. We further excluded cutouts containing masked pixels within the 2780--2820\,{\AA} doublet fitting window. These quality cuts yield a final sample of 2368 valid foreground--background galaxy pairs (i.e. background sightline cutouts), probing 538 unique foreground galaxies against 516 unique background galaxies.

We combined the normalised spectral cutouts in each subsample using a weighted mean, assigning each sightline $i$ a weight:
\begin{equation}
w_i = \frac{1}{(\mathrm{S/N})_i^{-2} + 0.1^2},
\end{equation}
where the $0.1^2$ floor prevents rare, high-S/N background continua from dominating the composite stack. Because a single foreground galaxy can be probed by multiple background sightlines within the same bin or across different bins, we estimate the $1\sigma$ uncertainties on the composite spectra via cluster bootstrapping, resampling unique foreground galaxies with replacement over 1000 iterations. In each bin containing $N_{\mathrm{fg}}$ unique foreground galaxies, we draw $N_{\mathrm{fg}}$ hosts randomly with replacement and carry all background sightlines paired with each selected host into the mock weighted-mean stack. Resampling by foreground halo rather than by individual pair preserves correlations between sightlines probing the same CGM.

\subsection{Physical properties of galaxies} \label{sec:galaxy_properties}
Previous quasar/galaxy-sightline surveys have shown that circumgalactic {\MgII} absorption strength and covering fraction depend not only on projected distance $b$, but also strongly on the host galaxy's stellar mass, star-formation activity, and dark matter halo scale (\citeads{2011ApJ...743...10B}; \citeads{2013ApJ...763L..42C}; \citeads{2020ApJ...897...97L}; \citeads{2021MNRAS.508.4573D}; \citeads{2025ApJ...981...81C}). To disentangle how the cool CGM varies with stellar mass ($M_\star$), star formation rate (SFR), and specific SFR ($\mathrm{sSFR} \equiv \mathrm{SFR}/M_\star$), and to compare our results with traditional quasar/galaxy-sightline studies, we derived physical properties for our foreground galaxy sample using spectral energy distribution (SED) modelling.

For sources from the MUSE HUDF DR2 catalogue (\citeads{2023A&A...670A...4B}), we adopted their published \texttt{Prospector} (\citeads{2021ApJS..254...22J}) estimates (\texttt{MASS\_PRO} and \texttt{SFR\_PRO}, averaged over the past 100\,Myr), derived by fitting 11-band \textit{HST} photometry from the R15 catalogue (\citeads{2015AJ....150...31R}). Thirty-two HUDF DR2 foreground galaxies lack broadband SED counterparts and have no derived physical parameters, reducing the full-sample unique foreground ELGs from 538 to 506 for the host-property and virial-scaled analyses.

\begin{figure*}[t!]
\centering
\resizebox{\hsize}{!}{\includegraphics{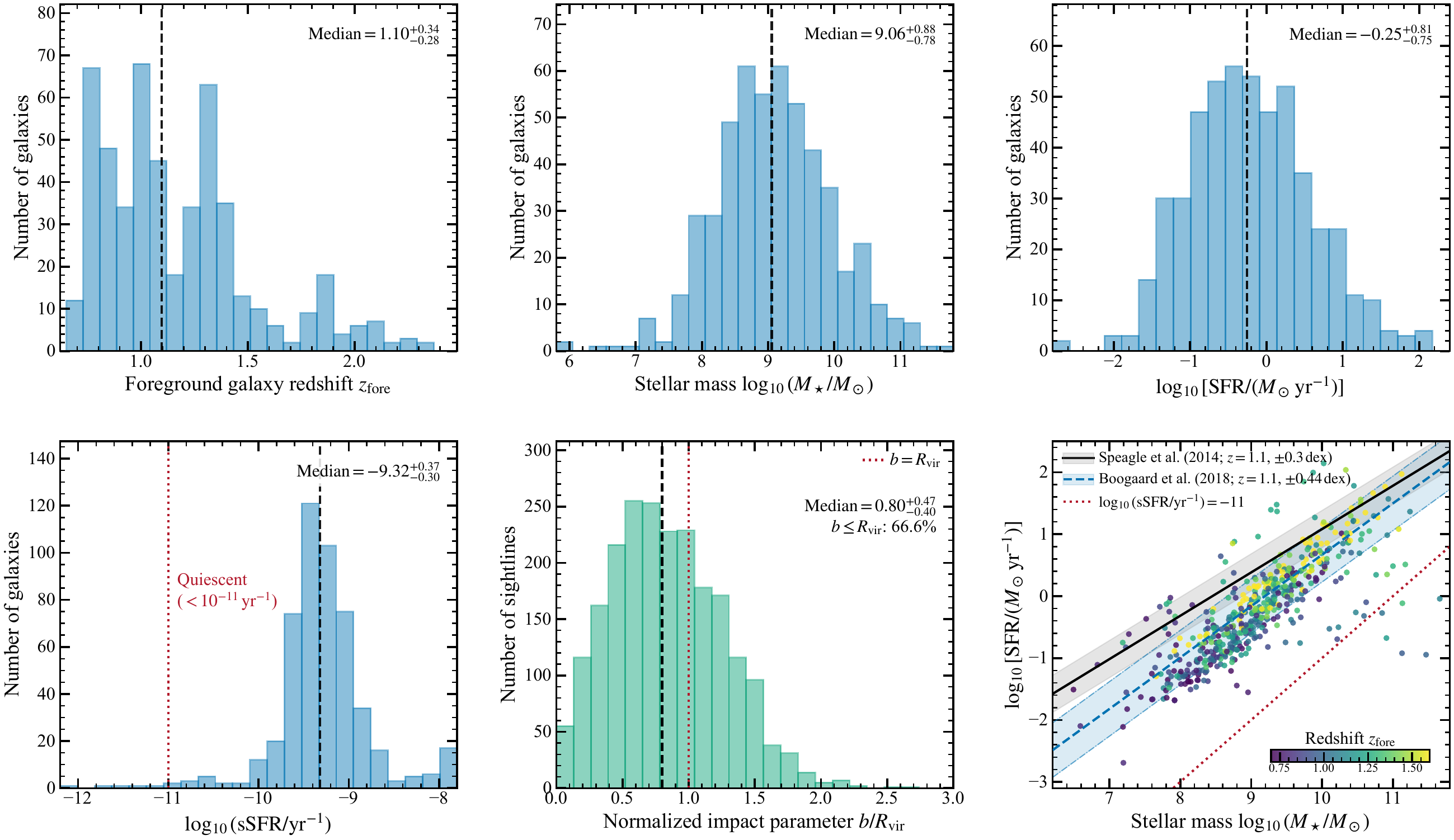}}
\caption{Physical demographics of 506 unique foreground galaxies in our sample. Panels show the foreground galaxy redshift distribution $z_{\mathrm{fore}}$, stellar mass distribution $\log_{10}[M_\star/M_\odot]$, $\log_{10}[\mathrm{SFR}/(M_\odot\,\mathrm{yr}^{-1})]$, specific SFR distribution $\log_{10}[\mathrm{sSFR}/\mathrm{yr}^{-1}]$ with the $10^{-11}\,\mathrm{yr}^{-1}$ quiescent threshold in a dotted line, virial-normalised impact parameter $b / R_{\mathrm{vir}}$ distribution of the sightlines probing these 506 halos, and the $\mathrm{SFR}\text{--}M_\star$ relation colour-coded by $z_{\mathrm{fore}}$ against the \citetads{2014ApJS..214...15S} result in a solid line with $\pm 0.3$\,dex scatter and MUSE HUDF \citetads{2018A&A...619A..27B} main-sequence fits at $z = 1.1$ in a dashed line with $\pm 0.44$\,dex intrinsic scatter. Median values (vertical dashed lines) and 16th--84th percentile ranges are indicated in each histogram.}
\label{fig:galaxy_demographics}
\end{figure*}

For foreground galaxies in our six non-MUSE-HUDF archival fields, where homogeneous multi-band infrared photometry is not available, we derived $M_\star$ and SFRs by fitting the flux-calibrated 1D MUSE spectra ($\lambda_{\mathrm{rest}} \ge 912\,\text{\AA}$) with \texttt{Bagpipes} (\citeads{2018MNRAS.480.4379C, 2019MNRAS.490..417C}). We adopted the 2016 version of \citetads{2003MNRAS.344.1000B} stellar population synthesis models with a \citetads{2001MNRAS.322..231K} initial mass function and a seven-bin non-parametric continuity star-formation history with a Student-$t$ smoothness prior, following \citetads{2019ApJ...876....3L} and \citetads{2023A&A...670A...4B}. The seven lookback time bins span $0\text{--}30$\,Myr, $30\text{--}100$\,Myr, four logarithmically equal-spaced intermediate bins, and a primordial bin covering 85\%--100\% of the age of the Universe at the galaxy's redshift. Total formed stellar mass was sampled log-uniformly over $\log_{10}[M_{\mathrm{formed}}/M_\odot] \in [6.0, 15.0]$, dust attenuation was modelled with the \citetads{2000ApJ...533..682C} law ($0\,\mathrm{mag} \le A_V \le 3\,\mathrm{mag}$), and nebular continuum and line emission were included via \texttt{Cloudy} grids (\citeads{2017RMxAA..53..385F}) with $\log_{10} U \in [-4.0, -1.0]$. Stellar and gas-phase metallicities were tied and sampled over $\log_{10}[Z/Z_\odot] \in [-3.0, 0.4]$, and the stellar velocity dispersion was varied over $50\text{--}400\,\mathrm{km\,s^{-1}}$ to account for instrumental and internal broadening. Posteriors were sampled using \texttt{Nautilus} (\citeads{2023MNRAS.525.3181L}), adopting the 50th-percentile surviving stellar mass $M_\star$ and 100\,Myr-averaged SFR for our subsequent analyses.

To compute dark matter halo masses ($M_{\mathrm{h}}$) and virial radii ($R_{\mathrm{vir}}$), we inverted the redshift-dependent stellar-to-halo mass relation of \citetads{2013MNRAS.428.3121M}, with fitted parameters from their \linkadspage{2013MNRAS.428.3121M}{8}{Table~1}:
\begin{equation} \label{eq:stellar_to_halo}
M_\star(M_{\mathrm{h}}, z) = 2 N(z) \, M_{\mathrm{h}} \left[ \left( \frac{M_{\mathrm{h}}}{M_1(z)} \right)^{-\beta(z)} + \left( \frac{M_{\mathrm{h}}}{M_1(z)} \right)^{\gamma(z)} \right]^{-1},
\end{equation}
where normalisation $N$, slopes $\beta$ and $\gamma$, and characteristic halo mass $\log_{10} M_1$ evolve linearly with expansion factor $a = (1+z)^{-1}$ as $P(z) = P_0 + P_1(1-a)$. Following \citetads{1998ApJ...495...80B}, the virial radius is then:
\begin{equation}
R_{\mathrm{vir}} = \left( \frac{3 M_{\mathrm{h}}}{4\pi \, \Delta_{\mathrm{c}}(z) \, \rho_{\mathrm{crit}}(z)} \right)^{1/3},
\end{equation}
with $\rho_{\mathrm{crit}}(z) = 3 H^2(z)/(8\pi G)$ and spherical-collapse virial overdensity $\Delta_{\mathrm{c}}(z) = 18\pi^2 + 82\,[\Omega_{\mathrm{m}}(z) - 1] - 39\,[\Omega_{\mathrm{m}}(z) - 1]^2$, where $\Omega_{\mathrm{m}}(z) = \Omega_{\mathrm{m},0}(1+z)^3 / [\Omega_{\mathrm{m},0}(1+z)^3 + \Omega_\Lambda]$. This enables scaling projected separations of our galaxy--galaxy pairs into virial coordinates, $b / R_{\mathrm{vir}}$.

Figure~\ref{fig:galaxy_demographics} summarises the physical properties of the 506 unique foreground galaxies derived from SED fitting. The foreground host sample spans $z_{\mathrm{fore}} = 0.71$--2.32 (median $1.10^{+0.34}_{-0.28}$, where the quoted bounds denote the 16th--84th percentile range here and throughout this section) and extends deep into the dwarf-galaxy regime ($\log_{10}[M_\star/M_\odot] = 5.89$--11.66, with a median of $9.06^{+0.88}_{-0.78}$), corresponding to a median dark matter halo mass of $\log_{10}[M_{\mathrm{h}}/M_\odot] = 11.30^{+0.48}_{-0.43}$ and virial radius $R_{\mathrm{vir}} = 83.64^{+35.46}_{-19.83}$\,kpc, with 66.6\% of the 2177 associated background sightlines probing within $b \le R_{\mathrm{vir}}$ (median $b / R_{\mathrm{vir}} = 0.80^{+0.47}_{-0.40}$). Foreground galaxies exhibit median $\log_{10}[\mathrm{SFR}/(M_\odot\,\mathrm{yr}^{-1})] = -0.25^{+0.81}_{-0.75}$ and $\log_{10}[\mathrm{sSFR}/\mathrm{yr}^{-1}] = -9.32^{+0.37}_{-0.30}$, and 95.3\% of the foreground sample lie at $\log_{10}[\mathrm{sSFR}/\mathrm{yr}^{-1}] \ge -10.0$ and only 1.2\% fall in the quiescent regime ($< 10^{-11}\,\mathrm{yr}^{-1}$). Compared with the MUSE HUDF SFMS of \citetads{2018A&A...619A..27B} evaluated at our sample median redshift, the sample shows an offset of $-0.14$\,dex, confirming that our stacked {\MgII} profiles trace typical SFMS halos around $z \sim 1$. The significant offset from the \citetads{2014ApJS..214...15S} result, also observed in \citetads{2023A&A...670A...4B} and discussed by \citetads{2022ApJ...936..165L}, can arise from adopting nonparametric star-formation histories. Using these host measurements, we group the sightlines into subsamples for stacking and examine how {\MgII} absorption depends on host galaxy properties.

\subsection{{\MgII} equivalent width and covering fraction}
\label{sec:ew_fcov}
To measure the rest-frame absorption strength of the {\MgII} doublet, we fitted each continuum-normalised composite spectrum $F(\lambda)$ over the rest-frame vacuum window $2780 \le \lambda \le 2820\,\text{\AA}$ with a double-Gaussian profile, following \citetads{2018Natur.554..493L}:
\begin{equation}
    F(\lambda) = C + A_{2796} \exp\!\left[-\frac{(\lambda - \mu_{2796})^2}{2\sigma_{2796}^2}\right] + A_{2803} \exp\!\left[-\frac{(\lambda - \mu_{2803})^2}{2\sigma_{2803}^2}\right],
\end{equation}
where $C \approx 1$ accounts for any residual local continuum offset, and $A_{2796}, A_{2803} \le 0$ are the absorption amplitudes. Because both transitions arise from the same absorbing gas, we tied the centroid wavelength and line width of {\MgII}\,$\lambda 2803$ to those of {\MgII}\,$\lambda 2796$ via the laboratory vacuum wavelength ratio $r_\lambda = \lambda_{2803}/\lambda_{2796}$ (with $\lambda_{2796} = 2796.35\,\text{\AA}$ and $\lambda_{2803} = 2803.53\,\text{\AA}$), and hence $\mu_{2803} = r_\lambda \mu_{2796}$ and $\sigma_{2803} = r_\lambda \sigma_{2796}$. From the best-fit parameters, we computed the rest-frame equivalent widths (REWs) of the individual components as $W_{\lambda 2796} = -\sqrt{2\pi}\,A_{2796}\sigma_{2796}/C$ and $W_{\lambda 2803} = -\sqrt{2\pi}\,A_{2803}\sigma_{2803}/C$, together with the total doublet REW $W_{\MgII} \equiv W_{\lambda 2796} + W_{\lambda 2803}$ and the doublet ratio $\mathrm{DR} \equiv W_{\lambda 2796} / W_{\lambda 2803}$. The $1\sigma$ uncertainties on all quantities were derived from the standard deviation of fits across the 1000 cluster-bootstrap realisations of each stack. Stacks with $W_{\lambda 2796}$ $\mathrm{S/N} < 1.5$ are treated as non-detections, for which we report conservative $2\sigma$ upper limits.

The {\MgII} covering fraction, $f_c$, describes the fraction of background sightlines within a given impact parameter bin that exhibit {\MgII}\,$\lambda 2796$ absorption above a certain REW threshold. Because individual background galaxy spectra in our sample have low continuum S/N, directly counting individual detections ($f_c = N_{\mathrm{det}}/N_{\mathrm{tot}}$; \citeads{2013ApJ...776..115N}; \citeads{2014ApJ...784..108B}; \citeads{2026ApJ..1012...55L}) would be biased by continuum noise spikes. Instead, we estimated the covering fraction of strong {\MgII} absorbers ($W_{\lambda 2796} > 0.4\,\text{\AA}$) from the mean stacked EW following \citetads{2018ApJ...866...36L} and \citetads{2025ApJ...981...81C}:
\begin{equation}
    W_{\lambda 2796}(b) \approx f_c\!\left(W_{\lambda 2796} > 0.4\,\text{\AA},\, b\right) \times \hat{W}_{\lambda 2796},
\end{equation}
where $W_{\lambda 2796}(b)$ is the stacked EW measured in each impact parameter bin, and $\hat{W}_{\lambda 2796} \approx 1.0\,\text{\AA}$ is the mean REW of individual absorbers with $W_{\lambda 2796} \ge 0.4\,\text{\AA}$ along random quasar sightlines, derived from the absorber incidence rate $\mathrm{d}^2N / \mathrm{d}W\mathrm{d}z$ (\citeads{2013ApJ...770..130Z}; \citeads{2018ApJ...866...36L}; \citeads{2025ApJ...981...81C}), with $1\sigma$ uncertainties propagated directly from the bootstrap uncertainty on $W_{\lambda 2796}(b)$.

\section{Results}

\subsection{{\MgII} absorption profile and its dependence on galaxy properties}
\label{sec:radial_profile}
The radial decline of {\MgII} equivalent width with projected distance from a foreground host galaxy provides a fundamental constraint on the spatial extent and column-density distribution of the cool CGM. Using our untargeted sample of foreground--background galaxy pairs across nine deep MUSE fields, we first measure the composite {\MgII} absorption profile in both physical ($b$) and virial-normalised ($b / R_{\mathrm{vir}}$) coordinates (Sect.~\ref{sec:profile_coords}), and subsequently examine its dependence on host stellar mass (Sect.~\ref{sec:mgii_stellar_mass}), star-formation activity (Sect.~\ref{sec:mgii_sfr}), and redshift (Sect.~\ref{sec:mgii_redshift}).

\subsubsection{{\MgII} absorption profile in physical and virial-normalised coordinates}
\label{sec:profile_coords}
\begin{figure}[t!]
\centering
\resizebox{\hsize}{!}{\includegraphics{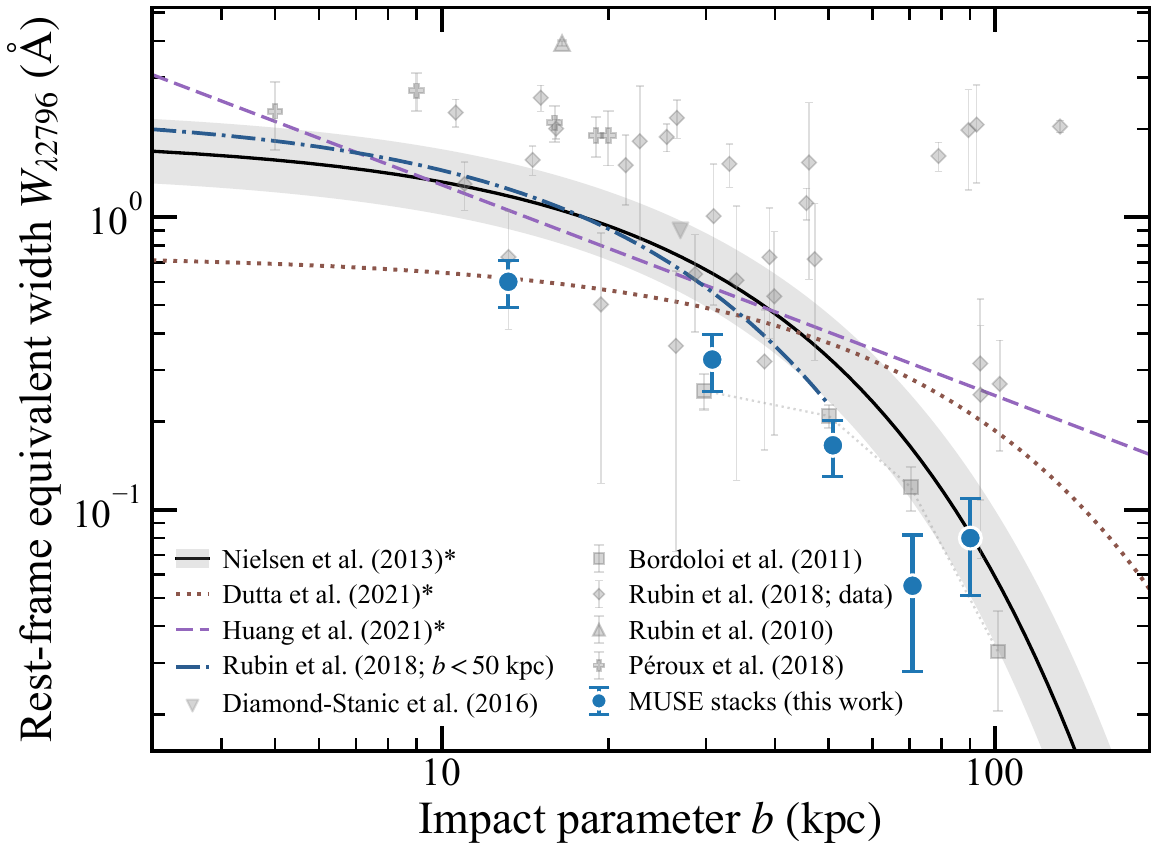}}\\[0.5ex]
\resizebox{\hsize}{!}{\includegraphics{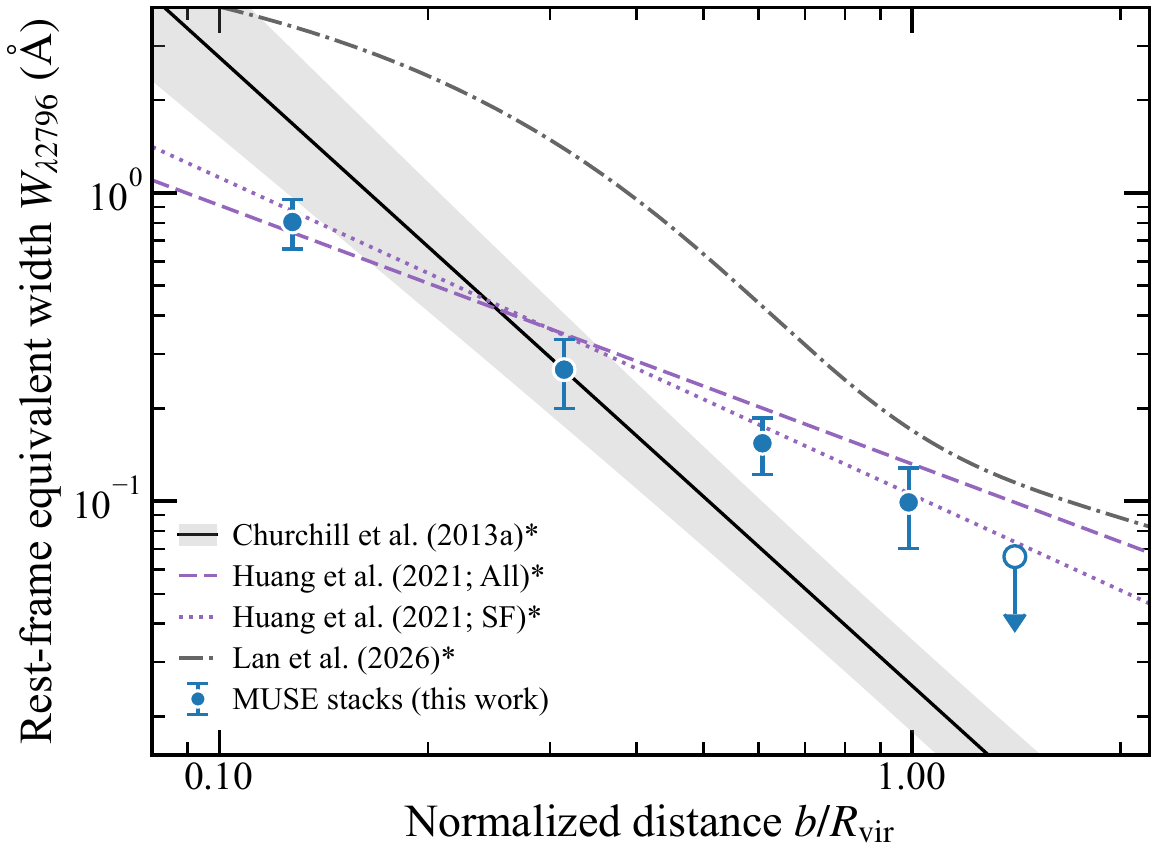}}
\caption{Rest-frame {\MgII}\,$\lambda$2796 EW ($W_{\lambda 2796}$) versus projected physical impact parameter $b$ (\textit{top}) and virial-normalised distance $b / R_{\mathrm{vir}}$ (\textit{bottom}). Filled blue circles show our MUSE stacked measurements with $1\sigma$ bootstrap uncertainties. Quasar-sightline studies are marked with an asterisk ($*$).
\textit{Top:} Comparison with quasar-sightline radial fits (\citeads{2013ApJ...776..115N}, with $1\sigma$ envelope; \citeads{2021MNRAS.502.4743H}; \citeads{2021MNRAS.508.4573D}), background-galaxy sightline measurements (\citeads{2010ApJ...712..574R}; \citeads{2011ApJ...743...10B}; \citeads{2016ApJ...824...24D}; \citeads{2018MNRAS.479L..50P}; \citeads{2018ApJ...853...95R}), and the $b < 50$\,kpc galaxy-pair fit of \citetads{2018ApJ...853...95R}.
\textit{Bottom:} Comparison in virial coordinates with the fits of \citetads{2013ApJ...763L..42C} with $1\sigma$ envelope, \citetads{2021MNRAS.502.4743H} fits from isolated full and star-forming samples, and DESI ELG results \citepads{2026ApJ..1012...55L}. The open circle with a downward arrow marks the $2\sigma$ upper limit for the non-detection.}
\label{fig:W2796_vs_b}
\end{figure}

\begin{figure}[th]
\centering
\resizebox{\hsize}{!}
{\includegraphics{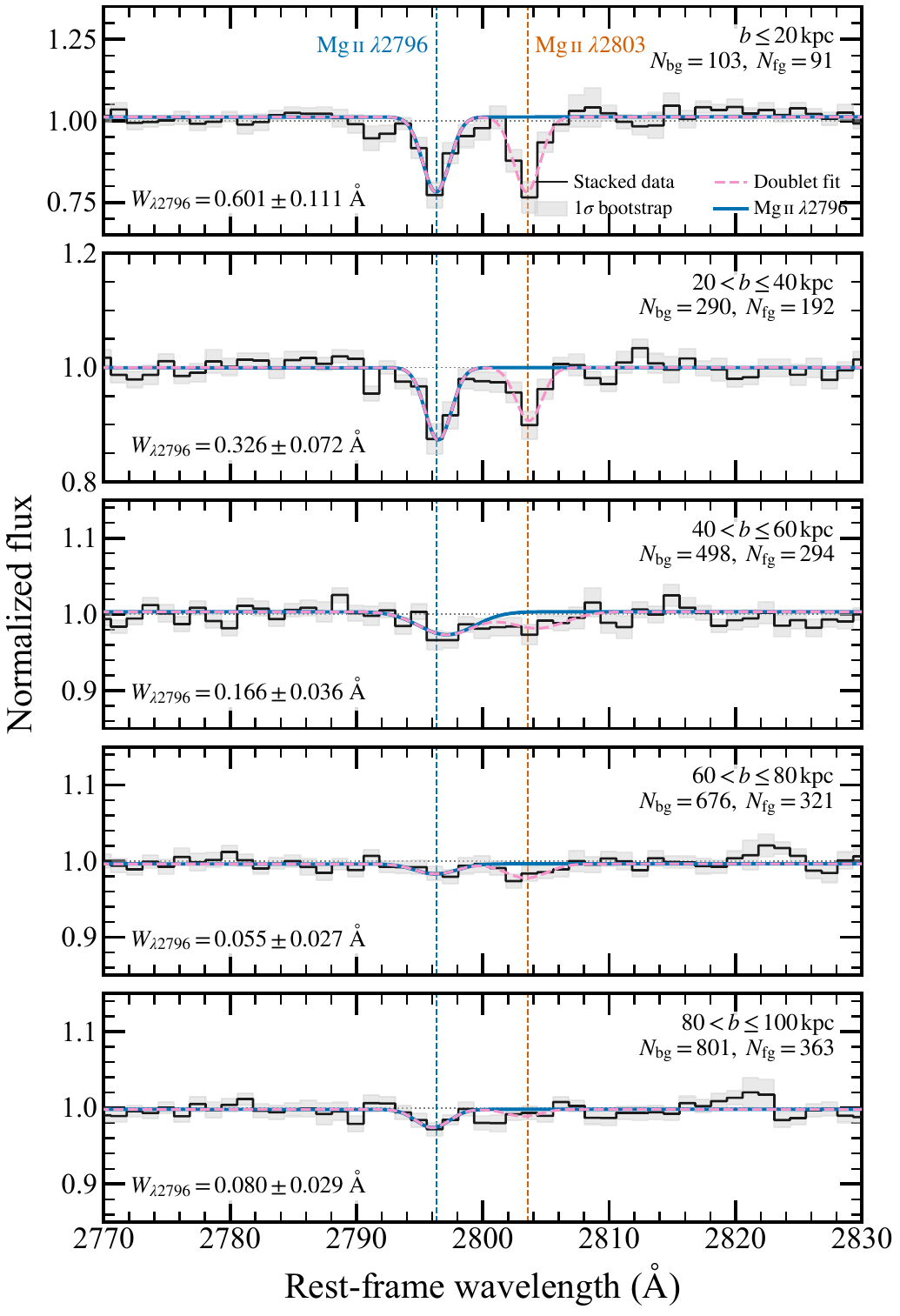}}
\caption{Continuum-normalised composite spectra of the {\MgII}\,$\lambda\lambda 2796, 2803$ absorption doublet in five projected impact parameter bins from $b \le 20$\,kpc (\textit{top}) to $80\,\mathrm{kpc} < b \le 100\,\mathrm{kpc}$ (\textit{bottom}). Black steps and grey shaded bands show the weighted-mean stacked rest-frame spectrum and $1\sigma$ uncertainties. Pink dashed and blue solid curves show the best-fit double-Gaussian model and the {\MgII}\,$\lambda 2796$ component, respectively.
}
\label{fig:MgII_profile}
\end{figure}

To characterise the average spatial distribution of cool CGM gas around our untargeted MUSE galaxy sample, we stack the continuum-normalised background galaxy spectra in five projected impact parameter bins of width 20\,kpc spanning $0\,\mathrm{kpc} < b \le 100\,\mathrm{kpc}$. In each composite spectrum, the measured REWs are summarised in Table~\ref{tab:mgii_radial_profile}. We also include the sightline statistics in Table~\ref{tab:mgii_radial_profile} and plot the $W_{\lambda 2796}$ against the impact parameter in the top panel of Fig.~\ref{fig:W2796_vs_b}. The resulting composite spectra and double-Gaussian fits are displayed in Fig.~\ref{fig:MgII_profile}.

\begin{table}[t]
\centering
\small
\setlength{\tabcolsep}{3.3pt}
\caption{Circumgalactic {\MgII} absorption strength in different bins of projected impact parameter $b$ measured in kpc and virial-normalised distance $b / R_{\rm vir}$.}
\label{tab:mgii_radial_profile}
\begin{tabular}{ccccc}
\hline\hline
Bin range & Sample mean & $N_{\rm los}\,(N_{\rm fg})$ & $W_{\lambda 2796}$ & $W_{\MgII}$ \\
 & & & (\AA) & (\AA) \\
\hline
\addlinespace[0.3ex]
\multicolumn{5}{c}{Projected impact parameter $b$ (kpc)} \\[0.3ex] \hline
\addlinespace[0.3ex]
0--20   & 13.2 & 103 (91)  & $0.601 \pm 0.111$ & $1.202 \pm 0.215$ \\
20--40  & 30.8 & 290 (192) & $0.326 \pm 0.072$ & $0.566 \pm 0.129$ \\
40--60  & 50.9 & 498 (294) & $0.166 \pm 0.036$ & $0.286 \pm 0.066$ \\
60--80  & 70.9 & 676 (321) & $0.055 \pm 0.027$ & $0.131 \pm 0.042$ \\
80--100 & 90.2 & 801 (363) & $0.080 \pm 0.029$ & $0.111 \pm 0.045$ \\
\hline
\addlinespace[0.3ex]
\multicolumn{5}{c}{Virial-normalised distance $b / R_{\rm vir}$} \\[0.3ex] \hline
\addlinespace[0.3ex]
0.0--0.2 & 0.13 & 127 (76)  & $0.805 \pm 0.147$ & $1.536 \pm 0.246$ \\
0.2--0.4 & 0.31 & 221 (153) & $0.267 \pm 0.067$ & $0.500 \pm 0.126$ \\
0.4--0.8 & 0.61 & 742 (336) & $0.154 \pm 0.032$ & $0.328 \pm 0.051$ \\
0.8--1.2 & 0.99 & 640 (297) & $0.099 \pm 0.029$ & $0.185 \pm 0.040$ \\
1.2--1.8 & 1.41 & 411 (142) & $< 0.066$ & $< 0.112$ \\
\hline
\end{tabular}
\tablefoot{$N_{\rm los}$ is the number of stacked background sightlines, and $N_{\rm fg}$ is the number of unique foreground galaxies contributing to each bin. $2\sigma$ upper limits are reported for the non-detections.}
\end{table}

As shown in Fig.~\ref{fig:W2796_vs_b}, $W_{{\lambda}2796}$ decreases monotonically with increasing projected distance from the host galaxy. We also compare our results with literature measurements from both background quasar sightlines and background galaxy sightlines. Compared to empirical relations from classic quasar-absorber surveys (\citeads{2013ApJ...776..115N}; \citeads{2021MNRAS.502.4743H}), our stacked $W_{{\lambda}2796}$ values at $b < 40$\,kpc lie systematically lower by $\sim$0.2--0.4\,dex. Similarly, individual background galaxy sightline detections at $b \lesssim 50$\,kpc (\citeads{2010ApJ...712..574R}; \citeads{2016ApJ...824...24D}; \citeads{2018MNRAS.479L..50P}; \citeads{2018ApJ...853...95R}) mostly show a higher EW distribution than ours, shown as light-shaded symbols in the upper panel of Fig.~\ref{fig:W2796_vs_b}. This is clearer when we compare our measurements with the \citetads{2018ApJ...853...95R} relation fitted only from galaxies within 50\,kpc represented by the blue dash-dotted line. Such a difference can be attributed to the fact that individual detections in continuum-faint galaxy spectra require higher absorption EWs and typically probe more massive galaxies (e.g. median $\log_{10}[M_\star / M_\odot] \approx 9.9$ in \citeads{2018ApJ...853...95R}). By contrast, our measurements of inner bins ($b < 40$\,kpc) agree within $1\sigma$ with the fitted profile of \citetads{2021MNRAS.508.4573D}, derived from blind IFU and grism quasar-absorber surveys, without preselecting target galaxies. This agreement reflects the difference in the underlying host galaxy demographics, where the classic quasar-absorber surveys predominantly sample brighter, more massive galaxies ($\log_{10}[M_\star / M_\odot] \approx 10$; \citeads{2018ApJ...853...95R}; \citeads{2021MNRAS.502.4743H}), while untargeted IFU surveys such as \citetads{2020MNRAS.499.5022D, 2021MNRAS.508.4573D} with median $\log_{10}[M_\star / M_\odot] = 9.3$ and our MUSE sample (median $\log_{10}[M_\star / M_\odot] = 9.06$) are dominated by lower-mass star-forming galaxies. At higher impact parameters ($40\,\mathrm{kpc} < b \le 100\,\mathrm{kpc}$), our stacked $W_{{\lambda}2796}$ profile is also comparable to the stacked background-galaxy measurements in zCOSMOS (all galaxies of \citeads{2011ApJ...743...10B}), after converting their $W_{\MgII}$ measurement to $W_{{\lambda}2796}$ assuming a DR of 1.25 ($W_{\lambda 2796} = W_{\MgII} / 1.8$) for partially saturated {\MgII} absorption.

Because our foreground galaxies span nearly six orders of magnitude in stellar mass ($\log_{10}[M_\star / M_\odot] \approx 6.0$--11.7), a fixed physical distance $b$ can represent different fractional halo radii across the sample. To account for the halo size-mass scaling, we also binned the background galaxy sightlines by the virial-normalised impact parameter, $b / R_{\mathrm{vir}}$, across five intervals of 0--1.8, as shown in the lower panel of Fig.~\ref{fig:W2796_vs_b} and Table~\ref{tab:mgii_radial_profile}. When scaled by $R_{\mathrm{vir}}$, the inner radial profile steepens noticeably. For the innermost bin, we can notice that the {\MgII}\,$\lambda$2796 absorption strength reaches $W_{\lambda 2796} = 0.81 \pm 0.15\,\mathrm{\AA}$, exceeding the $b \le 20\,\mathrm{kpc}$ value because normalising the impact parameter by $R_{\mathrm{vir}}$ isolates sightlines passing through the inner halo cores from those intersecting the outskirts of low-mass halos. The equivalent width declines rapidly to larger virial distances and the signal drops to the noise floor beyond the virial radius. This confirms that the bulk of cool {\MgII} gas is confined within the host dark matter halo.

As we can see from the bottom panel of Fig.~\ref{fig:W2796_vs_b}, normalising by $R_{\rm vir}$ brings our low-mass MUSE sample into tight agreement with the virial-scaled quasar-absorber relation from \citetads{2013ApJ...763L..42C} (using the same sample as \citeads{2013ApJ...776..115N}) and \citetads{2021MNRAS.502.4743H}. Within $b / R_{\mathrm{vir}} \le 1.2$, all our four detections agree within $\lesssim 1\sigma$ with the \citetads{2021MNRAS.502.4743H} power-law fit for isolated star-forming galaxies (dotted purple line in Fig.~\ref{fig:W2796_vs_b}). Our $2\sigma$ upper limit in the outermost bin sits just below its extrapolation. In the inner halo ($b / R_{\mathrm{vir}} < 0.4$), our stacks also lie close to the $1\sigma$ envelope of the \citetads{2013ApJ...763L..42C} profile, whereas across $0.4 < b / R_{\mathrm{vir}} \le 1.2$ they track the shallower slope of \citetads{2021MNRAS.502.4743H} above the steeper \citetads{2013ApJ...763L..42C} fit. The convergence of our relatively low-mass galaxy stacks with the quasar-absorber surveys in virial space suggests that the spatial extent of the cool {\MgII} CGM is primarily regulated by the gravitational potential scale of the host dark matter halo. 

Furthermore, we overplotted the \citetads{2026ApJ..1012...55L} relation in the virial scale, derived from the Dark Energy Spectroscopic Instrument (DESI) ELG sample, as a dash-dotted line in Fig.~\ref{fig:W2796_vs_b}. Their relation lies substantially above both the classic quasar-absorber survey results and our measurements even after the $R_{\mathrm{vir}}$ normalisation. It is probably due to the remaining dependence on the star-formation activity or intrinsic redshift evolution (\citeads{2026ApJ..1012...55L}) that cannot be removed by the $R_{\mathrm{vir}}$ normalisation. We will further discuss the {\MgII} absorption profile dependence on sSFR and redshift in the following sections.

\subsubsection{Dependence of {\MgII} absorption on host galaxy stellar mass}
\label{sec:mgii_stellar_mass}
In the previous section, we have demonstrated that the composite {\MgII} radial profile of our untargeted MUSE sample traces the lower envelope of literature scaling relations in physical $b$ space, while the difference vanishes largely once normalised by the host $R_{\mathrm{vir}}$. This behaviour suggests that the underlying host galaxy mass distribution primarily drives the apparent vertical offset between untargeted IFU surveys and traditional absorber-selected surveys. Because our blind volume-limited MUSE galaxy census is numerically dominated by faint, low-mass star-forming galaxies with a full-sample median $\log_{10}[M_\star / M_\odot] = 9.06$, the full stacks naturally weight the radial profile toward low-mass halos. To explicitly isolate the effect of host galaxy stellar mass on the {\MgII} absorption radial profile at fixed physical distance and test the above interpretation directly, we separate our unique foreground galaxies with valid stellar masses into three mass bins, a low-mass dwarf regime ($\log_{10}[M_\star / M_\odot] < 9.0$) with an average stellar mass of $10^{8.37}\,M_\odot$ and 237 unique foreground galaxies, an intermediate-mass regime ($9.0 \le \log_{10}[M_\star / M_\odot] < 9.8$) with an average stellar mass of $10^{9.36}\,M_\odot$ and 169 galaxies, and a high-mass regime ($\log_{10}[M_\star / M_\odot] \ge 9.8$) with an average stellar mass of $10^{10.33}\,M_\odot$ and 100 galaxies. 

\begin{figure*}[ht]
\centering
\includegraphics[width=0.49\textwidth]{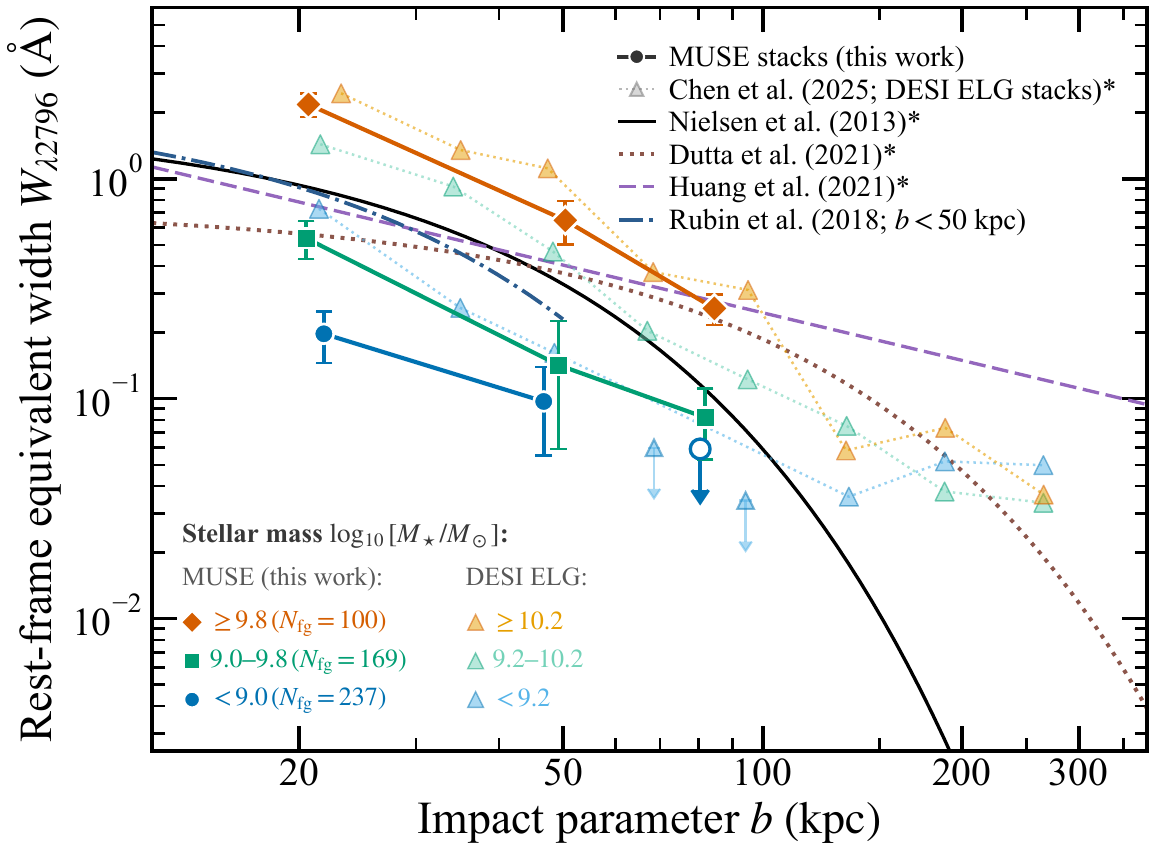}
\hfill
\includegraphics[width=0.49\textwidth]{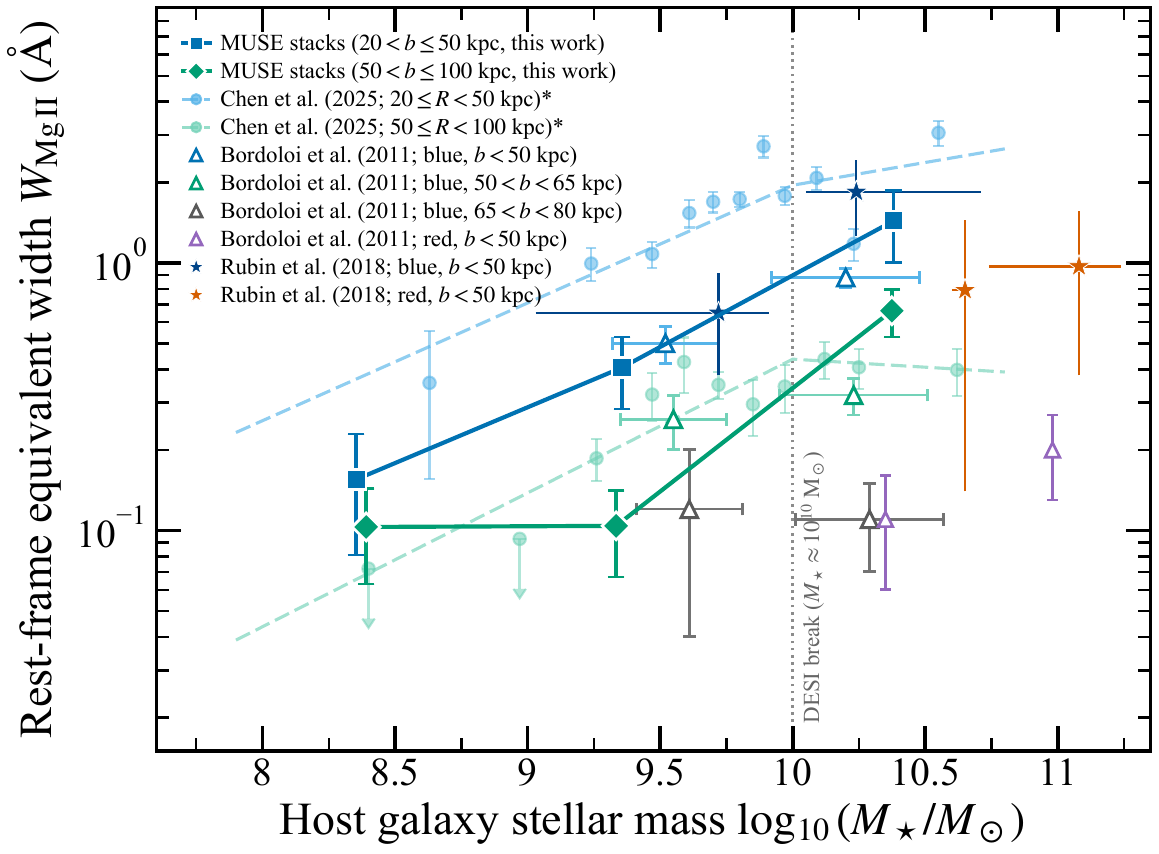}
\caption{Dependence of circumgalactic {\MgII} absorption on host stellar mass. Quasar-sightline studies are marked with asterisks ($*$).
\textit{Left:} Rest-frame $W_{\lambda 2796}$ versus impact parameter $b$ in three MUSE foreground stellar mass bins ($\log_{10}[M_\star / M_\odot] < 9.0$ as blue circles, $9.0\text{--}9.8$ as green squares, and $\ge 9.8$ as red diamonds), compared with mass-binned DESI ELG stacks (triangles; \citeads{2025ApJ...981...81C}) and literature $W_{\lambda 2796}$ radial relations (\citeads{2013ApJ...776..115N}; \citeads{2018ApJ...853...95R}; \citeads{2021MNRAS.502.4743H}; \citeads{2021MNRAS.508.4573D}). Downward arrows mark the $2\sigma$ upper limit for our MUSE non-detection (open circle) and $1\sigma$ upper limits from \citetads{2025ApJ...981...81C}. \textit{Right:} Total rest-frame doublet EW $W_{\MgII}$ versus $\log_{10}[M_\star / M_\odot]$ in the inner ($20\,\mathrm{kpc} < b \le 50\,\mathrm{kpc}$, blue squares) and outer ($50\,\mathrm{kpc} < b \le 100\,\mathrm{kpc}$, green diamonds) CGM, compared with DESI ELG stacks (blue and green circles) and broken power-law fits (dashed lines; \citeads{2025ApJ...981...81C}) and background-galaxy stacks of star-forming (`blue') and passive (`red') hosts from zCOSMOS (triangles; \citeads{2011ApJ...743...10B}) and PRIMUS (stars; \citeads{2018ApJ...853...95R}). The vertical dotted line marks the DESI turnover mass ($M_\star \approx 10^{10}\,M_\odot$).}
\label{fig:cgm_mass_dependence}
\end{figure*}

The left panel of Fig.~\ref{fig:cgm_mass_dependence} presents the stellar-mass-binned $W_{\lambda 2796}$ radial profile across three impact parameter $b$ bins (0--30, 30--60, and 60--100 kpc), and we can see that $W_{\lambda 2796}$ is systematically higher at higher host stellar mass. Within the innermost $0\,\mathrm{kpc} < b \le 30\,\mathrm{kpc}$ bin, $W_{\lambda 2796}$ increases by more than an order of magnitude from the dwarf-galaxy regime to the most massive regime in our sample, and this strong mass dependence persists in the intermediate ($30\,\mathrm{kpc} < b \le 60\,\mathrm{kpc}$) and outer radius bins ($60\,\mathrm{kpc} < b \le 100\,\mathrm{kpc}$), with no detectable {\MgII} absorption in the outermost bin for low-mass galaxies below $10^9\,M_\odot$ ($W_{\lambda 2796} < 0.06\,\mathrm{\AA}$ at $2\sigma$). A similar mass dependence of the $W_{\lambda 2796}$ radial profile is also seen in \citetads{2025ApJ...981...81C}, with their mass-binned measurements plotted as light-shaded symbols in the left panel of Fig.~\ref{fig:cgm_mass_dependence}. Comparing our stellar-mass-binned {\MgII} absorption radial profile with the literature results in Fig.~\ref{fig:cgm_mass_dependence} resolves the apparent discrepancies seen in Fig.~\ref{fig:W2796_vs_b} without mass binning, and our $W_{\lambda 2796}$ radial profiles with higher mass bins lie close to the literature results. The $W_{\lambda 2796}$ radial profile of our most massive bin ($\langle \log_{10}[M_\star / M_\odot] \rangle = 10.33$) sits perfectly between those of the high-mass ($\langle \log_{10}[M_\star / M_\odot] \rangle = 10.51$) and intermediate-mass ($\langle \log_{10}[M_\star / M_\odot] \rangle = 9.76$) bins of \citetads{2025ApJ...981...81C}.

To quantify the scaling relation of circumgalactic {\MgII} absorption with stellar mass at fixed physical impact parameter, we show the total doublet REW (for consistency with \citeads{2025ApJ...981...81C}), $W_{\MgII}$, as a function of stellar mass $\log_{10}[M_\star / M_\odot]$ within the two inner radial annuli following \citetads{2025ApJ...981...81C} ($20\,\mathrm{kpc} < b \le 50\,\mathrm{kpc}$ and $50\,\mathrm{kpc} < b \le 100\,\mathrm{kpc}$) in the right panel of Fig.~\ref{fig:cgm_mass_dependence}, using the same stellar mass bins for stacking as before. In the inner annulus, $W_{\MgII}$ rises steeply and monotonically across three stellar mass bins, increasing by a factor of around nine. A least-squares power-law fit across our three inner-CGM mass bins yields a slope of $0.5 \pm 0.1$, which is consistent with the pre-break power-law slope of $0.44 \pm 0.05$ reported by \citetads{2025ApJ...981...81C} for DESI ELGs below $M_\star \approx 10^{10}\,M_\odot$, while our sparse stellar mass bins cannot verify the break in the power-law slope at $M_\star \approx 10^{10}\,M_\odot$, as shown by the fit from \citetads{2025ApJ...981...81C}. In the outer annulus, the {\MgII} absorption of our sample remains weak and flat across the two lower-mass bins, before rising sharply by nearly an order of magnitude in the $\log_{10}[M_\star / M_\odot] \ge 9.8$ bin. This behaviour indicates that at $b > 50\,\mathrm{kpc}$, only galaxies more massive than $M_\star \sim 10^{9.8}\,M_\odot$ possess virial radii large enough for sightlines at 50--100\,kpc to intersect the dense CGM gas.

We also place our untargeted MUSE galaxy-pair stacks in direct comparison with both galaxy-pair stacks from zCOSMOS \citepads{2011ApJ...743...10B} and PRIMUS \citepads{2018ApJ...853...95R} and quasar-sightline stacks around DESI ELGs \citepads{2025ApJ...981...81C} in Fig.~\ref{fig:cgm_mass_dependence}. At fixed impact parameter ($20\,\mathrm{kpc} < b \le 50\,\mathrm{kpc}$) and similar stellar masses, our untargeted MUSE galaxy-pair measurements agree closely with the background-galaxy stacks of star-forming (`blue') hosts of \citetads{2011ApJ...743...10B} and \citetads{2018ApJ...853...95R}, while lying roughly an order of magnitude above the passive (`red') subsample of \citetads{2011ApJ...743...10B} at $\log_{10}[M_\star / M_\odot] > 10.2$. At the same time, our MUSE stacks at $\log_{10}[M_\star / M_\odot] < 10.0$ sit approximately 0.2--0.3\,dex below the DESI ELG broken power-law relation of \citetads{2025ApJ...981...81C}, before converging toward the DESI sequence above the $M_\star \approx 10^{10}\,M_\odot$ break. Because DESI ELGs are selected by strong {\OII} nebular emission (\citeads{2016arXiv161100036D}; \citeads{2023AJ....165..126R}) and preferentially sample galaxies with elevated SFRs above the SFMS at a given stellar mass (\citeads{2024ApJ...977..225L}; \citeads{2025MNRAS.538.1216Y}), cool gas entrained in star-formation-driven outflows may boost their inner circumgalactic {\MgII} absorption (\citeads{2011ApJ...743...10B}; \citeads{2025ApJ...981...81C}). In contrast, our MUSE foreground galaxy sample provides a blind, target-selection-free census of typical SFMS galaxies extending down to the dwarf regime, and this offset suggests that star-formation activity may provide an additional modulation of circumgalactic {\MgII} absorption on top of the halo-mass scaling.

\subsubsection{Dependence of {\MgII} absorption on host star formation activity}
\label{sec:mgii_sfr}
A key question in CGM studies is the extent to which cool halo gas is supplied by recent star-formation-driven galactic outflows versus the long-term gravitational assembly linked to the dark matter halo potential. Observationally, numerous surveys have reported a strong positive correlation between rest-frame {\MgII} equivalent width and the raw star formation rate (SFR) of the host galaxy (e.g. \citeads{2014ApJ...795...31L}; \citeads{2018ApJ...866...36L}; \citeads{2018ApJ...853...95R}; \citeads{2025ApJ...981...81C}). However, because the vast majority of star-forming galaxies populate a tight SFMS ($\mathrm{SFR} \propto M_\star^{0.8}$; \citeads{2014ApJS..214...15S}), an uncontrolled split in $\mathrm{SFR}$ is inherently degenerate with the stellar mass $M_\star$ for our sample. For instance, dividing our foreground galaxy sample at the median $\log_{10}[\mathrm{SFR} / (M_\odot\,\mathrm{yr^{-1}})] = -0.25$ also separates intermediate-mass hosts ($\langle \log_{10}[M_\star/M_\odot] \rangle = 9.64$) from low-mass dwarfs ($\langle \log_{10}[M_\star/M_\odot] \rangle = 8.54$).

To isolate the physical impact of current star-formation feedback from halo mass, we utilised the sSFR and restricted our analysis to fixed stellar-mass intervals. One is the intermediate-mass regime, and we divided the sample directly at its median sSFR, $\log_{10}[\mathrm{sSFR} / \mathrm{yr}^{-1}]= -9.30$. This creates two subsamples with virtually identical host stellar masses, which are a high-sSFR subsample with $\langle \log_{10}[M_\star/M_\odot] \rangle = 9.35$ and median $\log_{10}[\mathrm{sSFR}/\mathrm{yr}^{-1}] = -9.12$, and a low-sSFR subsample with $\langle \log_{10}[M_\star/M_\odot] \rangle = 9.37$ and median $\log_{10}[\mathrm{sSFR}/\mathrm{yr}^{-1}] = -9.48$. The other high-mass regime is split at a median sSFR cut at $\log_{10}[\mathrm{sSFR} / \mathrm{yr}^{-1}] = -9.44$, dividing the sample into a high-sSFR subsample with $\langle \log_{10}[M_\star/M_\odot] \rangle = 10.20$ and median $\log_{10}[\mathrm{sSFR}/\mathrm{yr}^{-1}] = -9.17$, and a low-sSFR subsample with $\langle \log_{10}[M_\star/M_\odot] \rangle = 10.47$ and median $\log_{10}[\mathrm{sSFR}/\mathrm{yr}^{-1}] = -9.77$. 

\begin{figure}[t]
\centering
\includegraphics[width=\columnwidth]{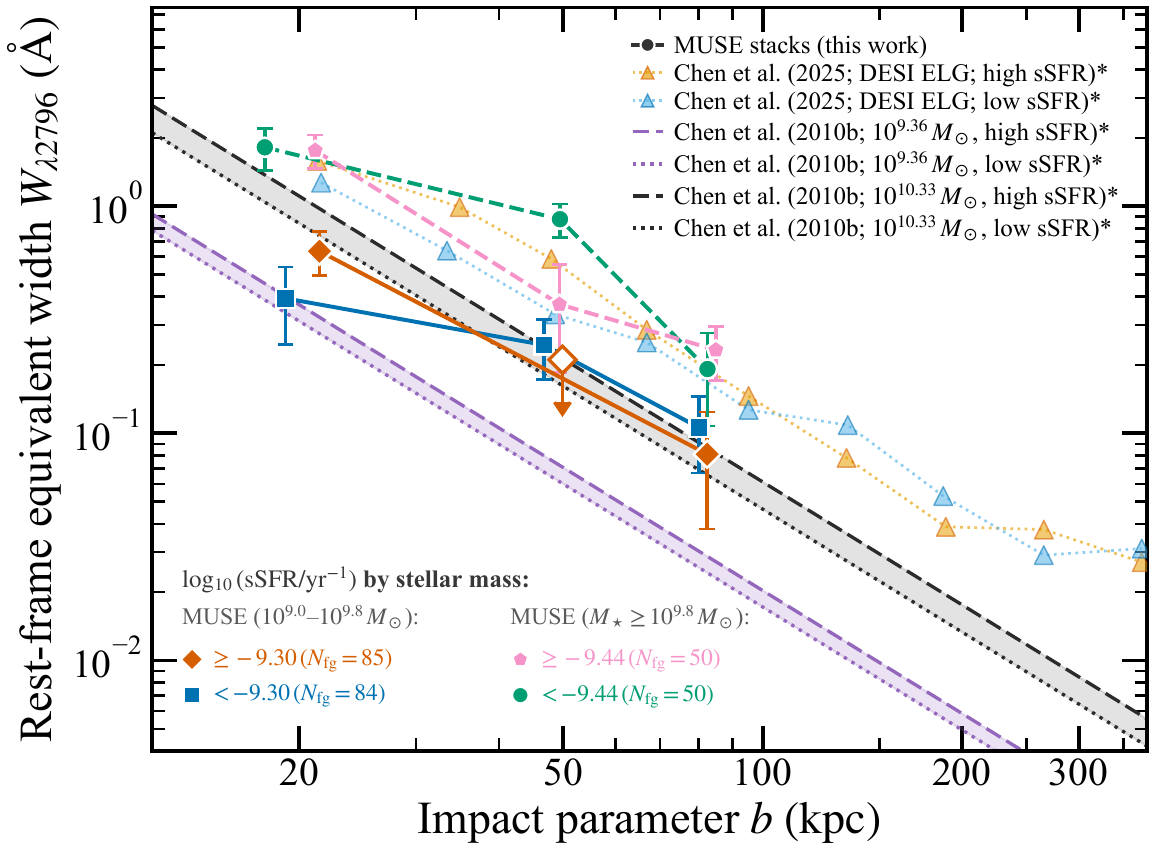}
\caption{Rest-frame $W_{\lambda 2796}$ versus impact parameter $b$, split at the median foreground sSFR within the intermediate-mass ($9.0 \le \log_{10}[M_\star / M_\odot] < 9.8$) and high-mass ($\log_{10}[M_\star / M_\odot] \ge 9.8$) intervals. We overplot the $W_{\lambda 2796}(b, M_\star, \mathrm{sSFR})$ scaling relation of \citetads{2010ApJ...724L.176C}, evaluated at the average $M_\star$ and high/low-sSFR medians of each mass regime (shaded bands), and the high/low-sSFR DESI ELG stacks of \citetads{2025ApJ...981...81C} at $9.2 \le \log_{10}[M_\star / M_\odot] < 10.2$ (converted via $W_{\lambda 2796} = W_{\MgII} / 1.8$ assuming $\mathrm{DR} = 1.25$). The open diamond with a downward arrow marks the $2\sigma$ upper limit. Quasar-sightline studies are marked with asterisks ($*$).}
\label{fig:cgm_ssfr_dependence}
\end{figure}

We further investigate the $W_{\lambda 2796}$ dependence on sSFR across the two stellar mass regimes, as shown in Fig.~\ref{fig:cgm_ssfr_dependence}, in three impact parameter $b$ bins (0--30, 30--60, and 60--100\,kpc). First, within the bounded intermediate-mass bin, the low-sSFR and high-sSFR subsets have almost identical host stellar masses. With stellar mass strictly controlled, the two radial profiles are statistically identical within ${\sim}1.5\sigma$ across all radial bins. This demonstrates that, at fixed intermediate mass, different sSFRs do not significantly change the {\MgII} absorption profile.

By applying an analogous median split in the high-mass regime, we can see that both high-mass subsamples lie systematically a factor of $\sim$2--4 above the intermediate-mass measurement across the entire $b < 100\,\mathrm{kpc}$ profile, as shown in Fig.~\ref{fig:cgm_ssfr_dependence}, while the low/high-sSFR subsamples stay similar. This suggests that host galaxy mass is the primary driver of the {\MgII} radial distribution of our sample.

To place this result in context, we overplot two literature benchmarks in Fig.~\ref{fig:cgm_ssfr_dependence}. We show the stacked quasar-sightline $W_{\lambda 2796}$ measurements of \citetads{2025ApJ...981...81C} around DESI ELGs at fixed stellar mass ($9.2 \le \log_{10}[M_\star/M_\odot] < 10.2$), separated into high-sSFR and low-sSFR subsamples based on their fitted SFMS. $W_{\lambda 2796}$ measurements are converted from their $W_{\MgII}$ results assuming a DR of 1.25 ($W_{\lambda 2796} = W_{\MgII} / 1.8$). In the DESI stacks, galaxies above the main sequence exhibit a modest enhancement in $W_{\lambda 2796}$ at $b < 50\,\mathrm{kpc}$, whereas at $b \ge 50\,\mathrm{kpc}$ the two profiles converge completely. We also overplot the empirical scaling relation of \citetads{2010ApJ...724L.176C}, who found that $W_{\lambda 2796} \propto M_\star^{0.50}\,\mathrm{sSFR}^{0.20}$ at fixed impact parameter. We evaluated the \citetads{2010ApJ...724L.176C} relation at the average stellar mass of our intermediate-mass bin ($\langle \log_{10}[M_\star / M_\odot] \rangle = 9.36$) across its high- and low-sSFR medians ($\Delta\log_{10}\mathrm{sSFR} = 0.36$\,dex), and the relation predicts only a $0.07$\,dex variation in $W_{\lambda 2796}$ across the two sSFR subsamples. Similarly, evaluating the relation at the average stellar mass of our high-mass bin ($\langle \log_{10}[M_\star / M_\odot] \rangle = 10.33$) shifts the overall relation upward by a factor of three, closely matching the observed elevation of our high-mass MUSE stacks, and predicts a modest $0.1$\,dex internal spread across the high-mass sSFR split ($\Delta\log_{10}\mathrm{sSFR} = 0.6$\,dex). This weak dependence of {\MgII} gas radial distribution on sSFR is also seen in the galaxy-sightline study \citepads{2018ApJ...853...95R} and blind MUSE surveys 
(\citeads{2020MNRAS.499.5022D, 2021MNRAS.508.4573D}).

This behaviour is quite different from the studies that consistently find two to five times stronger {\MgII} equivalent widths around high-sSFR hosts at least within $b \lesssim 50\,\mathrm{kpc}$ (\citeads{2011ApJ...743...10B}; \citeads{2014ApJ...795...31L}). However, we note that they are comparing star-forming galaxies against passive, quenched galaxies at controlled stellar mass, with sSFR spanning over three orders of magnitude ($\log_{10}[\mathrm{sSFR}/\mathrm{yr}^{-1}] \sim -12$ to $-9$). In contrast, most objects in surveys that find weak {\MgII} dependence on sSFR (\citeads{2018ApJ...853...95R}; \citeads{2020MNRAS.499.5022D, 2021MNRAS.508.4573D}), including ours, are star-forming galaxies. Our blind MUSE census is composed almost entirely of normal main-sequence galaxies (95.3\% with $\log_{10}[\mathrm{sSFR}/\mathrm{yr}^{-1}] \ge -10.0$ and only 1.2\% quiescent), and the range in sSFR at fixed $M_\star$ is narrow ($\Delta\log_{10}\mathrm{sSFR} \lesssim$ 0.6\,dex between the medians of the low-sSFR and high-sSFR subsamples), producing at most a secondary $\sim$15\%--30\% modulation on $W_{\lambda 2796}$ within $b < 50\,\mathrm{kpc}$.

\subsubsection{Redshift evolution of the {\MgII} absorption}
\label{sec:mgii_redshift}

Tracing the evolution of the cool CGM across cosmic time requires disentangling physical halo evolution from redshift-dependent selection biases. In flux-limited spectroscopic surveys, higher-redshift foreground galaxies are systematically biased toward higher stellar masses and star formation rates.

Indeed, dividing our foreground galaxy catalogue at the median redshift ($z_{\mathrm{median}} = 1.10$) yields a low-redshift subsample ($\langle z \rangle = 0.89$) with an average stellar mass of $\langle \log_{10}[M_\star / M_\odot] \rangle = 8.83$, whereas the high-redshift subsample ($\langle z \rangle = 1.44$) has $\langle \log_{10}[M_\star / M_\odot] \rangle = 9.34$.

\begin{figure}[t]
\centering
\resizebox{\hsize}{!}{\includegraphics{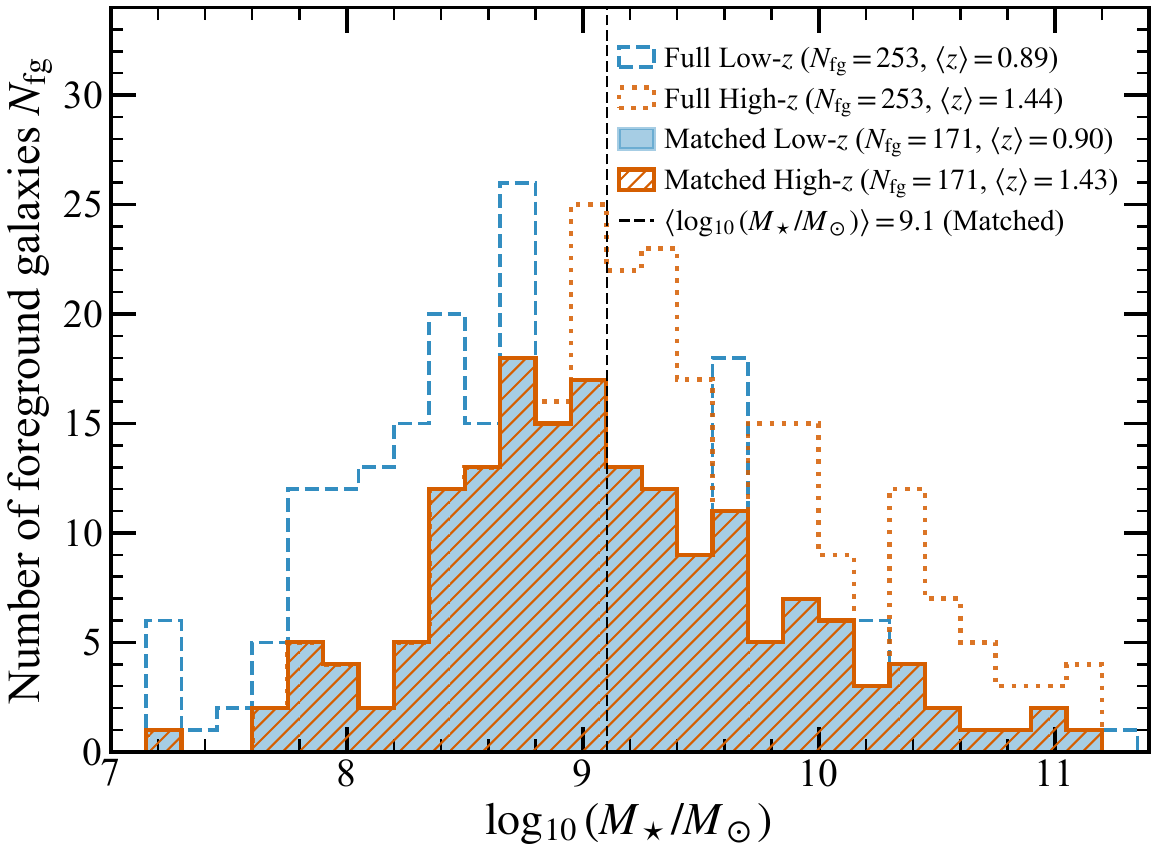}}\\[0.5ex]
\resizebox{\hsize}{!}{\includegraphics{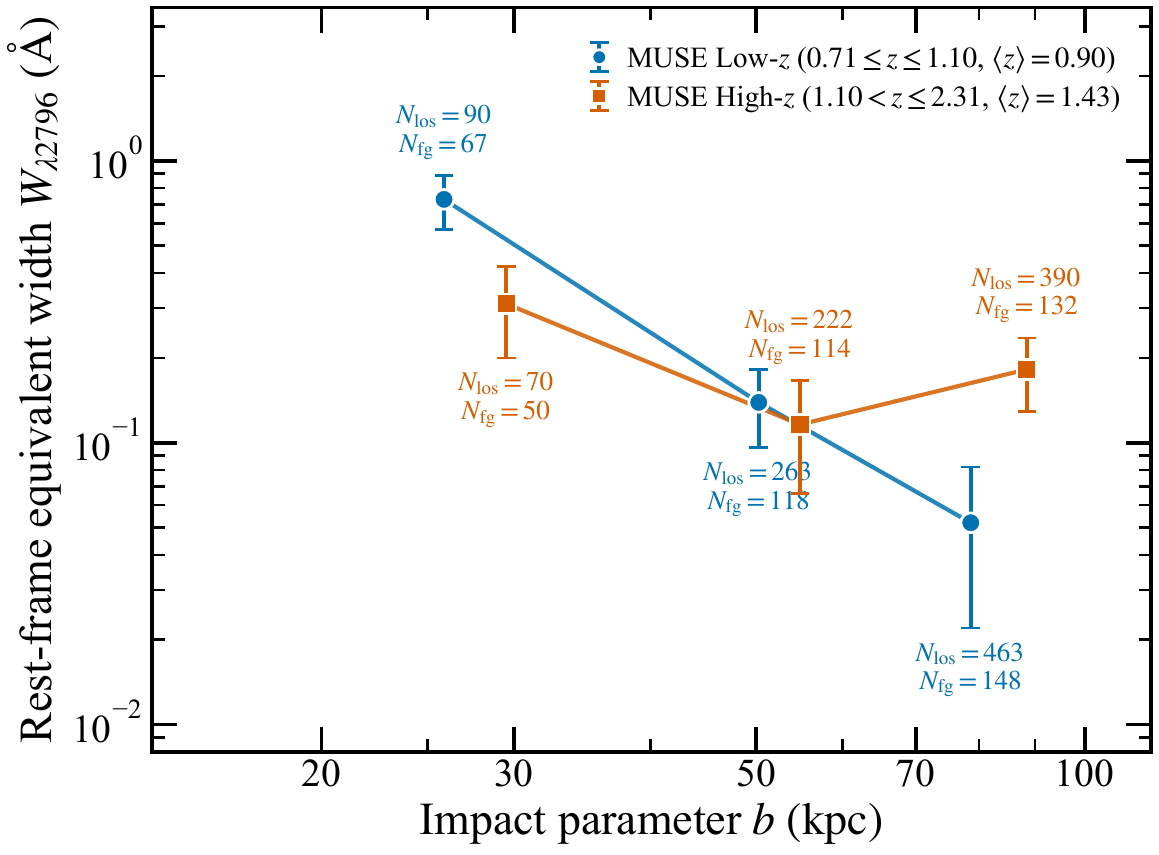}}
\caption{Mass-controlled redshift evolution investigation of circumgalactic {\MgII}\,$\lambda 2796$ absorption, following the stellar mass distribution matching methodology of \citetads{2025ApJ...981...81C}. \textit{Top}: Foreground galaxy stellar mass distributions for the low-redshift ($z_{\mathrm{fore}} \le 1.10$, blue dashed histograms) and high-redshift ($z_{\mathrm{fore}} > 1.10$, orange dotted histograms) subsamples. The overlapped stellar mass distribution of the two subsamples is plotted as shaded/hatched histograms. \textit{Bottom}: Stacked $W_{\lambda 2796}$ as a function of physical impact parameter $b$ in the two redshift bins.}
\label{fig:cgm_redshift_mass_matched}
\end{figure}

To isolate potential genuine cosmic evolution of the {\MgII} absorption from the effect of this 0.51\,dex mass difference, we implement the exact stellar mass distribution matching procedure of \citetads{2025ApJ...981...81C}. We separated the stellar mass range $7.0 \le \log_{10}[M_\star / M_\odot] \le 11.4$ into narrow bins of width $\Delta\log_{10}M_\star = 0.15$\,dex and randomly selected an equal number $N_k$ of foreground galaxies, $N_k = \min(N_{\mathrm{low},k}, N_{\mathrm{high},k})$, from both redshift intervals within each mass bin $k$. As shown in the top panel of Fig.~\ref{fig:cgm_redshift_mass_matched}, this procedure creates two strictly mass-matched subsamples containing $N_{\mathrm{fg}} = 171$ foreground galaxies each (probed by $N_{\mathrm{los}} = 838$ and 704 sightlines), with $\langle z \rangle = 0.90$ and $\langle \log_{10}[M_\star / M_\odot] \rangle = 9.10$ for the low-$z$ sample, and $\langle z \rangle = 1.43$ and $\langle \log_{10}[M_\star / M_\odot] \rangle = 9.11$ for the high-$z$ sample.

The bottom panel of Fig.~\ref{fig:cgm_redshift_mass_matched} compares the resulting stacked $W_{\lambda 2796}$ profiles as a function of physical impact parameter $b$. Within $b < 65$\,kpc, we find no enhancement of $W_{\lambda 2796}$ toward higher redshift, consistent with the lack of strong redshift evolution found in mass-matched DESI ELG stacks (\citeads{2025ApJ...981...81C}). However, at larger radii ($65\,\mathrm{kpc} < b \le 100\,\mathrm{kpc}$), our high-redshift subsample shows a modest ($\sim 2\sigma$) elevation over the low-redshift stack, and this is in line with the mild increase of $W_{\lambda 2796}$ with redshift reported by \citetads{2013ApJ...776..115N} and \citetads{2026ApJ..1012...55L}. Given our limited pair statistics and subsampling variance, this outer-CGM redshift enhancement remains tentative. Larger blind MUSE galaxy--galaxy pair samples will be required to test whether this outer-CGM trend is physical.

\subsection{{\MgII} covering fraction} \label{sec:covering_fraction}
Apart from the {\MgII} absorption strength $W_{\lambda 2796}$, evaluating the covering fraction ($f_c$) and DR can provide complementary insight into the spatial incidence and optical depth of cool CGM clouds. In the following subsections, we investigate the radial profile of $f_c(W_{\lambda 2796} > 0.4\,\text{\AA})$ in physical and virial coordinates (Sect.~\ref{sec:covering_fraction_radial}), its dependence on host stellar mass and redshift (Sect.~\ref{sec:fcov_mass_redshift}), and the DR of the stacked spectra to assess the clumpiness of the cool {\MgII} gas (Sect.~\ref{sec:fcov_dr}).

\subsubsection{Radial profile of {\MgII} covering fraction} \label{sec:covering_fraction_radial}

\begin{figure*}[t!]
\centering
\includegraphics[width=0.49\textwidth]{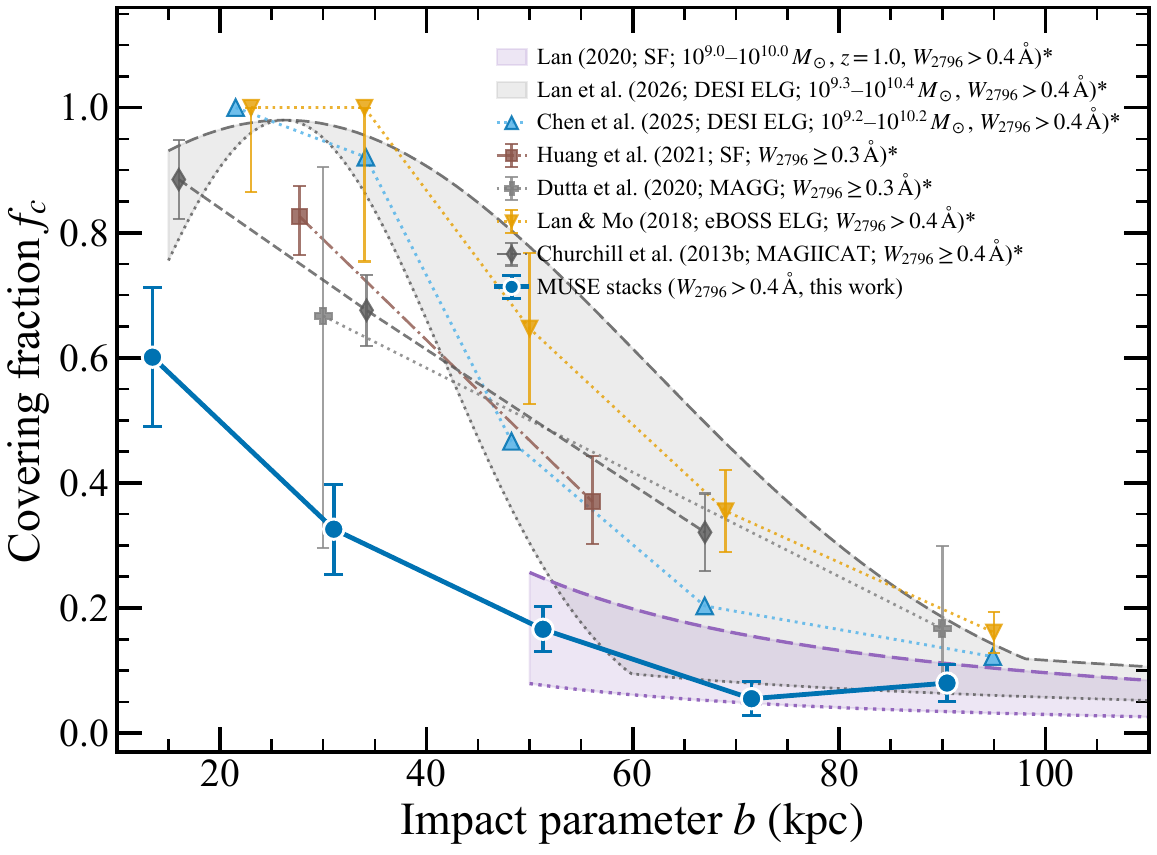}\hfill
\includegraphics[width=0.49\textwidth]{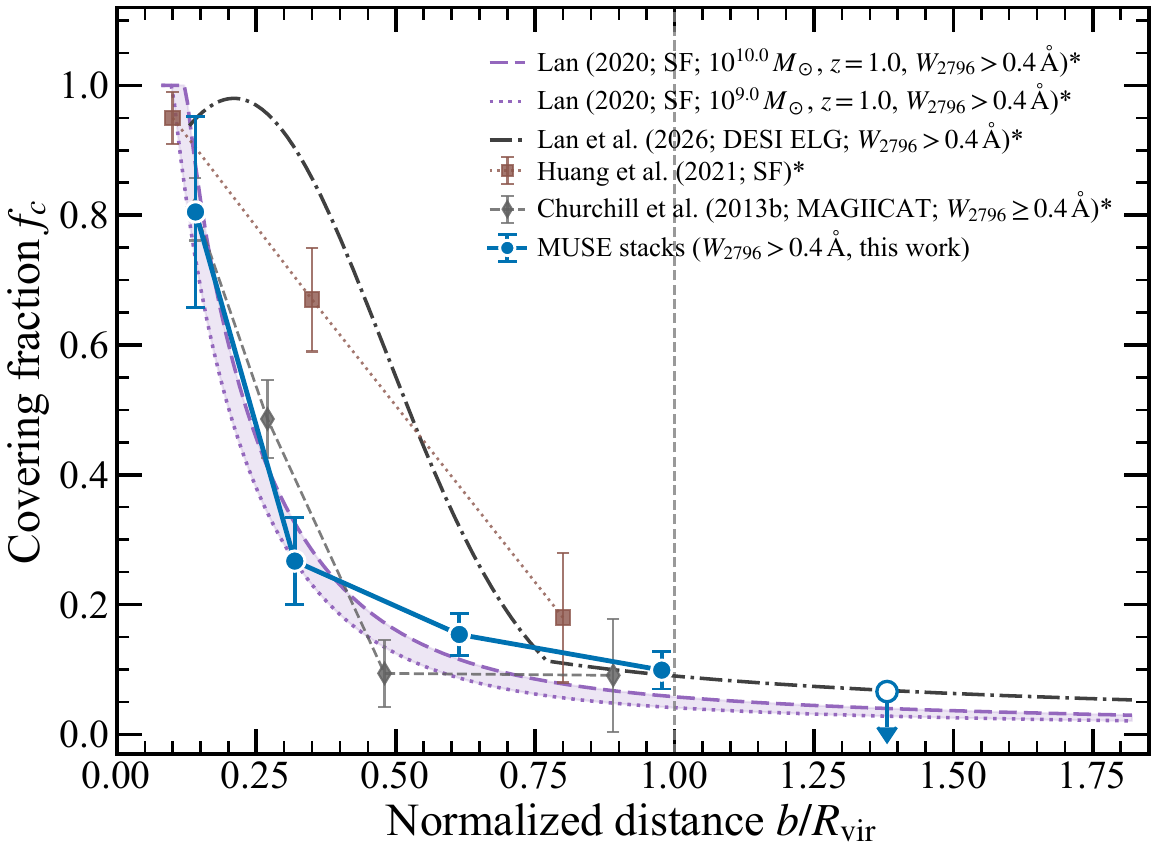}\\[0.8ex]
\includegraphics[width=0.49\textwidth]{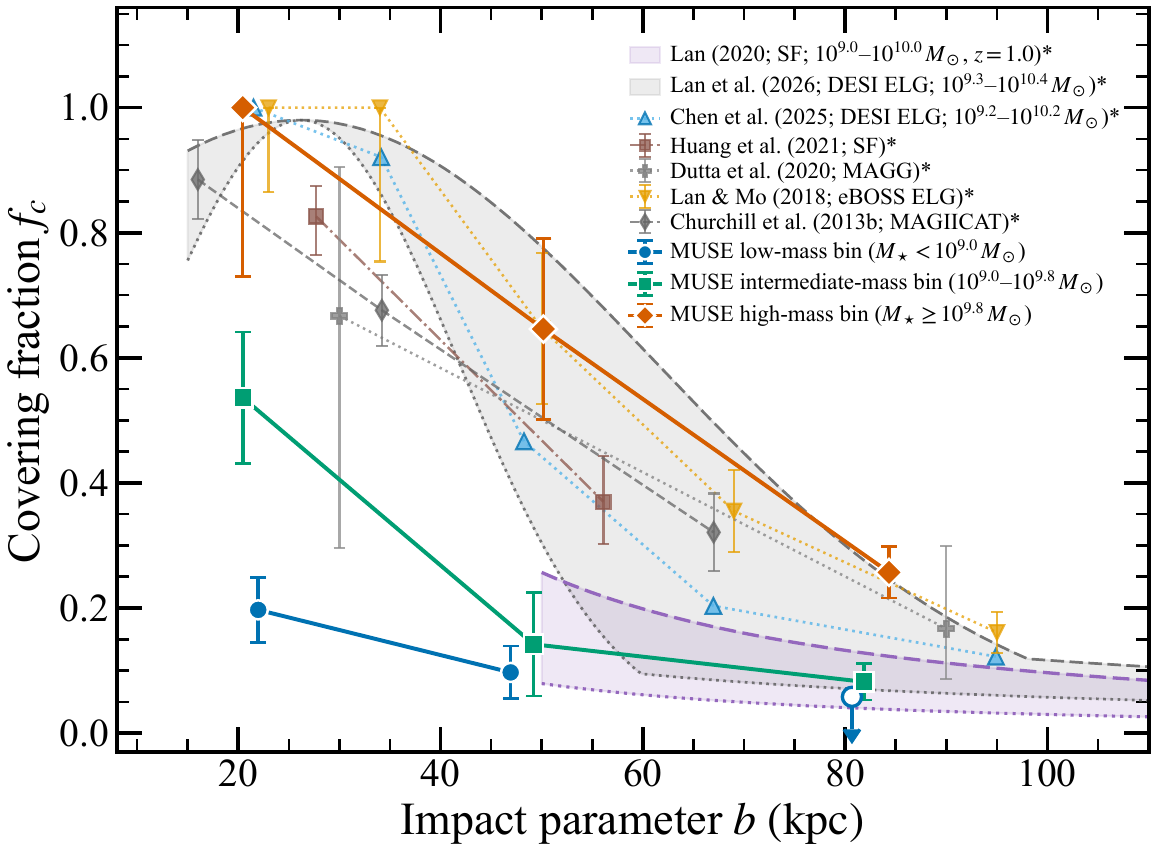}\hfill
\includegraphics[width=0.49\textwidth]{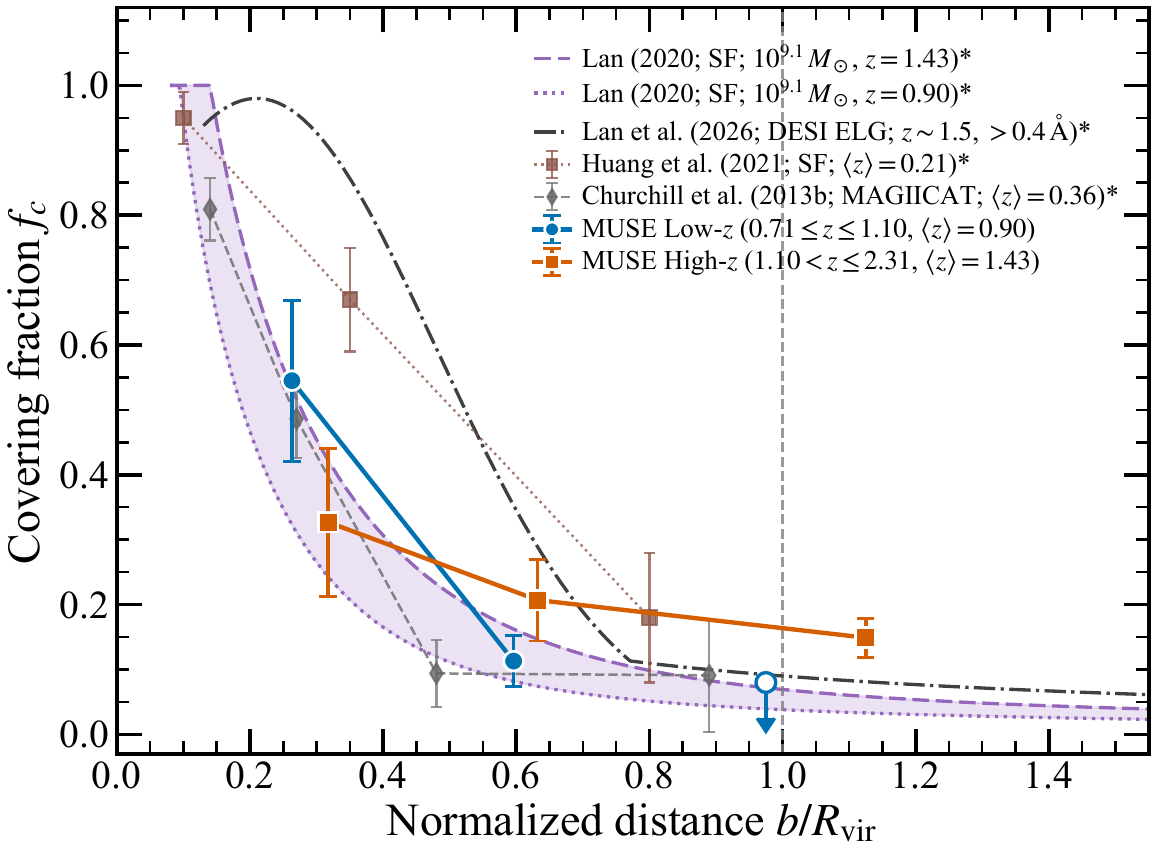}
\caption{Radial covering fraction $f_c$ distribution of strong {\MgII} absorbers ($W_{\lambda 2796} > 0.4\,\mathrm{\AA}$) around MUSE foreground galaxies and its dependence on host stellar mass and redshift. Quasar-sightline studies are marked with asterisks ($*$). Open symbols with downward arrows mark $2\sigma$ upper limits for non-detections. \textit{Top left} and \textit{top right}: Full-sample $f_c$ as a function of physical impact parameter $b$ and virial-normalised distance $b / R_{\mathrm{vir}}$.
\textit{Bottom left}: $f_c$ versus $b$ across three host stellar mass bins.
\textit{Bottom right}: Mass-controlled comparison of $f_c$ versus $b / R_{\mathrm{vir}}$ in two redshift bins for the foreground-galaxy mass-matched subsamples ($N_{\mathrm{fg}} = 171$ per epoch, $\langle \log_{10}[M_\star/M_\odot] \rangle \approx 9.1$).
Literature comparisons include direct quasar-sightline measurements (\citeads{2013ApJ...779...87C}; \citeads{2020MNRAS.499.5022D}; \citeads{2021MNRAS.502.4743H}; \citeads{2026ApJ..1012...55L}), absorber--galaxy cross-correlation profiles (\citeads{2020ApJ...897...97L}), and spectral-stacking estimates (\citeads{2018ApJ...866...36L}; \citeads{2025ApJ...981...81C}).}
\label{fig:cgm_fcov_radial}
\end{figure*}

Quasar absorption-line surveys at $z \lesssim 1.5$ have established that the photoionised cool CGM traced by {\MgII} is patchy (e.g. \citeads{2008AJ....135..922K}), with the covering fraction $f_c$ of strong absorbers ($W_{\lambda 2796} \gtrsim$ 0.3--0.4\,{\AA}) reaching $f_c \sim$ 0.6--0.9 within $b \lesssim$ 30--40\,kpc and declining rapidly toward larger $b$ (\citeads{2010ApJ...714.1521C}; \citeads{2013ApJ...763L..42C}; \citeads{2013ApJ...776..115N}; \citeads{2020MNRAS.499.5022D}). Both targeted galaxy-quasar pair samples and large spectroscopic ELG surveys further show that $f_c$ at fixed physical radius increases with host galaxy stellar mass and star-formation activity (\citeads{2013ApJ...776..115N}; \citeads{2018ApJ...866...36L}; \citeads{2020ApJ...897...97L}), whereas scaling impact parameters by the halo virial radius ($b / R_{\mathrm{vir}}$) yields a nearly self-similar {\MgII} absorption radial profile (\citeads{2013ApJ...763L..42C}; \citeads{2013ApJ...779...87C}; \citeads{2020ApJ...897...97L}).

The top row of Fig.~\ref{fig:cgm_fcov_radial} presents our covering fraction of strong absorbers, $f_c(W_{\lambda 2796} > 0.4\,\mathrm{\AA})$, as a function of physical impact parameter $b$ (top-left panel) and virial-normalised distance $b / R_{\mathrm{vir}}$ (top-right panel), derived from the stacked equivalent widths as described in Sect.~\ref{sec:ew_fcov}. In physical impact parameters, $f_c(W_{\lambda 2796} > 0.4\,\mathrm{\AA})$ declines monotonically with $b$. At a given $b$, our full-sample covering fraction lies systematically below quasar-sightline surveys of more massive galaxies, such as the DESI ELGs (median $\log_{10}[M_\star/M_\odot] \approx 9.8$; \citeads{2025ApJ...981...81C}) and eBOSS ELGs (median $\log_{10}[M_\star/M_\odot] \approx 10.5$; \citeads{2018ApJ...866...36L}), reflecting the lower median stellar mass of our blindly-selected MUSE ELGs (median $\log_{10}[M_\star/M_\odot] \approx 9.1$).

When scaled by the host halo virial radius, this mass offset is largely removed (top-right panel of Fig.~\ref{fig:cgm_fcov_radial}). Across the entire radial range, our virial-normalised profile closely matches the quasar-sightline measurements \citepads{2013ApJ...779...87C} and the empirical star-forming galaxy parameterisation of \citetads{2020ApJ...897...97L}, confirming that strong {\MgII} absorbers are predominantly confined within $b \lesssim 0.5\,R_{\mathrm{vir}}$. In contrast, the DESI ELG profile from \citetads{2026ApJ..1012...55L} remains elevated across $0.2 \lesssim b / R_{\mathrm{vir}} \lesssim 0.7$, likely reflecting both its colour-selected, actively star-forming ELG population with higher SFRs than the SFMS \citepads{2024ApJ...977..225L} and its higher median redshift ($z \sim 1.5$), and we will further test the redshift evolution of {\MgII} covering fraction at fixed stellar mass in the following Sect.~\ref{sec:fcov_mass_redshift}.  

\subsubsection{Stellar mass and mass-controlled redshift dependence}
\label{sec:fcov_mass_redshift}
To investigate how the {\MgII} gas covering fraction scales with host galaxy properties, we first divide the sample into three mass intervals, $\log_{10}[M_\star / M_\odot] < 9.0$, $9.0 \le \log_{10}[M_\star / M_\odot] < 9.8$, and $\log_{10}[M_\star / M_\odot] \ge 9.8$, following Sect.~\ref{sec:mgii_stellar_mass}. We evaluated $f_c$ as a function of impact parameter $b$ within three mass intervals, and the results are shown in the bottom-left panel of Fig.~\ref{fig:cgm_fcov_radial}. At fixed $b$, $f_c$ depends strongly and monotonically on stellar mass, similar to $W_{\lambda 2796}$. High-mass galaxies maintain near-unity covering fractions within 30\,kpc and remain at $f_c = 0.65 \pm 0.15$ at $30\,\mathrm{kpc} < b \le 60\,\mathrm{kpc}$, declining to $0.26 \pm 0.04$ ($60\,\mathrm{kpc} < b \le 100\,\mathrm{kpc}$). The high-mass bin closely tracks the quasar-sightline ELG surveys of massive star-forming galaxies (\citeads{2013ApJ...779...87C}; \citeads{2018ApJ...866...36L}; \citeads{2021MNRAS.502.4743H}; \citeads{2025ApJ...981...81C}; \citeads{2026ApJ..1012...55L}). Intermediate-mass galaxies show a high inner covering fraction that drops sharply beyond $30\,\mathrm{kpc}$, whereas low-mass dwarfs remain below $f_c \lesssim 0.2$ across all radii, confirming that strong ($W_{\lambda 2796} > 0.4\,\mathrm{\AA}$) cool-gas halos are substantially more compact around lower-mass hosts (\citeads{2026ApJ..1012...55L}).

The bottom-right panel of Fig.~\ref{fig:cgm_fcov_radial} compares the radial covering fraction $f_c(b / R_{\mathrm{vir}})$ of our foreground-galaxy mass-matched low-redshift and high-redshift subsamples ($N_{\mathrm{fg}} = 171$ galaxies per epoch; Sect.~\ref{sec:mgii_redshift}). Within $0.8\,R_{\mathrm{vir}}$, the two redshift bins agree within $1.3\sigma$, showing no statistically significant redshift evolution between $\langle z \rangle = 0.90$ and $\langle z \rangle = 1.43$. In the outermost bin ($0.8 < b / R_{\mathrm{vir}} \le 1.5$), the high-redshift stack lies ${\sim}2.3\sigma$ above the low-redshift non-detection ($f_c < 0.08$), consistent with the marginal outer-halo $W_{\lambda 2796}$ increase with redshift at $b > 65$\,kpc (Sect.~\ref{sec:mgii_redshift}) and beyond $b > 50$\,kpc in \citetads{2013ApJ...776..115N}. Our lack of strong redshift evolution agrees with MAGG findings (\citeads{2020MNRAS.499.5022D}), whereas stronger $f_c$ evolution has been reported in MEGAFLOW ($z \approx 1$--1.5; \citeads{2021MNRAS.506.1355S}), SDSS and DESI Legacy Imaging Surveys (\citeads{2020ApJ...897...97L}), and DESI ELGs (\citeads{2026ApJ..1012...55L}). As \citetads{2020ApJ...897...97L} noted, significant evolution in $f_c$ is restricted to absorbers with $W_{\lambda 2796} > 1\,\mathrm{\AA}$, while systems at $0.4\,\mathrm{\AA} < W_{\lambda 2796} < 1\,\mathrm{\AA}$ evolve little. Because our stacked $f_c(W_{\lambda 2796} > 0.4\,\mathrm{\AA})$ averages over both regimes along with weak absorbers and non-detections, any signal driven by $W_{\lambda 2796} > 1\,\mathrm{\AA}$ systems can be diluted, whereas a direct sightline-by-sightline counting of $W_{\lambda 2796} > 1\,\mathrm{\AA}$ absorbers is prevented by the low continuum S/N of most background galaxies in our sample.

\subsubsection{Doublet ratio and clumpy {\MgII} gas}
\label{sec:fcov_dr}
The {\MgII} DR reflects the optical depth of the absorbing gas, bounded between $\mathrm{DR} = 2.0$ for unsaturated, optically thin gas ($\tau \ll 1$) and $\mathrm{DR} = 1.0$ for heavily saturated, optically thick gas ($\tau \gg 1$).

\begin{figure}[!th]
    \centering
    \includegraphics[width=\columnwidth]{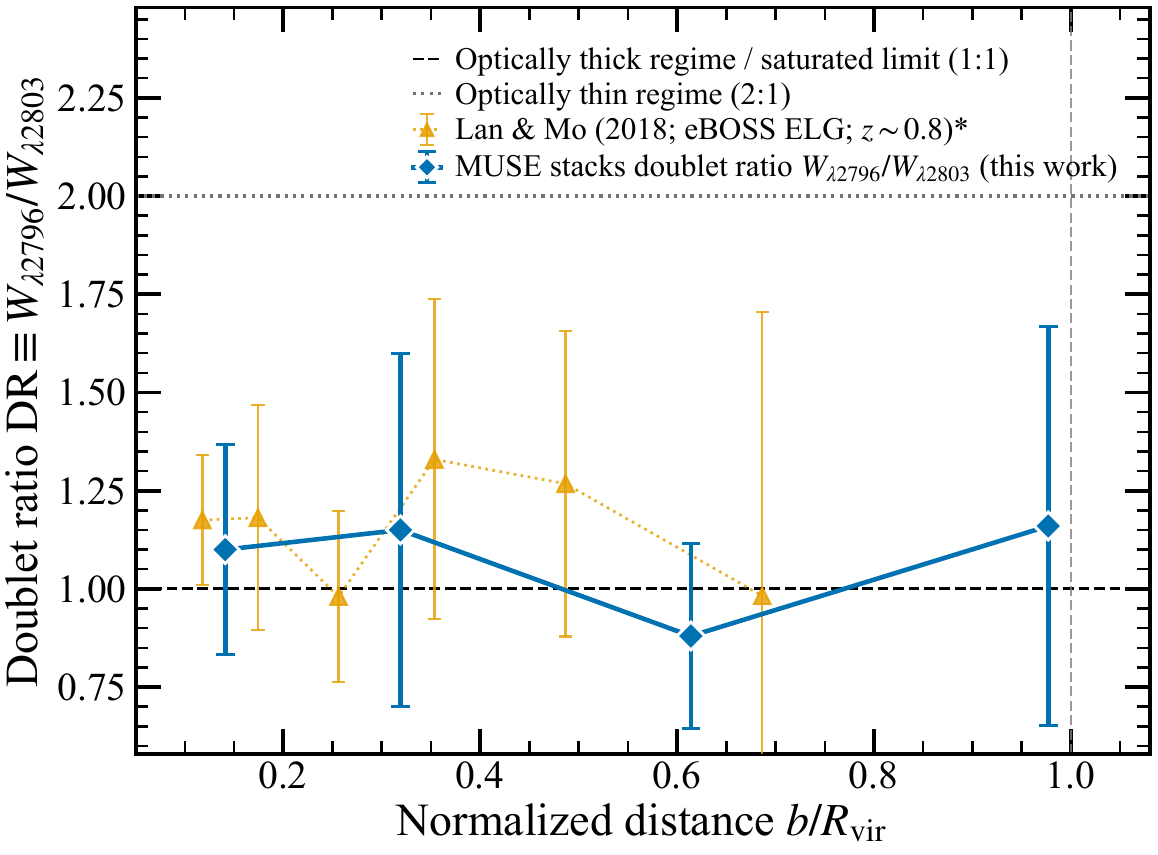}
    \caption{Stacked {\MgII} DR of our sample as a function of virial-normalised distance $b / R_{\mathrm{vir}}$ (blue diamonds), compared to eBOSS ELG stacks (yellow triangles; \citeads{2018ApJ...866...36L}). Horizontal lines indicate the optically thick (1:1; dashed) and optically thin (2:1; dotted) limits. Quasar-sightline studies are marked with asterisks ($*$).}
    \label{fig:cgm_fcov_dr}
\end{figure}

As shown in Fig.~\ref{fig:cgm_fcov_dr}, DR of the stacked {\MgII} within the virial radius ($b / R_{\mathrm{vir}} \le 1.2$, where both transitions are detected at $\ge 2\sigma$) remains nearly constant at $\mathrm{DR} = 0.88$--1.16. These values lie near the saturated 1:1 DR limit and agree well with composite eBOSS ELG measurements ($\mathrm{DR} \approx 1.0$--1.3; \citeads{2018ApJ...866...36L}), derived from their $\langle W_{\lambda 2796} \rangle$ and $\langle W_{\lambda 2803} \rangle$ measurements, assuming a typical virial radius of 200\,kpc for their sample.

The combination of a consistent near-saturated DR ($\mathrm{DR} \approx 0.9$--1.2) and a rapidly declining equivalent width across $b / R_{\mathrm{vir}} \le 1.2$ ($W_{\lambda 2796}$ dropping from 0.81\,{\AA} to 0.10\,{\AA}) provides direct evidence for a clumpy CGM. Rather than forming a smooth volume-filling medium that becomes progressively optically thin at larger radii, cool {\MgII} gas can reside in discrete, optically thick cloudlets whose spatial covering factor decreases with increasing radii. Both our blindly selected MUSE ELG stacked measurements from galaxy sightlines and eBOSS stacks from quasar sightlines (\citeads{2018ApJ...866...36L}) support the patchy gaseous halo scenario (\citeads{2008AJ....135..922K}; \citeads{2013ApJ...763L..42C}; \citeads{2018Natur.554..493L}; \citeads{2026arXiv260611089G}).

\section{Conclusions}
\label{sec:conclusion}

In this work, we have investigated the spatial distribution of the cool CGM and its dependence on host galaxy properties, traced by {\MgII}\,$\lambda\lambda 2796, 2803$ absorption around an untargeted census of intermediate-redshift ($0.7 \lesssim z \lesssim 2.3$) ELGs across nine deep MUSE archival fields ($\ge 10$\,h exposure), through the paired background-galaxy sightlines. By combining blind 3D emission-line source detection with public MUSE HUDF DR2 catalogues \citepads{2023A&A...670A...4B}, we constructed a sample of 2368 continuum-normalised background-galaxy spectral cutouts probing foreground galaxies within $b \le 100$\,kpc ($\Delta v > 500\,\mathrm{km\,s^{-1}}$). Using S/N-weighted composite stacking with foreground-galaxy cluster bootstrapping, combined with \texttt{Prospector} and \texttt{Bagpipes} SED modelling, we characterised the cool CGM of typical SFMS galaxies down to the low-mass regime (sample median $\log_{10}[M_\star / M_\odot] = 9.06$, with 95.3\% having $\log_{10}[\mathrm{sSFR}/\mathrm{yr}^{-1}] \ge -10.0$). Our main findings are summarised as follows:
\begin{enumerate}
    \item Both $W_{\lambda 2796}$ and $f_c(W_{\lambda 2796} > 0.4\,\text{\AA})$ decline monotonically with physical impact parameter $b$. At fixed $b$, our full-sample profile lies below quasar-absorber and colour-selected ELG surveys of more massive galaxies, but agrees with untargeted IFU surveys of comparable median stellar mass \citepads{2021MNRAS.508.4573D}. Normalising by $R_{\mathrm{vir}}$ removes most of this offset and brings our stacks into agreement with virial-scaled quasar-sightline relations (\citeads{2013ApJ...763L..42C}; \citeads{2013ApJ...779...87C}; \citeads{2020ApJ...897...97L}; \citeads{2021MNRAS.502.4743H}), showing that the extent of cool {\MgII} gas scales with the host halo size.
    
    \item Host stellar mass is the main driver of the {\MgII} radial distribution. Across three stellar mass bins, $W_{\lambda 2796}(b)$ and $f_c(b)$ increase monotonically with $M_\star$ at all radii. In the inner CGM ($20\,\mathrm{kpc} < b \le 50\,\mathrm{kpc}$), the total doublet EW scales with stellar mass with a power-law slope that is consistent with DESI ELGs below $M_\star \approx 10^{10}\,M_\odot$ \citepads{2025ApJ...981...81C}. Beyond 50\,kpc, strong absorption persists only around high-mass hosts ($\log_{10}[M_\star / M_\odot] \ge 9.8$), whereas dwarf hosts ($\log_{10}[M_\star / M_\odot] < 9.0$) stay below $f_c \lesssim 0.2$ at all radii. The lower full-sample {\MgII} profiles in blind IFU surveys therefore reflect their large fraction of low-mass halos.
    
    \item We find weak sSFR modulation on the {\MgII} absorption along the SFMS. Splitting the intermediate- and high-mass bins at their median sSFR produces statistically consistent $W_{\lambda 2796}(b)$ profiles. Because most of our blind MUSE hosts lie on the SFMS, the high- and low-sSFR subsamples differ by only $\Delta\log_{10}\mathrm{sSFR} \lesssim 0.6$\,dex, and \citetads{2010ApJ...724L.176C} predicts a weak $\mathrm{sSFR}^{0.20}$ scaling of $W_{\lambda 2796}$, in line with other blind MUSE surveys (\citeads{2020MNRAS.499.5022D, 2021MNRAS.508.4573D}). Stronger sSFR trends in earlier studies can come from comparing star-forming against passive galaxies over more than 2\,dex in sSFR (\citeads{2011ApJ...743...10B}; \citeads{2014ApJ...795...31L}; \citeads{2018ApJ...853...95R}).
    
    \item After matching the stellar mass distributions of our low-redshift ($\langle z \rangle = 0.90$) and high-redshift ($\langle z \rangle = 1.43$) subsamples following \citetads{2025ApJ...981...81C}, we see no significant redshift evolution in $W_{\lambda 2796}(b)$ within $b < 65$\,kpc or in $f_c(b / R_{\mathrm{vir}})$ within $b / R_{\mathrm{vir}} \le 0.8$, consistent with \citetads{2020MNRAS.499.5022D} and \citetads{2025ApJ...981...81C}. At larger radii, the high-redshift stack rises modestly ($\sim 2\sigma$) above the low-redshift profile, matching the mild outer-halo increase in \citetads{2013ApJ...776..115N}. However, we note that stacking across all sightlines may also dilute any evolution confined to the strongest ($W_{\lambda 2796} > 1\,\mathrm{\AA}$) absorbers \citepads{2020ApJ...897...97L}.
    
    \item We find a clumpy, optically thick structure for cool CGM. Within the virial radius, the stacked {\MgII} DR remains nearly constant near the optically thick limit ($\mathrm{DR} = 0.88$--1.16), consistent with eBOSS ELG stacks of \citetads{2018ApJ...866...36L}. As the equivalent width and covering fraction of {\MgII} decline at least by a factor of five across the virial radius at the same time, this can rule out a smooth, volume-filling medium that becomes progressively optically thin at larger radii, and instead supports a patchy CGM composed of discrete, optically thick {\MgII} cloudlets whose spatial covering factor decreases outward.
\end{enumerate}
Using nine deep MUSE fields, we probe the cool {\MgII} CGM in untargeted galaxy-pair stacks down to the dwarf-galaxy regime ($\langle \log_{10}[M_\star / M_\odot] \rangle = 8.37$ in our low-mass bin), but the current sample is still too small to bin simultaneously in stellar mass, sSFR, and redshift. As a result, the outer halo of our low-mass galaxies remains an upper limit, and the mild high-redshift excess at large radii is still tentative. Combining more deep fields from the MUSE archive and future wide-field IFU surveys will provide the pair statistics needed to test both.

\begin{acknowledgements}
We thank Glenn G. Kacprzak and Pasquier Noterdaeme for fruitful discussions. We thank the ESO Office for Science in Santiago for funding a studentship for GM to work on this project. GM and LC are supported by the Independent Research Fund Denmark (DFF-2032-00071). The Cosmic Dawn Center (DAWN) is funded by the Danish National Research Foundation under grant DNRF140. ECH is a Vaidya-Raychaudhuri fellow.

Based on observations collected at the European Southern Observatory under ESO programmes 094.A-0396, 095.A-0708, 096.A-0345, 295.A-5029, 0104.A-0379, 095.B-0419, 094.A-0525, 095.A-0365, 096.A-0164, 0100.A-0089, 0101.A-0287, and 0102.A-0712.

Based on data obtained from the ESO Science Archive Facility with DOIs: \url{https://doi.org/10.18727/archive/84} and
\url{https://doi.org/10.18727/archive/85}.

This work made use of NumPy \citepads{2020Natur.585..357H}, Matplotlib \citepads{2007CSE.....9...90H}, SciPy \citepads{2020NaMet..17..261V}, and Astropy\footnote{\href{https://www.astropy.org}{https://www.astropy.org}}: a community-developed core Python package and an ecosystem of tools and resources for astronomy \citepads{2022ApJ...935..167A}.
\end{acknowledgements}

\bibliographystyle{aa}
\bibliography{ref}

@ARTICLE{2020A&A...641A..28W,
       author = {{Weilbacher}, Peter M. and {Palsa}, Ralf and {Streicher}, Ole and {Bacon}, Roland and {Urrutia}, Tanya and {Wisotzki}, Lutz and {Conseil}, Simon and {Husemann}, Bernd and {Jarno}, Aur{\'e}lien and {Kelz}, Andreas and {P{\'e}contal-Rousset}, Arlette and {Richard}, Johan and {Roth}, Martin M. and {Selman}, Fernando and {Vernet}, Jo{\"e}l},
        title = "{The data processing pipeline for the MUSE instrument}",
      journal = {\aap},
         year = 2020,
        month = sep,
       volume = {641},
          eid = {A28},
        pages = {A28},
          doi = {10.1051/0004-6361/202037855},
archivePrefix = {arXiv},
       eprint = {2006.08638},
 primaryClass = {astro-ph.IM},
       adsurl = {https://scixplorer.org/abs/2020A&A...641A..28W}
}

@ARTICLE{2017A&A...602A.111H,
       author = {{Herenz}, Edmund Christian and {Wisotzki}, Lutz},
        title = "{LSDCat: Detection and cataloguing of emission-line sources in integral-field spectroscopy datacubes}",
      journal = {\aap},
         year = 2017,
        month = jun,
       volume = {602},
          eid = {A111},
        pages = {A111},
          doi = {10.1051/0004-6361/201629507},
archivePrefix = {arXiv},
       eprint = {1703.05166},
 primaryClass = {astro-ph.IM},
       adsurl = {https://ui.adsabs.harvard.edu/abs/2017A&A...602A.111H}
}

@ARTICLE{2023A&A...670A...4B,
       author = {{Bacon}, Roland and {Brinchmann}, Jarle and {Conseil}, Simon and {Maseda}, Michael and {Nanayakkara}, Themiya and {Wendt}, Martin and {Bacher}, Raphael and {Mary}, David and {Weilbacher}, Peter M. and {Krajnovi{\'c}}, Davor and {Boogaard}, Leindert and {Bouch{\'e}}, Nicolas and {Contini}, Thierry and {Epinat}, Beno{\^\i}t and {Feltre}, Anna and {Guo}, Yucheng and {Herenz}, Christian and {Kollatschny}, Wolfram and {Kusakabe}, Haruka and {Leclercq}, Floriane and {Michel-Dansac}, L{\'e}o and {Pello}, Roser and {Richard}, Johan and {Roth}, Martin and {Salvignol}, Gregory and {Schaye}, Joop and {Steinmetz}, Matthias and {Tresse}, Laurence and {Urrutia}, Tanya and {Verhamme}, Anne and {Vitte}, Eloise and {Wisotzki}, Lutz and {Zoutendijk}, Sebastiaan L.},
        title = "{The MUSE Hubble Ultra Deep Field surveys: Data release II}",
      journal = {\aap},
         year = 2023,
        month = feb,
       volume = {670},
          eid = {A4},
        pages = {A4},
          doi = {10.1051/0004-6361/202244187},
archivePrefix = {arXiv},
       eprint = {2211.08493},
 primaryClass = {astro-ph.GA},
       adsurl = {https://ui.adsabs.harvard.edu/abs/2023A&A...670A...4B}
}

@ARTICLE{2019MNRAS.490.1451F,
       author = {{Fossati}, M. and {Fumagalli}, M. and {Lofthouse}, E.~K. and {D'Odorico}, V. and {Lusso}, E. and {Cantalupo}, S. and {Cooke}, R.~J. and {Cristiani}, S. and {Haardt}, F. and {Morris}, S.~L. and {Peroux}, C. and {Prichard}, L.~J. and {Rafelski}, M. and {Smail}, I. and {Theuns}, T.},
        title = "{The MUSE Ultra Deep Field (MUDF). II. Survey design and the gaseous properties of galaxy groups at 0.5 < z < 1.5}",
      journal = {\mnras},
         year = 2019,
        month = nov,
       volume = {490},
       number = {1},
        pages = {1451-1469},
          doi = {10.1093/mnras/stz2693},
archivePrefix = {arXiv},
       eprint = {1909.04672},
 primaryClass = {astro-ph.GA},
       adsurl = {https://ui.adsabs.harvard.edu/abs/2019MNRAS.490.1451F}
}

@ARTICLE{2016A&C....15...61H,
       author = {{Hinton}, S.~R. and {Davis}, Tamara M. and {Lidman}, C. and {Glazebrook}, K. and {Lewis}, G.~F.},
        title = "{MARZ: Manual and automatic redshifting software}",
      journal = {Astronomy and Computing},
         year = 2016,
        month = apr,
       volume = {15},
        pages = {61-71},
          doi = {10.1016/j.ascom.2016.03.001},
archivePrefix = {arXiv},
       eprint = {1603.09438},
 primaryClass = {astro-ph.IM},
       adsurl = {https://ui.adsabs.harvard.edu/abs/2016A&C....15...61H}
}

@ARTICLE{2013ApJ...776..115N,
       author = {{Nielsen}, Nikole M. and {Churchill}, Christopher W. and {Kacprzak}, Glenn G.},
        title = "{MAGIICAT II. General Characteristics of the Mg II Absorbing Circumgalactic Medium}",
      journal = {\apj},
         year = 2013,
        month = oct,
       volume = {776},
       number = {2},
          eid = {115},
        pages = {115},
          doi = {10.1088/0004-637X/776/2/115},
archivePrefix = {arXiv},
       eprint = {1211.1380},
 primaryClass = {astro-ph.CO},
       adsurl = {https://ui.adsabs.harvard.edu/abs/2013ApJ...776..115N}
}

@ARTICLE{2010ApJ...714.1521C,
       author = {{Chen}, Hsiao-Wen and {Helsby}, Jennifer E. and {Gauthier}, Jean-Ren{\'e} and {Shectman}, Stephen A. and {Thompson}, Ian B. and {Tinker}, Jeremy L.},
        title = "{An Empirical Characterization of Extended Cool Gas Around Galaxies Using Mg II Absorption Features}",
      journal = {\apj},
         year = 2010,
        month = may,
       volume = {714},
       number = {2},
        pages = {1521-1541},
          doi = {10.1088/0004-637X/714/2/1521},
archivePrefix = {arXiv},
       eprint = {1004.0705},
 primaryClass = {astro-ph.CO},
       adsurl = {https://ui.adsabs.harvard.edu/abs/2010ApJ...714.1521C}
}

@ARTICLE{2019A&A...624A.141U,
       author = {{Urrutia}, T. and {Wisotzki}, L. and {Kerutt}, J. and {Schmidt}, K.~B. and {Herenz}, E.~C. and {Klar}, J. and {Saust}, R. and {Werhahn}, M. and {Diener}, C. and {Caruana}, J. and {Krajnovi{\'c}}, D. and {Bacon}, R. and {Boogaard}, L. and {Brinchmann}, J. and {Enke}, H. and {Maseda}, M. and {Nanayakkara}, T. and {Richard}, J. and {Steinmetz}, M. and {Weilbacher}, P.~M.},
        title = "{The MUSE-Wide Survey: survey description and first data release}",
      journal = {\aap},
         year = 2019,
        month = apr,
       volume = {624},
          eid = {A141},
        pages = {A141},
          doi = {10.1051/0004-6361/201834656},
archivePrefix = {arXiv},
       eprint = {1811.06549},
 primaryClass = {astro-ph.GA},
       adsurl = {https://ui.adsabs.harvard.edu/abs/2019A&A...624A.141U}
}

@software{2016ascl.soft11003B,
       author = {{Bacon}, Roland and {Piqueras}, Laure and {Conseil}, Simon and {Richard}, Johan and {Shepherd}, Martin},
        title = "{MPDAF: MUSE Python Data Analysis Framework}",
 howpublished = {Astrophysics Source Code Library, record ascl:1611.003},
         year = 2016,
        month = nov,
          eid = {ascl:1611.003},
       adsurl = {https://ui.adsabs.harvard.edu/abs/2016ascl.soft11003B}
}

@ARTICLE{2014MNRAS.441.2440B,
       author = {{Baldry}, I.~K. and {Alpaslan}, M. and {Bauer}, A.~E. and {Bland-Hawthorn}, J. and {Brough}, S. and {Cluver}, M.~E. and {Croom}, S.~M. and {Davies}, L.~J.~M. and {Driver}, S.~P. and {Gunawardhana}, M.~L.~P. and {Holwerda}, B.~W. and {Hopkins}, A.~M. and {Kelvin}, L.~S. and {Liske}, J. and {L{\'o}pez-S{\'a}nchez}, {\'A}. R. and {Loveday}, J. and {Norberg}, P. and {Peacock}, J. and {Robotham}, A.~S.~G. and {Taylor}, E.~N.},
        title = "{Galaxy And Mass Assembly (GAMA): AUTOZ spectral redshift measurements, confidence and errors}",
      journal = {\mnras},
         year = 2014,
        month = jul,
       volume = {441},
       number = {3},
        pages = {2440-2451},
          doi = {10.1093/mnras/stu727},
archivePrefix = {arXiv},
       eprint = {1404.2626},
 primaryClass = {astro-ph.IM},
       adsurl = {https://ui.adsabs.harvard.edu/abs/2014MNRAS.441.2440B}
}

@ARTICLE{2017A&A...608A...2I,
       author = {{Inami}, H. and {Bacon}, R. and {Brinchmann}, J. and {Richard}, J. and {Contini}, T. and {Conseil}, S. and {Hamer}, S. and {Akhlaghi}, M. and {Bouch{\'e}}, N. and {Cl{\'e}ment}, B. and {Desprez}, G. and {Drake}, A.~B. and {Hashimoto}, T. and {Leclercq}, F. and {Maseda}, M. and {Michel-Dansac}, L. and {Paalvast}, M. and {Tresse}, L. and {Ventou}, E. and {Kollatschny}, W. and {Boogaard}, L.~A. and {Finley}, H. and {Marino}, R.~A. and {Schaye}, J. and {Wisotzki}, L.},
        title = "{The MUSE Hubble Ultra Deep Field Survey. II. Spectroscopic redshifts and comparisons to color selections of high-redshift galaxies}",
      journal = {\aap},
         year = 2017,
        month = dec,
       volume = {608},
          eid = {A2},
        pages = {A2},
          doi = {10.1051/0004-6361/201731195},
archivePrefix = {arXiv},
       eprint = {1710.03773},
 primaryClass = {astro-ph.GA},
       adsurl = {https://ui.adsabs.harvard.edu/abs/2017A&A...608A...2I}
}

@ARTICLE{2003ApJ...588...65S,
       author = {{Shapley}, Alice E. and {Steidel}, Charles C. and {Pettini}, Max and {Adelberger}, Kurt L.},
        title = "{Rest-Frame Ultraviolet Spectra of z\raisebox{-0.5ex}\textasciitilde3 Lyman Break Galaxies}",
      journal = {\apj},
         year = 2003,
        month = may,
       volume = {588},
       number = {1},
        pages = {65-89},
          doi = {10.1086/373922},
archivePrefix = {arXiv},
       eprint = {astro-ph/0301230},
 primaryClass = {astro-ph},
       adsurl = {https://ui.adsabs.harvard.edu/abs/2003ApJ...588...65S}
}

@ARTICLE{2016MNRAS.458.3210S,
       author = {{Soto}, Kurt T. and {Lilly}, Simon J. and {Bacon}, Roland and {Richard}, Johan and {Conseil}, Simon},
        title = "{ZAP - enhanced PCA sky subtraction for integral field spectroscopy}",
      journal = {\mnras},
         year = 2016,
        month = may,
       volume = {458},
       number = {3},
        pages = {3210-3220},
          doi = {10.1093/mnras/stw474},
archivePrefix = {arXiv},
       eprint = {1602.08037},
 primaryClass = {astro-ph.IM},
       adsurl = {https://ui.adsabs.harvard.edu/abs/2016MNRAS.458.3210S}
}

@ARTICLE{2018ApJ...869..153N,
       author = {{Nielsen}, Nikole M. and {Kacprzak}, Glenn G. and {Pointon}, Stephanie K. and {Churchill}, Christopher W. and {Murphy}, Michael T.},
        title = "{MAGIICAT VI. The Mg II Intragroup Medium Is Kinematically Complex}",
      journal = {\apj},
         year = 2018,
        month = dec,
       volume = {869},
       number = {2},
          eid = {153},
        pages = {153},
          doi = {10.3847/1538-4357/aaedbd},
archivePrefix = {arXiv},
       eprint = {1808.09562},
 primaryClass = {astro-ph.GA},
       adsurl = {https://ui.adsabs.harvard.edu/abs/2018ApJ...869..153N}
}

@ARTICLE{2022A&A...666A..56M,
       author = {{M{\'e}ndez-Hern{\'a}ndez}, H. and {Cassata}, P. and {Ibar}, E. and {Amor{\'\i}n}, R. and {Aravena}, M. and {Bardelli}, S. and {Cucciati}, O. and {Garilli}, B. and {Giavalisco}, M. and {Guaita}, L. and {Hathi}, N. and {Koekemoer}, A. and {Le Brun}, V. and {Lemaux}, B.~C. and {Maccagni}, D. and {Ribeiro}, B. and {Tasca}, L. and {Tejos}, N. and {Thomas}, R. and {Tresse}, L. and {Vergani}, D. and {Zamorani}, G. and {Zucca}, E.},
        title = "{Metal content of the circumgalactic medium around star-forming galaxies at z {\ensuremath{\sim}} 2.6 as revealed by the VIMOS Ultra-Deep Survey}",
      journal = {\aap},
         year = 2022,
        month = oct,
       volume = {666},
          eid = {A56},
        pages = {A56},
          doi = {10.1051/0004-6361/202142553},
archivePrefix = {arXiv},
       eprint = {2206.08923},
 primaryClass = {astro-ph.GA},
       adsurl = {https://ui.adsabs.harvard.edu/abs/2022A&A...666A..56M}
}

@ARTICLE{2025ApJ...981...81C,
       author = {{Chen}, Zeyu and {Wang}, Enci and {Zou}, Hu and {Zou}, Siwei and {Gao}, Yang and {Wang}, Huiyuan and {Yu}, Haoran and {Jia}, Cheng and {Li}, Haixin and {Ma}, Chengyu and {Yao}, Yao and {Ding}, Weiyu and {Zhu}, Runyu},
        title = "{The Circumgalactic Medium Traced by Mg II Absorption with DESI: Dependence on Galaxy Stellar Mass, Star Formation Rate, and Azimuthal Angle}",
      journal = {\apj},
         year = 2025,
        month = mar,
       volume = {981},
       number = {1},
          eid = {81},
        pages = {81},
          doi = {10.3847/1538-4357/ada942},
archivePrefix = {arXiv},
       eprint = {2411.08485},
 primaryClass = {astro-ph.GA},
       adsurl = {https://ui.adsabs.harvard.edu/abs/2025ApJ...981...81C}
}

@ARTICLE{2013ApJ...770..130Z,
       author = {{Zhu}, Guangtun and {M{\'e}nard}, Brice},
        title = "{The JHU-SDSS Metal Absorption Line Catalog: Redshift Evolution and Properties of Mg II Absorbers}",
      journal = {\apj},
         year = 2013,
        month = jun,
       volume = {770},
       number = {2},
          eid = {130},
        pages = {130},
          doi = {10.1088/0004-637X/770/2/130},
archivePrefix = {arXiv},
       eprint = {1211.6215},
 primaryClass = {astro-ph.CO},
       adsurl = {https://ui.adsabs.harvard.edu/abs/2013ApJ...770..130Z}
}

@ARTICLE{2011ApJ...743...10B,
       author = {{Bordoloi}, R. and {Lilly}, S.~J. and {Knobel}, C. and {Bolzonella}, M. and {Kampczyk}, P. and {Carollo}, C.~M. and {Iovino}, A. and {Zucca}, E. and {Contini}, T. and {Kneib}, J.-P. and {Le Fevre}, O. and {Mainieri}, V. and {Renzini}, A. and {Scodeggio}, M. and {Zamorani}, G. and {Balestra}, I. and {Bardelli}, S. and {Bongiorno}, A. and {Caputi}, K. and {Cucciati}, O. and {de la Torre}, S. and {de Ravel}, L. and {Garilli}, B. and {Kova{\v{c}}}, K. and {Lamareille}, F. and {Le Borgne}, J.-F. and {Le Brun}, V. and {Maier}, C. and {Mignoli}, M. and {Pello}, R. and {Peng}, Y. and {Perez Montero}, E. and {Presotto}, V. and {Scarlata}, C. and {Silverman}, J. and {Tanaka}, M. and {Tasca}, L. and {Tresse}, L. and {Vergani}, D. and {Barnes}, L. and {Cappi}, A. and {Cimatti}, A. and {Coppa}, G. and {Diener}, C. and {Franzetti}, P. and {Koekemoer}, A. and {L{\'o}pez-Sanjuan}, C. and {McCracken}, H.~J. and {Moresco}, M. and {Nair}, P. and {Oesch}, P. and {Pozzetti}, L. and {Welikala}, N.},
        title = "{The Radial and Azimuthal Profiles of Mg II Absorption around 0.5 < z < 0.9 zCOSMOS Galaxies of Different Colors, Masses, and Environments}",
      journal = {\apj},
         year = 2011,
        month = dec,
       volume = {743},
       number = {1},
          eid = {10},
        pages = {10},
          doi = {10.1088/0004-637X/743/1/10},
archivePrefix = {arXiv},
       eprint = {1106.0616},
 primaryClass = {astro-ph.CO},
       adsurl = {https://ui.adsabs.harvard.edu/abs/2011ApJ...743...10B}
}

@ARTICLE{2005ApJ...629..636A,
       author = {{Adelberger}, Kurt L. and {Shapley}, Alice E. and {Steidel}, Charles C. and {Pettini}, Max and {Erb}, Dawn K. and {Reddy}, Naveen A.},
        title = "{The Connection between Galaxies and Intergalactic Absorption Lines at Redshift 2<\raisebox{-0.5ex}\textasciitildez<\raisebox{-0.5ex}\textasciitilde3}",
      journal = {\apj},
         year = 2005,
        month = aug,
       volume = {629},
       number = {2},
        pages = {636-653},
          doi = {10.1086/431753},
archivePrefix = {arXiv},
       eprint = {astro-ph/0505122},
 primaryClass = {astro-ph},
       adsurl = {https://ui.adsabs.harvard.edu/abs/2005ApJ...629..636A}
}

@ARTICLE{2010ApJ...717..289S,
       author = {{Steidel}, Charles C. and {Erb}, Dawn K. and {Shapley}, Alice E. and {Pettini}, Max and {Reddy}, Naveen and {Bogosavljevi{\'c}}, Milan and {Rudie}, Gwen C. and {Rakic}, Olivera},
        title = "{The Structure and Kinematics of the Circumgalactic Medium from Far-ultraviolet Spectra of z \raisebox{-0.5ex}\textasciitilde= 2-3 Galaxies}",
      journal = {\apj},
         year = 2010,
        month = jul,
       volume = {717},
       number = {1},
        pages = {289-322},
          doi = {10.1088/0004-637X/717/1/289},
archivePrefix = {arXiv},
       eprint = {1003.0679},
 primaryClass = {astro-ph.CO},
       adsurl = {https://ui.adsabs.harvard.edu/abs/2010ApJ...717..289S}
}

@ARTICLE{2025ApJ...994...85P,
       author = {{Prusinski}, Nikolaus Z. and {Steidel}, Charles C. and {Chen}, Yuguang},
        title = "{Mapping the z {\ensuremath{\sim}} 2 Circumgalactic Medium with KBSS Galaxy Pairs<SUP></SUP>}",
      journal = {\apj},
         year = 2025,
        month = nov,
       volume = {994},
       number = {1},
          eid = {85},
        pages = {85},
          doi = {10.3847/1538-4357/ae0921},
archivePrefix = {arXiv},
       eprint = {2503.20037},
 primaryClass = {astro-ph.GA},
       adsurl = {https://ui.adsabs.harvard.edu/abs/2025ApJ...994...85P}
}

@ARTICLE{2014ApJ...784..108B,
       author = {{Bordoloi}, R. and {Lilly}, S.~J. and {Kacprzak}, G.~G. and {Churchill}, C.~W.},
        title = "{Modeling the Distribution of Mg II Absorbers around Galaxies Using Background Galaxies and Quasars}",
      journal = {\apj},
         year = 2014,
        month = apr,
       volume = {784},
       number = {2},
          eid = {108},
        pages = {108},
          doi = {10.1088/0004-637X/784/2/108},
archivePrefix = {arXiv},
       eprint = {1211.3774},
 primaryClass = {astro-ph.CO},
       adsurl = {https://ui.adsabs.harvard.edu/abs/2014ApJ...784..108B}
}

@ARTICLE{2010ApJ...712..574R,
       author = {{Rubin}, Kate H.~R. and {Prochaska}, J. Xavier and {Koo}, David C. and {Phillips}, Andrew C. and {Weiner}, Benjamin J.},
        title = "{Galaxies Probing Galaxies: Cool Halo Gas from a z = 0.47 Post-Starburst Galaxy}",
      journal = {\apj},
         year = 2010,
        month = mar,
       volume = {712},
       number = {1},
        pages = {574-584},
          doi = {10.1088/0004-637X/712/1/574},
archivePrefix = {arXiv},
       eprint = {0907.0231},
 primaryClass = {astro-ph.CO},
       adsurl = {https://ui.adsabs.harvard.edu/abs/2010ApJ...712..574R}
}

@ARTICLE{2018ApJ...853...95R,
       author = {{Rubin}, Kate H.~R. and {Diamond-Stanic}, Aleksandar M. and {Coil}, Alison L. and {Crighton}, Neil H.~M. and {Moustakas}, John},
        title = "{Galaxies Probing Galaxies in PRIMUS. I. Sample, Spectroscopy, and Characteristics of the z\textbackslashsim 0.5 Mg II-absorbing Circumgalactic Medium}",
      journal = {\apj},
         year = 2018,
        month = jan,
       volume = {853},
       number = {1},
          eid = {95},
        pages = {95},
          doi = {10.3847/1538-4357/aa9792},
archivePrefix = {arXiv},
       eprint = {1711.08807},
 primaryClass = {astro-ph.GA},
       adsurl = {https://ui.adsabs.harvard.edu/abs/2018ApJ...853...95R}
}

@ARTICLE{2021ApJ...914...92M,
       author = {{Mortensen}, Kris and {Keerthi Vasan}, G.~C. and {Jones}, Tucker and {Faucher-Gigu{\`e}re}, Claude-Andr{\'e} and {Sanders}, Ryan L. and {Ellis}, Richard S. and {Leethochawalit}, Nicha and {Stark}, Daniel P.},
        title = "{Kinematics of the Circumgalactic Medium of a z = 0.77 Galaxy from Mg II Tomography}",
      journal = {\apj},
         year = 2021,
        month = jun,
       volume = {914},
       number = {2},
          eid = {92},
        pages = {92},
          doi = {10.3847/1538-4357/abfa11},
archivePrefix = {arXiv},
       eprint = {2006.00006},
 primaryClass = {astro-ph.GA},
       adsurl = {https://ui.adsabs.harvard.edu/abs/2021ApJ...914...92M}
}

@ARTICLE{2018Natur.554..493L,
       author = {{Lopez}, Sebastian and {Tejos}, Nicolas and {Ledoux}, C{\'e}dric and {Barrientos}, L. Felipe and {Sharon}, Keren and {Rigby}, Jane R. and {Gladders}, Michael D. and {Bayliss}, Matthew B. and {Pessa}, Ismael},
        title = "{A clumpy and anisotropic galaxy halo at redshift 1 from gravitational-arc tomography}",
      journal = {\nat},
         year = 2018,
        month = feb,
       volume = {554},
       number = {7693},
        pages = {493-496},
          doi = {10.1038/nature25436},
archivePrefix = {arXiv},
       eprint = {1801.10175},
 primaryClass = {astro-ph.GA},
       adsurl = {https://ui.adsabs.harvard.edu/abs/2018Natur.554..493L}
}

@ARTICLE{2021MNRAS.507..663T,
       author = {{Tejos}, N. and {L{\'o}pez}, S. and {Ledoux}, C. and {Fern{\'a}ndez-Figueroa}, A. and {Rivas}, N. and {Sharon}, K. and {Johnston}, E.~J. and {Florian}, M.~K. and {D'Ago}, G. and {Katsianis}, A. and {Barrientos}, F. and {Berg}, T. and {Corro-Guerra}, F. and {Hamel}, M. and {Moya-Sierralta}, C. and {Poudel}, S. and {Rigby}, J.~R. and {Solimano}, M.},
        title = "{Telltale signs of metal recycling in the circumgalactic medium of a z   0.77 galaxy}",
      journal = {\mnras},
         year = 2021,
        month = oct,
       volume = {507},
       number = {1},
        pages = {663-679},
          doi = {10.1093/mnras/stab2147},
archivePrefix = {arXiv},
       eprint = {2105.01673},
 primaryClass = {astro-ph.GA},
       adsurl = {https://ui.adsabs.harvard.edu/abs/2021MNRAS.507..663T}
}

@ARTICLE{2024CmPhy...7..286B,
       author = {{Barone}, Tania M. and {Kacprzak}, Glenn G. and {Nightingale}, James W. and {Nielsen}, Nikole M. and {Glazebrook}, Karl and {Tran}, Kim-Vy H. and {Jones}, Tucker and {Nateghi}, Hasti and {Vasan Gopala Chandrasekaran}, Keerthi and {Sahu}, Nandini and {Nanayakkara}, Themiya and {Skobe}, Hannah and {van de Sande}, Jesse and {Lopez}, Sebastian and {Lewis}, Geraint F.},
        title = "{Gravitational lensing reveals cool gas within 10-20 kpc around a quiescent galaxy}",
      journal = {Communications Physics},
         year = 2024,
        month = dec,
       volume = {7},
       number = {1},
          eid = {286},
        pages = {286},
          doi = {10.1038/s42005-024-01778-4},
archivePrefix = {arXiv},
       eprint = {2408.07984},
 primaryClass = {astro-ph.GA},
       adsurl = {https://ui.adsabs.harvard.edu/abs/2024CmPhy...7..286B}
}

@ARTICLE{2018MNRAS.480.4379C,
       author = {{Carnall}, A.~C. and {McLure}, R.~J. and {Dunlop}, J.~S. and {Dav{\'e}}, R.},
        title = "{Inferring the star formation histories of massive quiescent galaxies with BAGPIPES: evidence for multiple quenching mechanisms}",
      journal = {\mnras},
         year = 2018,
        month = nov,
       volume = {480},
       number = {4},
        pages = {4379-4401},
          doi = {10.1093/mnras/sty2169},
archivePrefix = {arXiv},
       eprint = {1712.04452},
 primaryClass = {astro-ph.GA},
       adsurl = {https://ui.adsabs.harvard.edu/abs/2018MNRAS.480.4379C}
}

@ARTICLE{2013MNRAS.428.3121M,
       author = {{Moster}, Benjamin P. and {Naab}, Thorsten and {White}, Simon D.~M.},
        title = "{Galactic star formation and accretion histories from matching galaxies to dark matter haloes}",
      journal = {\mnras},
         year = 2013,
        month = feb,
       volume = {428},
       number = {4},
        pages = {3121-3138},
          doi = {10.1093/mnras/sts261},
archivePrefix = {arXiv},
       eprint = {1205.5807},
 primaryClass = {astro-ph.CO},
       adsurl = {https://ui.adsabs.harvard.edu/abs/2013MNRAS.428.3121M}
}

@ARTICLE{2021ApJS..254...22J,
       author = {{Johnson}, Benjamin D. and {Leja}, Joel and {Conroy}, Charlie and {Speagle}, Joshua S.},
        title = "{Stellar Population Inference with Prospector}",
      journal = {\apjs},
         year = 2021,
        month = jun,
       volume = {254},
       number = {2},
          eid = {22},
        pages = {22},
          doi = {10.3847/1538-4365/abef67},
archivePrefix = {arXiv},
       eprint = {2012.01426},
 primaryClass = {astro-ph.GA},
       adsurl = {https://ui.adsabs.harvard.edu/abs/2021ApJS..254...22J}
}

@ARTICLE{2015AJ....150...31R,
       author = {{Rafelski}, Marc and {Teplitz}, Harry I. and {Gardner}, Jonathan P. and {Coe}, Dan and {Bond}, Nicholas A. and {Koekemoer}, Anton M. and {Grogin}, Norman and {Kurczynski}, Peter and {McGrath}, Elizabeth J. and {Bourque}, Matthew and {Atek}, Hakim and {Brown}, Thomas M. and {Colbert}, James W. and {Codoreanu}, Alex and {Ferguson}, Henry C. and {Finkelstein}, Steven L. and {Gawiser}, Eric and {Giavalisco}, Mauro and {Gronwall}, Caryl and {Hanish}, Daniel J. and {Lee}, Kyoung-Soo and {Mehta}, Vihang and {de Mello}, Duilia F. and {Ravindranath}, Swara and {Ryan}, Russell E. and {Scarlata}, Claudia and {Siana}, Brian and {Soto}, Emmaris and {Voyer}, Elysse N.},
        title = "{UVUDF: Ultraviolet Through Near-infrared Catalog and Photometric Redshifts of Galaxies in the Hubble Ultra Deep Field}",
      journal = {\aj},
         year = 2015,
        month = jul,
       volume = {150},
       number = {1},
          eid = {31},
        pages = {31},
          doi = {10.1088/0004-6256/150/1/31},
archivePrefix = {arXiv},
       eprint = {1505.01160},
 primaryClass = {astro-ph.GA},
       adsurl = {https://ui.adsabs.harvard.edu/abs/2015AJ....150...31R}
}

@ARTICLE{2003MNRAS.344.1000B,
       author = {{Bruzual}, G. and {Charlot}, S.},
        title = "{Stellar population synthesis at the resolution of 2003}",
      journal = {\mnras},
         year = 2003,
        month = oct,
       volume = {344},
       number = {4},
        pages = {1000-1028},
          doi = {10.1046/j.1365-8711.2003.06897.x},
archivePrefix = {arXiv},
       eprint = {astro-ph/0309134},
 primaryClass = {astro-ph},
       adsurl = {https://ui.adsabs.harvard.edu/abs/2003MNRAS.344.1000B}
}

@ARTICLE{2001MNRAS.322..231K,
       author = {{Kroupa}, Pavel},
        title = "{On the variation of the initial mass function}",
      journal = {\mnras},
         year = 2001,
        month = apr,
       volume = {322},
       number = {2},
        pages = {231-246},
          doi = {10.1046/j.1365-8711.2001.04022.x},
archivePrefix = {arXiv},
       eprint = {astro-ph/0009005},
 primaryClass = {astro-ph},
       adsurl = {https://ui.adsabs.harvard.edu/abs/2001MNRAS.322..231K}
}

@ARTICLE{2019ApJ...876....3L,
       author = {{Leja}, Joel and {Carnall}, Adam C. and {Johnson}, Benjamin D. and {Conroy}, Charlie and {Speagle}, Joshua S.},
        title = "{How to Measure Galaxy Star Formation Histories. II. Nonparametric Models}",
      journal = {\apj},
         year = 2019,
        month = may,
       volume = {876},
       number = {1},
          eid = {3},
        pages = {3},
          doi = {10.3847/1538-4357/ab133c},
archivePrefix = {arXiv},
       eprint = {1811.03637},
 primaryClass = {astro-ph.GA},
       adsurl = {https://ui.adsabs.harvard.edu/abs/2019ApJ...876....3L}
}

@ARTICLE{2000ApJ...533..682C,
       author = {{Calzetti}, Daniela and {Armus}, Lee and {Bohlin}, Ralph C. and {Kinney}, Anne L. and {Koornneef}, Jan and {Storchi-Bergmann}, Thaisa},
        title = "{The Dust Content and Opacity of Actively Star-forming Galaxies}",
      journal = {\apj},
         year = 2000,
        month = apr,
       volume = {533},
       number = {2},
        pages = {682-695},
          doi = {10.1086/308692},
archivePrefix = {arXiv},
       eprint = {astro-ph/9911459},
 primaryClass = {astro-ph},
       adsurl = {https://ui.adsabs.harvard.edu/abs/2000ApJ...533..682C}
}

@ARTICLE{2018ApJ...866...36L,
       author = {{Lan}, Ting-Wen and {Mo}, Houjun},
        title = "{The Circumgalactic Medium of eBOSS Emission Line Galaxies: Signatures of Galactic Outflows in Gas Distribution and Kinematics}",
      journal = {\apj},
         year = 2018,
        month = oct,
       volume = {866},
       number = {1},
          eid = {36},
        pages = {36},
          doi = {10.3847/1538-4357/aadc08},
archivePrefix = {arXiv},
       eprint = {1806.05786},
 primaryClass = {astro-ph.GA},
       adsurl = {https://ui.adsabs.harvard.edu/abs/2018ApJ...866...36L}
}

@ARTICLE{2021MNRAS.502.4743H,
       author = {{Huang}, Yun-Hsin and {Chen}, Hsiao-Wen and {Shectman}, Stephen A. and {Johnson}, Sean D. and {Zahedy}, Fakhri S. and {Helsby}, Jennifer E. and {Gauthier}, Jean-Ren{\'e} and {Thompson}, Ian B.},
        title = "{A complete census of circumgalactic Mg II at redshift z {\ensuremath{\lesssim}} 0.5}",
      journal = {\mnras},
         year = 2021,
        month = apr,
       volume = {502},
       number = {4},
        pages = {4743-4761},
          doi = {10.1093/mnras/stab360},
archivePrefix = {arXiv},
       eprint = {2009.12372},
 primaryClass = {astro-ph.GA},
       adsurl = {https://ui.adsabs.harvard.edu/abs/2021MNRAS.502.4743H}
}

@ARTICLE{2021MNRAS.508.4573D,
       author = {{Dutta}, Rajeshwari and {Fumagalli}, Michele and {Fossati}, Matteo and {Bielby}, Richard M. and {Stott}, John P. and {Lofthouse}, Emma K. and {Cantalupo}, Sebastiano and {Cullen}, Fergus and {Crain}, Robert A. and {Tripp}, Todd M. and {Prochaska}, J. Xavier and {Arrigoni Battaia}, Fabrizio and {Burchett}, Joseph N. and {Fynbo}, Johan P.~U. and {Murphy}, Michael T. and {Schaye}, Joop and {Tejos}, Nicolas and {Theuns}, Tom},
        title = "{Metal-enriched halo gas across galaxy overdensities over the last 10 billion years}",
      journal = {\mnras},
         year = 2021,
        month = dec,
       volume = {508},
       number = {3},
        pages = {4573-4599},
          doi = {10.1093/mnras/stab2752},
archivePrefix = {arXiv},
       eprint = {2109.10927},
 primaryClass = {astro-ph.GA},
       adsurl = {https://ui.adsabs.harvard.edu/abs/2021MNRAS.508.4573D}
}

@ARTICLE{2016ApJ...824...24D,
       author = {{Diamond-Stanic}, Aleksandar M. and {Coil}, Alison L. and {Moustakas}, John and {Tremonti}, Christy A. and {Sell}, Paul H. and {Mendez}, Alexander J. and {Hickox}, Ryan C. and {Rudnick}, Greg H.},
        title = "{Galaxies Probing Galaxies at High Resolution: Co-rotating Gas Associated with a Milky Way Analog at z=0.4}",
      journal = {\apj},
         year = 2016,
        month = jun,
       volume = {824},
       number = {1},
          eid = {24},
        pages = {24},
          doi = {10.3847/0004-637X/824/1/24},
archivePrefix = {arXiv},
       eprint = {1507.01945},
 primaryClass = {astro-ph.GA},
       adsurl = {https://ui.adsabs.harvard.edu/abs/2016ApJ...824...24D}
}

@ARTICLE{2018MNRAS.479L..50P,
       author = {{P{\'e}roux}, C. and {Rahmani}, H. and {Arrigoni Battaia}, F. and {Augustin}, R.},
        title = "{Spatially resolved metal gas clouds}",
      journal = {\mnras},
         year = 2018,
        month = sep,
       volume = {479},
       number = {1},
        pages = {L50-L54},
          doi = {10.1093/mnrasl/sly090},
archivePrefix = {arXiv},
       eprint = {1805.07192},
 primaryClass = {astro-ph.GA},
       adsurl = {https://ui.adsabs.harvard.edu/abs/2018MNRAS.479L..50P}
}

@ARTICLE{2020MNRAS.499.5022D,
       author = {{Dutta}, Rajeshwari and {Fumagalli}, Michele and {Fossati}, Matteo and {Lofthouse}, Emma K. and {Prochaska}, J. Xavier and {Arrigoni Battaia}, Fabrizio and {Bielby}, Richard M. and {Cantalupo}, Sebastiano and {Cooke}, Ryan J. and {Murphy}, Michael T. and {O'Meara}, John M.},
        title = "{MUSE Analysis of Gas around Galaxies (MAGG) - II: metal-enriched halo gas around z {\ensuremath{\sim}} 1 galaxies}",
      journal = {\mnras},
         year = 2020,
        month = dec,
       volume = {499},
       number = {4},
        pages = {5022-5046},
          doi = {10.1093/mnras/staa3147},
archivePrefix = {arXiv},
       eprint = {2009.14219},
 primaryClass = {astro-ph.GA},
       adsurl = {https://ui.adsabs.harvard.edu/abs/2020MNRAS.499.5022D}
}

@ARTICLE{2013ApJ...763L..42C,
       author = {{Churchill}, Christopher W. and {Nielsen}, Nikole M. and {Kacprzak}, Glenn G. and {Trujillo-Gomez}, Sebastian},
        title = "{The Self-similarity of the Circumgalactic Medium with Galaxy Virial Mass: Implications for Cold-mode Accretion}",
      journal = {\apjl},
         year = 2013,
        month = feb,
       volume = {763},
       number = {2},
          eid = {L42},
        pages = {L42},
          doi = {10.1088/2041-8205/763/2/L42},
archivePrefix = {arXiv},
       eprint = {1211.1008},
 primaryClass = {astro-ph.CO},
       adsurl = {https://ui.adsabs.harvard.edu/abs/2013ApJ...763L..42C}
}

@ARTICLE{1998ApJ...495...80B,
       author = {{Bryan}, Greg L. and {Norman}, Michael L.},
        title = "{Statistical Properties of X-Ray Clusters: Analytic and Numerical Comparisons}",
      journal = {\apj},
         year = 1998,
        month = mar,
       volume = {495},
       number = {1},
        pages = {80-99},
          doi = {10.1086/305262},
archivePrefix = {arXiv},
       eprint = {astro-ph/9710107},
 primaryClass = {astro-ph},
       adsurl = {https://ui.adsabs.harvard.edu/abs/1998ApJ...495...80B}
}

@ARTICLE{2023AJ....165..126R,
       author = {{Raichoor}, A. and {Moustakas}, J. and {Newman}, Jeffrey A. and {Karim}, T. and {Ahlen}, S. and {Alam}, Shadab and {Bailey}, S. and {Brooks}, D. and {Dawson}, K. and {de la Macorra}, A. and {de Mattia}, A. and {Dey}, A. and {Dey}, Biprateep and {Dhungana}, G. and {Eftekharzadeh}, S. and {Eisenstein}, D.~J. and {Fanning}, K. and {Font-Ribera}, A. and {Garc{\'\i}a-Bellido}, J. and {Gazta{\~n}aga}, E. and {A Gontcho}, S. Gontcho and {Guy}, J. and {Honscheid}, K. and {Ishak}, M. and {Kehoe}, R. and {Kisner}, T. and {Kremin}, Anthony and {Lan}, Ting-Wen and {Landriau}, M. and {Le Guillou}, L. and {Levi}, Michael E. and {Magneville}, C. and {Manera}, M. and {Martini}, P. and {Meisner}, Aaron M. and {Myers}, Adam D. and {Nie}, Jundan and {Palanque-Delabrouille}, N. and {Percival}, W.~J. and {Poppett}, C. and {Prada}, F. and {Ross}, A.~J. and {Ruhlmann-Kleider}, V. and {Sabiu}, C.~G. and {Schlafly}, E.~F. and {Schlegel}, D. and {Tarl{\'e}}, Gregory and {Weaver}, B.~A. and {Y{\`e}che}, Christophe and {Zhou}, Rongpu and {Zhou}, Zhimin and {Zou}, H.},
        title = "{Target Selection and Validation of DESI Emission Line Galaxies}",
      journal = {\aj},
         year = 2023,
        month = mar,
       volume = {165},
       number = {3},
          eid = {126},
        pages = {126},
          doi = {10.3847/1538-3881/acb213},
archivePrefix = {arXiv},
       eprint = {2208.08513},
 primaryClass = {astro-ph.CO},
       adsurl = {https://ui.adsabs.harvard.edu/abs/2023AJ....165..126R}
}

@ARTICLE{2016arXiv161100036D,
       author = {{DESI Collaboration} and {Aghamousa}, Amir and {Aguilar}, Jessica and {Ahlen}, Steve and {Alam}, Shadab and {Allen}, Lori E. and {Allende Prieto}, Carlos and {Annis}, James and {Bailey}, Stephen and {Balland}, Christophe and {Ballester}, Otger and {Baltay}, Charles and {Beaufore}, Lucas and {Bebek}, Chris and {Beers}, Timothy C. and {Bell}, Eric F. and {Bernal}, Jos{\'e} Luis and {Besuner}, Robert and {Beutler}, Florian and {Blake}, Chris and {Bleuler}, Hannes and {Blomqvist}, Michael and {Blum}, Robert and {Bolton}, Adam S. and {Briceno}, Cesar and {Brooks}, David and {Brownstein}, Joel R. and {Buckley-Geer}, Elizabeth and {Burden}, Angela and {Burtin}, Etienne and {Busca}, Nicolas G. and {Cahn}, Robert N. and {Cai}, Yan-Chuan and {Cardiel-Sas}, Laia and {Carlberg}, Raymond G. and {Carton}, Pierre-Henri and {Casas}, Ricard and {Castander}, Francisco J. and {Cervantes-Cota}, Jorge L. and {Claybaugh}, Todd M. and {Close}, Madeline and {Coker}, Carl T. and {Cole}, Shaun and {Comparat}, Johan and {Cooper}, Andrew P. and {Cousinou}, M.-C. and {Crocce}, Martin and {Cuby}, Jean-Gabriel and {Cunningham}, Daniel P. and {Davis}, Tamara M. and {Dawson}, Kyle S. and {de la Macorra}, Axel and {De Vicente}, Juan and {Delubac}, Timoth{\'e}e and {Derwent}, Mark and {Dey}, Arjun and {Dhungana}, Govinda and {Ding}, Zhejie and {Doel}, Peter and {Duan}, Yutong T. and {Ealet}, Anne and {Edelstein}, Jerry and {Eftekharzadeh}, Sarah and {Eisenstein}, Daniel J. and {Elliott}, Ann and {Escoffier}, St{\'e}phanie and {Evatt}, Matthew and {Fagrelius}, Parker and {Fan}, Xiaohui and {Fanning}, Kevin and {Farahi}, Arya and {Farihi}, Jay and {Favole}, Ginevra and {Feng}, Yu and {Fernandez}, Enrique and {Findlay}, Joseph R. and {Finkbeiner}, Douglas P. and {Fitzpatrick}, Michael J. and {Flaugher}, Brenna and {Flender}, Samuel and {Font-Ribera}, Andreu and {Forero-Romero}, Jaime E. and {Fosalba}, Pablo and {Frenk}, Carlos S. and {Fumagalli}, Michele and {Gaensicke}, Boris T. and {Gallo}, Giuseppe and {Garcia-Bellido}, Juan and {Gaztanaga}, Enrique and {Pietro Gentile Fusillo}, Nicola and {Gerard}, Terry and {Gershkovich}, Irena and {Giannantonio}, Tommaso and {Gillet}, Denis and {Gonzalez-de-Rivera}, Guillermo and {Gonzalez-Perez}, Violeta and {Gott}, Shelby and {Graur}, Or and {Gutierrez}, Gaston and {Guy}, Julien and {Habib}, Salman and {Heetderks}, Henry and {Heetderks}, Ian and {Heitmann}, Katrin and {Hellwing}, Wojciech A. and {Herrera}, David A. and {Ho}, Shirley and {Holland}, Stephen and {Honscheid}, Klaus and {Huff}, Eric and {Hutchinson}, Timothy A. and {Huterer}, Dragan and {Hwang}, Ho Seong and {Illa Laguna}, Joseph Maria and {Ishikawa}, Yuzo and {Jacobs}, Dianna and {Jeffrey}, Niall and {Jelinsky}, Patrick and {Jennings}, Elise and {Jiang}, Linhua and {Jimenez}, Jorge and {Johnson}, Jennifer and {Joyce}, Richard and {Jullo}, Eric and {Juneau}, St{\'e}phanie and {Kama}, Sami and {Karcher}, Armin and {Karkar}, Sonia and {Kehoe}, Robert and {Kennamer}, Noble and {Kent}, Stephen and {Kilbinger}, Martin and {Kim}, Alex G. and {Kirkby}, David and {Kisner}, Theodore and {Kitanidis}, Ellie and {Kneib}, Jean-Paul and {Koposov}, Sergey and {Kovacs}, Eve and {Koyama}, Kazuya and {Kremin}, Anthony and {Kron}, Richard and {Kronig}, Luzius and {Kueter-Young}, Andrea and {Lacey}, Cedric G. and {Lafever}, Robin and {Lahav}, Ofer and {Lambert}, Andrew and {Lampton}, Michael and {Landriau}, Martin and {Lang}, Dustin and {Lauer}, Tod R. and {Le Goff}, Jean-Marc and {Le Guillou}, Laurent and {Le Van Suu}, Auguste and {Lee}, Jae Hyeon and {Lee}, Su-Jeong and {Leitner}, Daniela and {Lesser}, Michael and {Levi}, Michael E. and {L'Huillier}, Benjamin and {Li}, Baojiu and {Liang}, Ming and {Lin}, Huan and {Linder}, Eric and {Loebman}, Sarah R. and {Luki{\'c}}, Zarija and {Ma}, Jun and {MacCrann}, Niall and {Magneville}, Christophe and {Makarem}, Laleh and {Manera}, Marc and {Manser}, Christopher J. and {Marshall}, Robert and {Martini}, Paul and {Massey}, Richard and {Matheson}, Thomas and {McCauley}, Jeremy and {McDonald}, Patrick and {McGreer}, Ian D. and {Meisner}, Aaron and {Metcalfe}, Nigel and {Miller}, Timothy N. and {Miquel}, Ramon and {Moustakas}, John and {Myers}, Adam and {Naik}, Milind and {Newman}, Jeffrey A. and {Nichol}, Robert C. and {Nicola}, Andrina and {Nicolati da Costa}, Luiz and {Nie}, Jundan and {Niz}, Gustavo and {Norberg}, Peder and {Nord}, Brian and {Norman}, Dara and {Nugent}, Peter and {O'Brien}, Thomas and {Oh}, Minji and {Olsen}, Knut A.~G.},
        title = "{The DESI Experiment Part I: Science,Targeting, and Survey Design}",
      journal = {arXiv e-prints},
         year = 2016,
        month = oct,
          eid = {arXiv:1611.00036},
        pages = {arXiv:1611.00036},
          doi = {10.48550/arXiv.1611.00036},
archivePrefix = {arXiv},
       eprint = {1611.00036},
 primaryClass = {astro-ph.IM},
       adsurl = {https://ui.adsabs.harvard.edu/abs/2016arXiv161100036D}
}

@ARTICLE{2024ApJ...977..225L,
       author = {{Lan}, Ting-Wen and {Prochaska}, J. Xavier and {Moustakas}, John and {Siudek}, Ma{\l}gorzata and {Aguilar}, J. and {Ahlen}, S. and {Bianchi}, D. and {Brooks}, D. and {Claybaugh}, T. and {Cole}, S. and {Dawson}, K. and {de la Macorra}, A. and {Doel}, P. and {Forero-Romero}, J.~E. and {Gazta{\~n}aga}, E. and {Gontcho A Gontcho}, S. and {Gutierrez}, G. and {Guy}, J. and {Honscheid}, K. and {Kehoe}, R. and {Kisner}, T. and {Lambert}, A. and {Landriau}, M. and {Meisner}, A. and {Miquel}, R. and {Mu{\~n}oz-Guti{\'e}rrez}, A. and {Newman}, J.~A. and {Poppett}, C. and {Prada}, F. and {Rossi}, G. and {Sanchez}, E. and {Schubnell}, M. and {Seo}, H. and {Sprayberry}, D. and {Tarl{\'e}}, G. and {Weaver}, B.~A. and {Zou}, H.},
        title = "{DESI Emission-line Galaxies: Unveiling the Diversity of [O II] Profiles and Its Links to Star Formation and Morphology}",
      journal = {\apj},
         year = 2024,
        month = dec,
       volume = {977},
       number = {2},
          eid = {225},
        pages = {225},
          doi = {10.3847/1538-4357/ad8f33},
archivePrefix = {arXiv},
       eprint = {2410.07601},
 primaryClass = {astro-ph.GA},
       adsurl = {https://ui.adsabs.harvard.edu/abs/2024ApJ...977..225L}
}

@ARTICLE{2025MNRAS.538.1216Y,
       author = {{Yuan}, Sihan and {Wechsler}, Risa H. and {Wang}, Yunchong and {de los Reyes}, Mithi A.~C. and {Myles}, Justin and {Rocher}, Antoine and {Hadzhiyska}, Boryana and {Aguilar}, Jessica Nicole and {Ahlen}, Steven and {Brooks}, David and {Claybaugh}, Todd and {Cole}, Shaun and {de la Macorra}, Axel and {Forero-Romero}, Jaime E. and {Gontcho}, Satya Gontcho A. and {Guy}, Julien and {Honscheid}, Klaus and {Kisner}, Theodore and {Levi}, Michael and {Manera}, Marc and {Meisner}, Aaron and {Miquel}, Ramon and {Moustakas}, John and {Nie}, Jundan and {Palanque-Delabrouille}, Nathalie and {Poppett}, Claire and {Rezaie}, Mehdi and {Ross}, Ashley J. and {Rossi}, Graziano and {Sanchez}, Eusebio and {Schubnell}, Michael and {Seo}, Hee-Jong and {Tarl{\'e}}, Gregory and {Weaver}, Benjamin Alan and {Zhou}, Zhimin},
        title = "{Unraveling emission line galaxy conformity at z \raisebox{-0.5ex}\textasciitilde 1 with DESI early data}",
      journal = {\mnras},
         year = 2025,
        month = apr,
       volume = {538},
       number = {2},
        pages = {1216-1240},
          doi = {10.1093/mnras/staf368},
archivePrefix = {arXiv},
       eprint = {2310.09329},
 primaryClass = {astro-ph.CO},
       adsurl = {https://ui.adsabs.harvard.edu/abs/2025MNRAS.538.1216Y}
}

@ARTICLE{2018A&A...619A..27B,
       author = {{Boogaard}, Leindert A. and {Brinchmann}, Jarle and {Bouch{\'e}}, Nicolas and {Paalvast}, Mieke and {Bacon}, Roland and {Bouwens}, Rychard J. and {Contini}, Thierry and {Gunawardhana}, Madusha L.~P. and {Inami}, Hanae and {Marino}, Raffaella A. and {Maseda}, Michael V. and {Mitchell}, Peter and {Nanayakkara}, Themiya and {Richard}, Johan and {Schaye}, Joop and {Schreiber}, Corentin and {Tacchella}, Sandro and {Wisotzki}, Lutz and {Zabl}, Johannes},
        title = "{The MUSE Hubble Ultra Deep Field Survey. XI. Constraining the low-mass end of the stellar mass - star formation rate relation at z < 1}",
      journal = {\aap},
         year = 2018,
        month = nov,
       volume = {619},
          eid = {A27},
        pages = {A27},
          doi = {10.1051/0004-6361/201833136},
archivePrefix = {arXiv},
       eprint = {1808.04900},
 primaryClass = {astro-ph.GA},
       adsurl = {https://ui.adsabs.harvard.edu/abs/2018A&A...619A..27B}
}

@ARTICLE{2014ApJ...795...31L,
       author = {{Lan}, Ting-Wen and {M{\'e}nard}, Brice and {Zhu}, Guangtun},
        title = "{The Properties of the Cool Circumgalactic Gas Probed with the SDSS, WISE, and GALEX Surveys}",
      journal = {\apj},
         year = 2014,
        month = nov,
       volume = {795},
       number = {1},
          eid = {31},
        pages = {31},
          doi = {10.1088/0004-637X/795/1/31},
archivePrefix = {arXiv},
       eprint = {1404.5301},
 primaryClass = {astro-ph.GA},
       adsurl = {https://ui.adsabs.harvard.edu/abs/2014ApJ...795...31L}
}

@ARTICLE{2020ApJ...897...97L,
       author = {{Lan}, Ting-Wen},
        title = "{The Coevolution of Galaxies and the Cool Circumgalactic Medium Probed with the SDSS and DESI Legacy Imaging Surveys}",
      journal = {\apj},
         year = 2020,
        month = jul,
       volume = {897},
       number = {1},
          eid = {97},
        pages = {97},
          doi = {10.3847/1538-4357/ab989a},
archivePrefix = {arXiv},
       eprint = {1911.01271},
 primaryClass = {astro-ph.GA},
       adsurl = {https://ui.adsabs.harvard.edu/abs/2020ApJ...897...97L}
}

@ARTICLE{2014ApJS..214...15S,
       author = {{Speagle}, J.~S. and {Steinhardt}, C.~L. and {Capak}, P.~L. and {Silverman}, J.~D.},
        title = "{A Highly Consistent Framework for the Evolution of the Star-Forming ``Main Sequence'' from z \raisebox{-0.5ex}\textasciitilde 0-6}",
      journal = {\apjs},
         year = 2014,
        month = oct,
       volume = {214},
       number = {2},
          eid = {15},
        pages = {15},
          doi = {10.1088/0067-0049/214/2/15},
archivePrefix = {arXiv},
       eprint = {1405.2041},
 primaryClass = {astro-ph.GA},
       adsurl = {https://ui.adsabs.harvard.edu/abs/2014ApJS..214...15S}
}

@ARTICLE{2010ApJ...724L.176C,
       author = {{Chen}, Hsiao-Wen and {Wild}, Vivienne and {Tinker}, Jeremy L. and {Gauthier}, Jean-Ren{\'e} and {Helsby}, Jennifer E. and {Shectman}, Stephen A. and {Thompson}, Ian B.},
        title = "{What Determines the Incidence and Extent of Mg II Absorbing Gas Around Galaxies?}",
      journal = {\apjl},
         year = 2010,
        month = dec,
       volume = {724},
       number = {2},
        pages = {L176-L182},
          doi = {10.1088/2041-8205/724/2/L176},
archivePrefix = {arXiv},
       eprint = {1011.0735},
 primaryClass = {astro-ph.CO},
       adsurl = {https://ui.adsabs.harvard.edu/abs/2010ApJ...724L.176C}
}

@ARTICLE{2013ApJ...779...87C,
       author = {{Churchill}, Christopher W. and {Trujillo-Gomez}, Sebastian and {Nielsen}, Nikole M. and {Kacprzak}, Glenn G.},
        title = "{MAGIICAT III. Interpreting Self-similarity of the Circumgalactic Medium with Virial Mass Using Mg II Absorption}",
      journal = {\apj},
         year = 2013,
        month = dec,
       volume = {779},
       number = {1},
          eid = {87},
        pages = {87},
          doi = {10.1088/0004-637X/779/1/87},
archivePrefix = {arXiv},
       eprint = {1308.2618},
 primaryClass = {astro-ph.GA},
       adsurl = {https://ui.adsabs.harvard.edu/abs/2013ApJ...779...87C}
}

@ARTICLE{2008AJ....135..922K,
       author = {{Kacprzak}, Glenn G. and {Churchill}, Christopher W. and {Steidel}, Charles C. and {Murphy}, Michael T.},
        title = "{Halo Gas Cross Sections and Covering Fractions of Mg II Absorption Selected Galaxies}",
      journal = {\aj},
         year = 2008,
        month = mar,
       volume = {135},
       number = {3},
        pages = {922-927},
          doi = {10.1088/0004-6256/135/3/922},
archivePrefix = {arXiv},
       eprint = {0710.5765},
 primaryClass = {astro-ph},
       adsurl = {https://ui.adsabs.harvard.edu/abs/2008AJ....135..922K}
}

@ARTICLE{2021MNRAS.506.1355S,
       author = {{Schroetter}, Ilane and {Bouch{\'e}}, Nicolas F. and {Zabl}, Johannes and {Rahmani}, Hadi and {Wendt}, Martin and {Muzahid}, Sowgat and {Contini}, Thierry and {Schaye}, Joop and {Schmidt}, Kasper B. and {Wisotzki}, Lutz},
        title = "{MusE GAs FLOw and Wind (MEGAFLOW) VI. A study of C IV and Mg II absorbing gas surrounding [O II] emitting galaxies}",
      journal = {\mnras},
         year = 2021,
        month = sep,
       volume = {506},
       number = {1},
        pages = {1355-1363},
          doi = {10.1093/mnras/stab1447},
archivePrefix = {arXiv},
       eprint = {2012.04935},
 primaryClass = {astro-ph.GA},
       adsurl = {https://ui.adsabs.harvard.edu/abs/2021MNRAS.506.1355S}
}

@ARTICLE{2026arXiv260611089G,
       author = {{Guo}, Yucheng and {Bouch{\'e}}, Nicolas F. and {Wendt}, Martin and {Heckman}, Timothy and {Schaye}, Joop},
        title = "{MusE GAs FLOw and Wind (MEGAFLOW) XIV: Background-Galaxy Absorption Reveals Kiloparsec-Scale Structure in the Cool Circumgalactic Medium}",
      journal = {arXiv e-prints},
         year = 2026,
        month = jun,
          eid = {arXiv:2606.11089},
        pages = {arXiv:2606.11089},
archivePrefix = {arXiv},
       eprint = {2606.11089},
 primaryClass = {astro-ph.GA}
}

@ARTICLE{2026arXiv260321855S,
       author = {{Santo}, Edoardo and {Fumagalli}, Michele and {Chang}, Seok-Jun and {Gronke}, Max and {Dutta}, Rajeshwari},
        title = "{The MUSE Ultra Deep Field (MUDF) VIII. The cool gas distribution surrounding galaxies at redshifts z ~ 0.5-2}",
      journal = {arXiv e-prints},
         year = 2026,
        month = mar,
          eid = {arXiv:2603.21855},
        pages = {arXiv:2603.21855},
archivePrefix = {arXiv},
       eprint = {2603.21855},
 primaryClass = {astro-ph.GA}
}

@ARTICLE{2026arXiv261041681H,
       author = {{Harvey}, Zoe and {Krishna}, Sahyadri and {Tojeiro}, Rita and {Wild}, Vivienne and {DESI Collaboration}},
        title = "{The Evolution of the Circumgalactic Medium after a starburst in DESI Post-Starburst Galaxies}",
      journal = {arXiv e-prints},
         year = 2026,
        month = oct,
          eid = {arXiv:2610.41681},
        pages = {arXiv:2610.41681},
archivePrefix = {arXiv},
       eprint = {2610.41681},
 primaryClass = {astro-ph.GA}
}

@ARTICLE{2017ARA&A..55..389T,
       author = {{Tumlinson}, Jason and {Peeples}, Molly S. and {Werk}, Jessica K.},
        title = "{The Circumgalactic Medium}",
      journal = {\araa},
         year = 2017,
        month = aug,
       volume = {55},
       number = {1},
        pages = {389-432},
          doi = {10.1146/annurev-astro-091916-055240},
       adsurl = {https://ui.adsabs.harvard.edu/abs/2017ARA&A..55..389T}
}

@INPROCEEDINGS{2010SPIE.7735E..08B,
       author = {{Bacon}, R. and {Accardo}, M. and {Adjali}, L. and {Anwand}, H. and {Bauer}, S. and {Biswas}, I. and {Blaizot}, J. and {Boudon}, D. and {Brau-Nogue}, S. and {Brinchmann}, J. and et al.},
        title = "{The MUSE second-generation VLT instrument}",
    booktitle = {Ground-based and Airborne Instrumentation for Astronomy III},
         year = 2010,
       editor = {{McLean}, Ian S. and {Ramsay}, Suzanne K. and {Takami}, Hideki},
       series = {Society of Photo-Optical Instrumentation Engineers (SPIE) Conference Series},
       volume = {7735},
        month = jul,
          eid = {773508},
        pages = {773508},
          doi = {10.1117/12.856027},
archivePrefix = {arXiv},
       eprint = {2211.16795},
 primaryClass = {astro-ph.IM},
       adsurl = {https://scixplorer.org/abs/2010SPIE.7735E..08B}
}

@ARTICLE{2018Natur.562..229W,
       author = {{Wisotzki}, Lutz and {Bacon}, Roland and {Brinchmann}, Jarle and {Cantalupo}, Sebastiano and {Richter}, Philipp and {Schaye}, Joop and {Schmidt}, Kasper B. and {Urrutia}, Tanya and {Weilbacher}, Peter M. and {Akhlaghi}, Mohammad},
        title = "{Nearly all the sky is covered by Lyman-{\alpha} emission around high-redshift galaxies}",
      journal = {\nat},
         year = 2018,
        month = oct,
       volume = {562},
       number = {7726},
        pages = {229-232},
          doi = {10.1038/s41586-018-0564-6},
       adsurl = {https://ui.adsabs.harvard.edu/abs/2018Natur.562..229W}
}

@ARTICLE{2014MNRAS.438.1435C,
       author = {{Chen}, Hsiao-Wen and {Gauthier}, Jean-Ren{\'e} and {Sharon}, Keren and {Johnson}, Sean D. and {Nair}, Preethi and {Liang}, Cameron J.},
        title = "{Spatially resolved velocity maps of halo gas around two intermediate-redshift galaxies}",
      journal = {\mnras},
         year = 2014,
        month = feb,
       volume = {438},
       number = {2},
        pages = {1435-1450},
          doi = {10.1093/mnras/stt2288},
archivePrefix = {arXiv},
       eprint = {1312.0016},
 primaryClass = {astro-ph.GA},
       adsurl = {https://scixplorer.org/abs/2014MNRAS.438.1435C}
}

@ARTICLE{2020MNRAS.491.2057L,
       author = {{Lofthouse}, Emma K. and {Fumagalli}, Michele and {Fossati}, Matteo and {O'Meara}, John M. and {Murphy}, Michael T. and {Christensen}, Lise and {Prochaska}, J. Xavier and {Cantalupo}, Sebastiano and {Bielby}, Richard M. and {Cooke}, Ryan J. and et al.},
        title = "{MUSE Analysis of Gas around Galaxies (MAGG) - I: Survey design and the environment of a near pristine gas cloud at z ≍ 3.5}",
      journal = {\mnras},
         year = 2020,
        month = jan,
       volume = {491},
       number = {2},
        pages = {2057-2074},
          doi = {10.1093/mnras/stz3066},
archivePrefix = {arXiv},
       eprint = {1910.13458},
 primaryClass = {astro-ph.GA},
       adsurl = {https://scixplorer.org/abs/2020MNRAS.491.2057L}
}

@ARTICLE{2017A&A...608A...1B,
       author = {{Bacon}, Roland and {Conseil}, Simon and {Mary}, David and {Brinchmann}, Jarle and {Shepherd}, Martin and {Akhlaghi}, Mohammad and {Weilbacher}, Peter M. and {Piqueras}, Laure and {Wisotzki}, Lutz and {Lagattuta}, David and et al.},
        title = "{The MUSE Hubble Ultra Deep Field Survey. I. Survey description, data reduction, and source detection}",
      journal = {\aap},
         year = 2017,
        month = dec,
       volume = {608},
          eid = {A1},
        pages = {A1},
          doi = {10.1051/0004-6361/201730833},
archivePrefix = {arXiv},
       eprint = {1710.03002},
 primaryClass = {astro-ph.GA},
       adsurl = {https://scixplorer.org/abs/2017A&A...608A...1B}
}

@ARTICLE{2019MNRAS.490..417C,
       author = {{Carnall}, A.~C. and {McLure}, R.~J. and {Dunlop}, J.~S. and {Cullen}, F. and {McLeod}, D.~J. and {Wild}, V. and {Johnson}, B.~D. and {Appleby}, S. and {Dav{\'e}}, R. and {Amorin}, R. and et al.},
        title = "{The VANDELS survey: the star-formation histories of massive quiescent galaxies at 1.0 < z < 1.3}",
      journal = {\mnras},
         year = 2019,
        month = nov,
       volume = {490},
       number = {1},
        pages = {417-439},
          doi = {10.1093/mnras/stz2544},
archivePrefix = {arXiv},
       eprint = {1903.11082},
 primaryClass = {astro-ph.GA},
       adsurl = {https://scixplorer.org/abs/2019MNRAS.490..417C}
}

@ARTICLE{2017RMxAA..53..385F,
       author = {{Ferland}, G.~J. and {Chatzikos}, M. and {Guzm{\'a}n}, F. and {Lykins}, M.~L. and {van Hoof}, P.~A.~M. and {Williams}, R.~J.~R. and {Abel}, N.~P. and {Badnell}, N.~R. and {Keenan}, F.~P. and {Porter}, R.~L. and et al.},
        title = "{The 2017 Release Cloudy}",
      journal = {\rmxaa},
         year = 2017,
        month = oct,
       volume = {53},
        pages = {385-438},
          doi = {10.48550/arXiv.1705.10877},
archivePrefix = {arXiv},
       eprint = {1705.10877},
 primaryClass = {astro-ph.GA},
       adsurl = {https://scixplorer.org/abs/2017RMxAA..53..385F}
}

@ARTICLE{2023MNRAS.525.3181L,
       author = {{Lange}, Johannes U.},
        title = "{NAUTILUS: boosting Bayesian importance nested sampling with deep learning}",
      journal = {\mnras},
         year = 2023,
        month = oct,
       volume = {525},
       number = {2},
        pages = {3181-3194},
          doi = {10.1093/mnras/stad2441},
archivePrefix = {arXiv},
       eprint = {2306.16923},
 primaryClass = {astro-ph.IM},
       adsurl = {https://scixplorer.org/abs/2023MNRAS.525.3181L}
}

@ARTICLE{2026ApJ..1012...55L,
       author = {{Lan}, Ting-Wen and {Prochaska}, J. Xavier and {Aguilar}, J. and {Ahlen}, S. and {Anand}, A. and {Bianchi}, D. and {Brooks}, D. and {Castander}, F.~J. and {Claybaugh}, T. and {de la Macorra}, A. and et al.},
        title = "{The Multiphase Circumgalactic Medium of DESI Emission-line Galaxies at z \raisebox{-0.5ex}\textasciitilde 1.5}",
      journal = {\apj},
         year = 2026,
        month = nov,
       volume = {1012},
       number = {1},
          eid = {55},
        pages = {55},
          doi = {10.3847/1538-4357/aeb118},
archivePrefix = {arXiv},
       eprint = {2511.03195},
 primaryClass = {astro-ph.GA},
       adsurl = {https://scixplorer.org/abs/2026ApJ..1012...55L}
}

@ARTICLE{2022ApJ...936..165L,
       author = {{Leja}, Joel and {Speagle}, Joshua S. and {Ting}, Yuan-Sen and {Johnson}, Benjamin D. and {Conroy}, Charlie and {Whitaker}, Katherine E. and {Nelson}, Erica J. and {van Dokkum}, Pieter and {Franx}, Marijn},
        title = "{A New Census of the 0.2 < z < 3.0 Universe. II. The Star-forming Sequence}",
      journal = {\apj},
         year = 2022,
        month = sep,
       volume = {936},
       number = {2},
          eid = {165},
        pages = {165},
          doi = {10.3847/1538-4357/ac887d},
archivePrefix = {arXiv},
       eprint = {2110.04314},
 primaryClass = {astro-ph.GA},
       adsurl = {https://scixplorer.org/abs/2022ApJ...936..165L}
}

@ARTICLE{2022ApJ...935..167A,
       author = {{Astropy Collaboration} and {Price-Whelan}, Adrian M. and {Lim}, Pey Lian and {Earl}, Nicholas and {Starkman}, Nathaniel and {Bradley}, Larry and {Shupe}, David L. and {Patil}, Aarya A. and {Corrales}, Lia and {Brasseur}, C.~E. and {N{\"o}the}, Maximilian and {Donath}, Axel and {Tollerud}, Erik and {Morris}, Brett M. and {Ginsburg}, Adam and {Vaher}, Eero and {Weaver}, Benjamin A. and {Tocknell}, James and {Jamieson}, William and {van Kerkwijk}, Marten H. and {Robitaille}, Thomas P. and {Merry}, Bruce and {Bachetti}, Matteo and {G{\"u}nther}, H. Moritz and {Aldcroft}, Thomas L. and {Alvarado-Montes}, Jaime A. and {Archibald}, Anne M. and {B{\'o}di}, Attila and {Bapat}, Shreyas and {Barentsen}, Geert and {Baz{\'a}n}, Juanjo and {Biswas}, Manish and {Boquien}, M{\'e}d{\'e}ric and {Burke}, D.~J. and {Cara}, Daria and {Cara}, Mihai and {Conroy}, Kyle E. and {Conseil}, Simon and {Craig}, Matthew W. and {Cross}, Robert M. and {Cruz}, Kelle L. and {D'Eugenio}, Francesco and {Dencheva}, Nadia and {Devillepoix}, Hadrien A.~R. and {Dietrich}, J{\"o}rg P. and {Eigenbrot}, Arthur Davis and {Erben}, Thomas and {Ferreira}, Leonardo and {Foreman-Mackey}, Daniel and {Fox}, Ryan and {Freij}, Nabil and {Garg}, Suyog and {Geda}, Robel and {Glattly}, Lauren and {Gondhalekar}, Yash and {Gordon}, Karl D. and {Grant}, David and {Greenfield}, Perry and {Groener}, Austen M. and {Guest}, Steve and {Gurovich}, Sebastian and {Handberg}, Rasmus and {Hart}, Akeem and {Hatfield-Dodds}, Zac and {Homeier}, Derek and {Hosseinzadeh}, Griffin and {Jenness}, Tim and {Jones}, Craig K. and {Joseph}, Prajwel and {Kalmbach}, J. Bryce and {Karamehmetoglu}, Emir and {Ka{\l}uszy{\'n}ski}, Miko{\l}aj and {Kelley}, Michael S.~P. and {Kern}, Nicholas and {Kerzendorf}, Wolfgang E. and {Koch}, Eric W. and {Kulumani}, Shankar and {Lee}, Antony and {Ly}, Chun and {Ma}, Zhiyuan and {MacBride}, Conor and {Maljaars}, Jakob M. and {Muna}, Demitri and {Murphy}, N.~A. and {Norman}, Henrik and {O'Steen}, Richard and {Oman}, Kyle A. and {Pacifici}, Camilla and {Pascual}, Sergio and {Pascual-Granado}, J. and {Patil}, Rohit R. and {Perren}, Gabriel I. and {Pickering}, Timothy E. and {Rastogi}, Tanuj and {Roulston}, Benjamin R. and {Ryan}, Daniel F. and {Rykoff}, Eli S. and {Sabater}, Jose and {Sakurikar}, Parikshit and {Salgado}, Jes{\'u}s and {Sanghi}, Aniket and {Saunders}, Nicholas and {Savchenko}, Volodymyr and {Schwardt}, Ludwig and {Seifert-Eckert}, Michael and {Shih}, Albert Y. and {Jain}, Anany Shrey and {Shukla}, Gyanendra and {Sick}, Jonathan and {Simpson}, Chris and {Singanamalla}, Sudheesh and {Singer}, Leo P. and {Singhal}, Jaladh and {Sinha}, Manodeep and {Sip{\H{o}}cz}, Brigitta M. and {Spitler}, Lee R. and {Stansby}, David and {Streicher}, Ole and {{\v{S}}umak}, Jani and {Swinbank}, John D. and {Taranu}, Dan S. and {Tewary}, Nikita and {Tremblay}, Grant R. and {de Val-Borro}, Miguel and {Van Kooten}, Samuel J. and {Vasovi{\'c}}, Zlatan and {Verma}, Shresth and {de Miranda Cardoso}, Jos{\'e} Vin{\'\i}cius and {Williams}, Peter K.~G. and {Wilson}, Tom J. and {Winkel}, Benjamin and {Wood-Vasey}, W.~M. and {Xue}, Rui and {Yoachim}, Peter and {Zhang}, Chen and {Zonca}, Andrea and {Astropy Project Contributors}},
        title = "{The Astropy Project: Sustaining and Growing a Community-oriented Open-source Project and the Latest Major Release (v5.0) of the Core Package}",
      journal = {\apj},
         year = 2022,
        month = aug,
       volume = {935},
       number = {2},
          eid = {167},
        pages = {167},
          doi = {10.3847/1538-4357/ac7c74},
archivePrefix = {arXiv},
       eprint = {2206.14220},
 primaryClass = {astro-ph.IM},
       adsurl = {https://ui.adsabs.harvard.edu/abs/2022ApJ...935..167A}
}

@ARTICLE{2023AN....34420091H,
       author = {{Herenz}, Edmund Christian},
        title = "{Revisiting the emission line source detection problem in integral field spectroscopic data}",
      journal = {Astronomische Nachrichten},
         year = 2023,
        month = jun,
       volume = {344},
       number = {5},
          eid = {e20220091},
        pages = {e20220091},
          doi = {10.1002/asna.20220091},
archivePrefix = {arXiv},
       eprint = {2212.00662},
 primaryClass = {astro-ph.IM},
       adsurl = {https://scixplorer.org/abs/2023AN....34420091H}
}

@ARTICLE{2024A&A...691A.255K,
       author = {{Kusakabe}, Haruka and {Mauerhofer}, Valentin and {Verhamme}, Anne and {Garel}, Thibault and {Blaizot}, J{\'e}r{\'e}my and {Wisotzki}, Lutz and {Richard}, Johan and {Boogaard}, Leindert A. and {Leclercq}, Floriane and {Guo}, Yucheng and et al.},
        title = "{The MUSE eXtremely Deep Field: Detections of circumgalactic Si II* emission at z {\ensuremath{\gtrsim}} 2}",
      journal = {\aap},
         year = 2024,
        month = nov,
       volume = {691},
          eid = {A255},
        pages = {A255},
          doi = {10.1051/0004-6361/202451009},
archivePrefix = {arXiv},
       eprint = {2406.04399},
 primaryClass = {astro-ph.GA},
       adsurl = {https://scixplorer.org/abs/2024A&A...691A.255K}
}

@ARTICLE{2023Natur.624...53G,
       author = {{Guo}, Yucheng and {Bacon}, Roland and {Bouch{\'e}}, Nicolas F. and {Wisotzki}, Lutz and {Schaye}, Joop and {Blaizot}, J{\'e}r{\'e}my and {Verhamme}, Anne and {Cantalupo}, Sebastiano and {Boogaard}, Leindert A. and {Brinchmann}, Jarle and et al.},
        title = "{Bipolar outflows out to 10 kpc for massive galaxies at redshift z {\ensuremath{\approx}} 1}",
      journal = {\nat},
         year = 2023,
        month = dec,
       volume = {624},
       number = {7990},
        pages = {53-56},
          doi = {10.1038/s41586-023-06718-w},
archivePrefix = {arXiv},
       eprint = {2312.05167},
 primaryClass = {astro-ph.GA},
       adsurl = {https://scixplorer.org/abs/2023Natur.624...53G}
}

@ARTICLE{2024SciA...10P8629Z,
       author = {{Zhang}, Huanian and {Zaritsky}, Dennis},
        title = "{A MUSE source-blind survey for emission from the circumgalactic medium}",
      journal = {Science Advances},
         year = 2024,
        month = nov,
       volume = {10},
       number = {47},
          eid = {eadp8629},
        pages = {eadp8629},
          doi = {10.1126/sciadv.adp8629},
archivePrefix = {arXiv},
       eprint = {2410.05392},
 primaryClass = {astro-ph.GA},
       adsurl = {https://scixplorer.org/abs/2024SciA...10P8629Z}
}

@ARTICLE{2026A&A...708A.214P,
       author = {{Pessa}, Ismael and {Wisotzki}, Lutz and {Urrutia}, Tanya and {Bouch{\'e}}, Nicolas F. and {Leclercq}, Floriane and {Augustin}, Ramona and {Guo}, Yucheng and {Kozlova}, Daria and {Kusakabe}, Haruka and {Pharo}, John},
        title = "{First statistical constraints on galactic-scale outflow properties traced by their extended Mg II emission with MUSE}",
      journal = {\aap},
         year = 2026,
        month = apr,
       volume = {708},
          eid = {A214},
        pages = {A214},
          doi = {10.1051/0004-6361/202557875},
archivePrefix = {arXiv},
       eprint = {2602.11280},
 primaryClass = {astro-ph.GA},
       adsurl = {https://scixplorer.org/abs/2026A&A...708A.214P}
}

@ARTICLE{2026ApJ..1008...93D,
       author = {{Dutta}, Sayak and {Muzahid}, Sowgat and {Schaye}, Joop and {Johnson}, Sean and {Herenz}, Edmund Christian and {Pessa}, Ismael and {Augustin}, Ramona and {Bouch{\'e}}, Nicolas F. and {Braspenning}, Joey and {Cantalupo}, Sebastiano and et al.},
        title = "{MUSEQuBES: Probing Anisotropies in Gas and Metal Distributions in the Circumgalactic Medium}",
      journal = {\apj},
         year = 2026,
        month = sep,
       volume = {1008},
       number = {1},
          eid = {93},
        pages = {93},
          doi = {10.3847/1538-4357/ae9544},
archivePrefix = {arXiv},
       eprint = {2602.17593},
 primaryClass = {astro-ph.GA},
       adsurl = {https://scixplorer.org/abs/2026ApJ..1008...93D}
}

@ARTICLE{1991ApJS...77..119M,
       author = {{Morton}, Donald C.},
        title = "{Atomic Data for Resonance Absorption Lines. I. Wavelengths Longward of the Lyman Limit}",
      journal = {\apjs},
         year = 1991,
        month = sep,
       volume = {77},
        pages = {119},
          doi = {10.1086/191601},
       adsurl = {https://ui.adsabs.harvard.edu/abs/1991ApJS...77..119M}
}

@ARTICLE{2007CSE.....9...90H,
       author = {{Hunter}, John D.},
        title = "{Matplotlib: A 2D Graphics Environment}",
      journal = {Computing in Science and Engineering},
         year = 2007,
        month = jan,
       volume = {9},
       number = {3},
        pages = {90-95},
          doi = {10.1109/MCSE.2007.55},
       adsurl = {https://scixplorer.org/abs/2007CSE.....9...90H}
}

@ARTICLE{2020Natur.585..357H,
       author = {{Harris}, Charles R. and {Millman}, K. Jarrod and {van der Walt}, St{\'e}fan J. and {Gommers}, Ralf and {Virtanen}, Pauli and {Cournapeau}, David and {Wieser}, Eric and {Taylor}, Julian and {Berg}, Sebastian and {Smith}, Nathaniel J. and et al.},
        title = "{Array programming with NumPy}",
      journal = {\nat},
         year = 2020,
        month = sep,
       volume = {585},
       number = {7825},
        pages = {357-362},
          doi = {10.1038/s41586-020-2649-2},
archivePrefix = {arXiv},
       eprint = {2006.10256},
 primaryClass = {cs.MS},
       adsurl = {https://scixplorer.org/abs/2020Natur.585..357H}
}

@ARTICLE{2020NaMet..17..261V,
       author = {{Virtanen}, Pauli and {Gommers}, Ralf and {Oliphant}, Travis E. and {Haberland}, Matt and {Reddy}, Tyler and {Cournapeau}, David and {Burovski}, Evgeni and {Peterson}, Pearu and {Weckesser}, Warren and {Bright}, Jonathan and et al.},
        title = "{SciPy 1.0: fundamental algorithms for scientific computing in Python}",
      journal = {Nature Methods},
         year = 2020,
        month = feb,
       volume = {17},
        pages = {261-272},
          doi = {10.1038/s41592-019-0686-2},
archivePrefix = {arXiv},
       eprint = {1907.10121},
 primaryClass = {cs.MS},
       adsurl = {https://scixplorer.org/abs/2020NaMet..17..261V}
}

\end{document}